\documentclass[longauth, utf8]{aa}

\usepackage{framed}
\usepackage{graphicx}

\usepackage[utf8]{inputenc}	
\usepackage[T1]{fontenc}
\usepackage{hyperref}
\usepackage[dvipsnames, svgnames]{xcolor}
\usepackage{tikz} 	
\usepackage{graphicx}
\usepackage{txfonts}
\usepackage{url}
\usepackage[yyyymmdd]{datetime}
\usepackage{rotating}
\usepackage{amsmath,amssymb}
\usepackage{multirow}
\usepackage{journals}
\usepackage[export]{adjustbox}

\providecommand{\gaia}{\textsl{Gaia }}
\providecommand{\gaianospace}{\textit{Gaia}}
\providecommand{\kms}{km$~$s$^{-1}$ }
\providecommand{\kmsnospace}{km$~$s$^{-1}$}

\providecommand{\sourceid}{\texttt{source\_id} }

\providecommand{\xgboost}{\texttt{XGBoost} }

\newcommand{\kmskpcnospace}{km$~$s$^{-1}~$kpc$^{-1}$}
\providecommand{\masyr}{mas$~$yr$^{-1}$ }
\providecommand{\masyrnospace}{mas$~$yr$^{-1}$}
\providecommand{\micasyr}{$\rm \mu$as$~$yr$^{-1}$}

\hypersetup{colorlinks=true, linkcolor=purple, urlcolor=blue, citecolor=cyan, anchorcolor=black}

\definecolor{lime}{HTML}{A6CE39}
\DeclareRobustCommand{\orcidicon}{
	\begin{tikzpicture}
	\draw[lime, fill=lime] (0,0)
	circle [radius=0.16]
	node[white] {{\fontfamily{qag}\selectfont \tiny ID}};
	\draw[white, fill=white] (-0.0625,0.095)
	circle [radius=0.007];
	\end{tikzpicture}
	\hspace{-2mm}
}
\DeclareRobustCommand{\orcit}[1]{
	\href{https://orcid.org/#1}{\orcidicon}
}

\providecommand{\kms}{\ensuremath{\rm \,km\,s^{-1}}\xspace}
\providecommand{\masyr}{\ensuremath{\rm \,mas\,yr^{-1}}\xspace}

\providecommand{\kms}{\ensuremath{\textrm{km\,s}^{-1}}}

\providecommand{\gaia}{Gaia\xspace}

\providecommand{\linktodoc}{https://gea.esac.esa.int/archive/documentation/GDR4}

\providecommand{\linkfig}[1]{\href{\linktodoc/Data_analysis/chap_cu8par/#1}{see table\xspace}}

\makeatletter
\DeclareRobustCommand*{\fieldName}[1]{%
  \begingroup\@fieldName\scantokens{\texttt{\small {#1}}\noexpand}\endgroup}
\begingroup\lccode`\~=`\_\relax
   \lowercase{\endgroup\def\@fieldName{\catcode`\_=\active \let~\_}}
\makeatother

\begin{document}

\title{\gaia Data Release 4:\\ From the Magellanic Clouds to M31 and M33}

\author{
{\it Gaia} Collaboration
\and \'{O}.~Jim\'{e}nez-Arranz\orcit{0000-0001-7434-5165}\inst{\ref{inst:0001}}
\and M.~Fouesneau\orcit{0000-0001-9256-5516}\inst{\ref{inst:0002}}
\and P.J.~McMillan\orcit{0000-0002-8861-2620}\inst{\ref{inst:0003}}
\and L.~Chemin\orcit{0000-0002-3834-7937}\inst{\ref{inst:0004},\ref{inst:0005}}
\and C.~Navarrete\orcit{0000-0002-4777-9934}\inst{\ref{inst:0006},\ref{inst:0007}}
\and M.~Sch\"{o}lch\orcit{0009-0001-3227-2145}\inst{\ref{inst:0008},\ref{inst:0009},\ref{inst:0010}}
\and D.~Hatzidimitriou\orcit{0000-0002-5415-0464}\inst{\ref{inst:0011}}
\and A.~Lobel\orcit{0000-0001-5030-019X}\inst{\ref{inst:0012}}
\and M.~Semczuk\orcit{0000-0002-8191-8918}\inst{\ref{inst:0008},\ref{inst:0009},\ref{inst:0010}}
\and A.J.~Korn\orcit{0000-0002-3881-6756}\inst{\ref{inst:0016}}
\and G.~Kordopatis\orcit{0000-0002-9035-3920}\inst{\ref{inst:0006}}
\and R.~Andrae\orcit{0000-0001-8006-6365}\inst{\ref{inst:0002},\ref{inst:0019}}
\and M.~Romero-G\'{o}mez\orcit{0000-0003-3936-1025}\inst{\ref{inst:0008},\ref{inst:0009},\ref{inst:0010}}
\and X.~Luri\orcit{0000-0001-5428-9397}\inst{\ref{inst:0008},\ref{inst:0009},\ref{inst:0010}}
\and A.G.A.~Brown\orcit{0000-0002-7419-9679}\inst{\ref{inst:0026}}
\and A.~Vallenari\orcit{0000-0003-0014-519X}\inst{\ref{inst:0027}}
\and J.~Sahlmann\orcit{0000-0001-9525-3673}\inst{\ref{inst:0028}}
\and J.H.J.~de Bruijne\orcit{0000-0001-6459-8599}\inst{\ref{inst:0029}}
\and T.~Prusti\orcit{0000-0003-3120-7867}\inst{\ref{inst:0030},\ref{inst:0029}}
\and F.~Arenou\orcit{0000-0003-2837-3899}\inst{\ref{inst:0032},\ref{inst:0033}}
\and C.~Babusiaux\orcit{0000-0002-7631-348X}\inst{\ref{inst:0034}}
\and J.~Bakker\inst{\ref{inst:0028}}
\and A.~Barbier\orcit{0009-0004-0983-931X}\inst{\ref{inst:0036}}
\and M.~Biermann\orcit{0000-0002-5791-9056}\inst{\ref{inst:0037}}
\and O.L.~Creevey\orcit{0000-0003-1853-6631}\inst{\ref{inst:0006}}
\and C.~Ducourant\orcit{0000-0003-4843-8979}\inst{\ref{inst:0039}}
\and D.W.~Evans\orcit{0000-0002-6685-5998}\inst{\ref{inst:0040}}
\and L.~Eyer\orcit{0000-0002-0182-8040}\inst{\ref{inst:0041}}
\and C.~Jordi\orcit{0000-0001-5495-9602}\inst{\ref{inst:0008},\ref{inst:0010},\ref{inst:0044}}
\and S.A.~Klioner\orcit{0000-0003-4682-7831}\inst{\ref{inst:0045}}
\and U.~Lammers\orcit{0000-0001-8309-3801}\inst{\ref{inst:0028}}
\and L.~Lindegren\orcit{0000-0002-5443-3026}\inst{\ref{inst:0001}}
\and F.~Mignard\orcit{0000-0002-9525-6505}\inst{\ref{inst:0006}}
\and S.~Randich\orcit{0000-0003-2438-0899}\inst{\ref{inst:0049}}
\and P.~Sartoretti\orcit{0000-0002-6574-7565}\inst{\ref{inst:0032},\ref{inst:0033}}
\and R.~Smiljanic\orcit{0000-0003-0942-7855}\inst{\ref{inst:0052}}
\and P.~Tanga\orcit{0000-0002-2718-997X}\inst{\ref{inst:0006},\ref{inst:0049}}
\and D.~Teyssier\orcit{0000-0002-6261-5292}\inst{\ref{inst:0028},\ref{inst:0056}}
\and N.A.~Walton\orcit{0000-0003-3983-8778}\inst{\ref{inst:0040}}
\and C.~Aerts\orcit{0000-0003-1822-7126}\inst{\ref{inst:0058},\ref{inst:0059},\ref{inst:0002}}
\and C.A.L.~Bailer-Jones\inst{\ref{inst:0002}}
\and U.~Bastian\orcit{0000-0002-8667-1715}\inst{\ref{inst:0037}}
\and M.~Cropper\orcit{0000-0003-4571-9468}\inst{\ref{inst:0063}}
\and R.~Drimmel\orcit{0000-0002-1777-5502}\inst{\ref{inst:0064}}
\and A.~Hutton\inst{\ref{inst:0028}}
\and F.~Jansen\inst{\ref{inst:0066}}
\and D.~Katz\orcit{0000-0001-7986-3164}\inst{\ref{inst:0033}}
\and C.~Nicolas\inst{\ref{inst:0036}}
\and C.~Soubiran\orcit{0000-0003-3304-8134}\inst{\ref{inst:0039}}
\and F.~Th\'{e}venin\orcit{0000-0002-5032-2476}\inst{\ref{inst:0006}}
\and F.~van Leeuwen\orcit{0000-0003-1781-4441}\inst{\ref{inst:0040}}
\and M.~Audard\orcit{0000-0003-4721-034X}\inst{\ref{inst:0041}}
\and R.~Blomme\orcit{0000-0002-2526-346X}\inst{\ref{inst:0012}}
\and J.~Casta\~{n}eda\orcit{0000-0001-7820-946X}\inst{\ref{inst:0074},\ref{inst:0008},\ref{inst:0010}}
\and F.~De Angeli\orcit{0000-0003-1879-0488}\inst{\ref{inst:0040}}
\and C.~Fabricius\orcit{0000-0003-2639-1372}\inst{\ref{inst:0010},\ref{inst:0008},\ref{inst:0009}}
\and Y.~Fr\'{e}mat\orcit{0000-0002-4645-6017}\inst{\ref{inst:0012}}
\and L.~Galluccio\orcit{0000-0002-8541-0476}\inst{\ref{inst:0006},\ref{inst:0083}}
\and A.~Guerrier\orcit{0009-0009-8218-5670}\inst{\ref{inst:0036}}
\and U.~Heiter\orcit{0000-0001-6825-1066}\inst{\ref{inst:0016}}
\and E.~Masana\orcit{0000-0002-4819-329X}\inst{\ref{inst:0010},\ref{inst:0008},\ref{inst:0009}}
\and R.~Messineo\inst{\ref{inst:0089}}
\and K.~Nienartowicz\orcit{0000-0001-5415-0547}\inst{\ref{inst:0090},\ref{inst:0091}}
\and F.~Pailler\orcit{0000-0002-4834-481X}\inst{\ref{inst:0036}}
\and P.~Panuzzo\orcit{0000-0002-0016-8271}\inst{\ref{inst:0032},\ref{inst:0033}}
\and W.~Roux\orcit{0000-0002-7816-1950}\inst{\ref{inst:0036}}
\and G.M.~Seabroke\orcit{0000-0003-4072-9536}\inst{\ref{inst:0063}}
\and R.~Sordo\orcit{0000-0003-4979-0659}\inst{\ref{inst:0027}}
\and G.~Gracia-Abril\orcit{0009-0002-3537-2982}\inst{\ref{inst:0098},\ref{inst:0037}}
\and A.~Mora\inst{\ref{inst:0056}}
\and J.~Portell\orcit{0000-0002-8886-8925}\inst{\ref{inst:0074},\ref{inst:0008},\ref{inst:0010}}
\and M.~Altmann\orcit{0000-0002-0530-0913}\inst{\ref{inst:0037},\ref{inst:0105}}
\and K.~Benson\inst{\ref{inst:0063}}
\and J.~Berthier\orcit{0000-0003-1846-6485}\inst{\ref{inst:0105}}
\and P.W.~Burgess\orcit{0009-0002-6668-4559}\inst{\ref{inst:0040}}
\and D.~Busonero\orcit{0000-0002-3903-7076}\inst{\ref{inst:0064}}
\and G.~Busso\orcit{0000-0003-0937-9849}\inst{\ref{inst:0040}}
\and H.~C\'{a}novas\orcit{0000-0001-7668-8022}\inst{\ref{inst:0056}}
\and J.M.~Carrasco\orcit{0000-0002-3029-5853}\inst{\ref{inst:0009},\ref{inst:0008},\ref{inst:0010}}
\and B.~Carry\orcit{0000-0001-5242-3089}\inst{\ref{inst:0006}}
\and A.~Cellino\orcit{0000-0002-6645-334X}\inst{\ref{inst:0064}}
\and N.~Cheek\inst{\ref{inst:0117}}
\and G.~Clementini\orcit{0000-0001-9206-9723}\inst{\ref{inst:0118}}
\and Y.~Damerdji\orcit{0000-0002-3107-4024}\inst{\ref{inst:0119},\ref{inst:0120},\ref{inst:0121}}
\and M.~Davidson\orcit{0000-0001-9271-4411}\inst{\ref{inst:0122}}
\and P.~de Teodoro\inst{\ref{inst:0028}}
\and L.~Delchambre\orcit{0000-0003-2559-408X}\inst{\ref{inst:0120}}
\and A.~Dell'Oro\orcit{0000-0003-1561-9685}\inst{\ref{inst:0049}}
\and E.~Fraile Garcia\orcit{0000-0001-7742-9663}\inst{\ref{inst:0126}}
\and D.~Garabato\orcit{0000-0002-7133-6623}\inst{\ref{inst:0127},\ref{inst:0128}}
\and P.~Garc\'{i}a-Lario\orcit{0000-0003-4039-8212}\inst{\ref{inst:0028}}
\and N.~Garralda Torres\inst{\ref{inst:0130}}
\and P.~Gavras\orcit{0000-0002-4383-4836}\inst{\ref{inst:0126}}
\and R.~Haigron\inst{\ref{inst:0032},\ref{inst:0033}}
\and N.C.~Hambly\orcit{0000-0002-9901-9064}\inst{\ref{inst:0122}}
\and D.L.~Harrison\orcit{0000-0001-8687-6588}\inst{\ref{inst:0040}}
\and J.~Hern\'{a}ndez\orcit{0000-0002-0361-4994}\inst{\ref{inst:0028}}
\and S.T.~Hodgkin\orcit{0000-0002-5470-3962}\inst{\ref{inst:0040}}
\and B.~Holl\orcit{0000-0001-6220-3266}\inst{\ref{inst:0041},\ref{inst:0091}}
\and S.~Jamal\orcit{0000-0002-3929-6668}\inst{\ref{inst:0002}}
\and G.~Jevardat de Fombelle\orcit{0000-0001-6166-8221}\inst{\ref{inst:0041}}
\and S.~Jordan\orcit{0000-0001-6316-6831}\inst{\ref{inst:0037}}
\and A.~Krone-Martins\orcit{0000-0002-2308-6623}\inst{\ref{inst:0143},\ref{inst:0144}}
\and A.C.~Lanzafame\orcit{0000-0002-2697-3607}\inst{\ref{inst:0145},\ref{inst:0146}}
\and W.~L\"{o}ffler\orcit{0009-0003-1319-5601}\inst{\ref{inst:0037}}
\and A.~Lorca\orcit{0000-0002-7985-250X}\inst{\ref{inst:0148}}
\and O.~Marchal\orcit{0000-0001-7461-8928}\inst{\ref{inst:0005}}
\and P.M.~Marrese\orcit{0000-0002-8162-3810}\inst{\ref{inst:0083},\ref{inst:0151}}
\and A.~Moitinho\orcit{0000-0003-0822-5995}\inst{\ref{inst:0152},\ref{inst:0153}}
\and P.~Montegriffo\orcit{0000-0001-5013-5948}\inst{\ref{inst:0118}}
\and K.~Muinonen\orcit{0000-0001-8058-2642}\inst{\ref{inst:0155},\ref{inst:0156}}
\and M.~Nu\~{n}ez Campos\inst{\ref{inst:0148}}
\and I.~Oreshina-Slezak\inst{\ref{inst:0006}}
\and P.~Osborne\orcit{0000-0003-4482-3538}\inst{\ref{inst:0040}}
\and E.~Pancino\orcit{0000-0003-0788-5879}\inst{\ref{inst:0049}}
\and T.~Pauwels\inst{\ref{inst:0012}}
\and A.~Recio-Blanco\orcit{0000-0002-6550-7377}\inst{\ref{inst:0006}}
\and M.~Riello\orcit{0000-0002-3134-0935}\inst{\ref{inst:0040}}
\and A.C.~Robin\orcit{0000-0001-8654-9499}\inst{\ref{inst:0164}}
\and T.~Roegiers\orcit{0000-0002-1231-4440}\inst{\ref{inst:0165}}
\and L.M.~Sarro\orcit{0000-0002-5622-5191}\inst{\ref{inst:0166}}
\and C.~Siopis\orcit{0000-0002-6267-2924}\inst{\ref{inst:0167},\ref{inst:0168}}
\and M.~Smith\inst{\ref{inst:0063}}
\and A.~Sozzetti\orcit{0000-0002-7504-365X}\inst{\ref{inst:0064}}
\and E.~Utrilla\inst{\ref{inst:0171}}
\and K.~Weingrill\orcit{0000-0002-8163-2493}\inst{\ref{inst:0172}}
\and H.~Zhao\orcit{0000-0003-2645-6869}\inst{\ref{inst:0173}}
\and U.~Abbas\orcit{0000-0002-5076-766X}\inst{\ref{inst:0064}}
\and P.~\'{A}brah\'{a}m\orcit{0000-0001-6015-646X}\inst{\ref{inst:0175},\ref{inst:0176}}
\and A.~Abreu Aramburu\orcit{0000-0003-3959-0856}\inst{\ref{inst:0177}}
\and S.~Ahmed\orcit{0000-0001-8304-5586}\inst{\ref{inst:0040}}
\and V.S.~Akhmetov\orcit{0000-0001-8824-9385}\inst{\ref{inst:0064},\ref{inst:0180},\ref{inst:0181}}
\and B.~Alessi\orcit{0000-0003-3900-0254}\inst{\ref{inst:0152}}
\and D.~Almeida\orcit{0009-0007-7230-1434}\inst{\ref{inst:0152},\ref{inst:0153},\ref{inst:0185}}
\and G.~Altavilla\orcit{0000-0002-9934-1352}\inst{\ref{inst:0083},\ref{inst:0151}}
\and M.A.~\'{A}lvarez\orcit{0000-0002-6786-2620}\inst{\ref{inst:0127},\ref{inst:0128}}
\and R.I.~Anderson\orcit{0000-0001-8089-4419}\inst{\ref{inst:0190}}
\and E.~Anglada Varela\orcit{0000-0001-7563-0689}\inst{\ref{inst:0148}}
\and T.~Antoja\orcit{0000-0003-2595-5148}\inst{\ref{inst:0008},\ref{inst:0009},\ref{inst:0010}}
\and S.~Baig\orcit{0009-0004-8992-680X}\inst{\ref{inst:0195}}
\and D.~Baines\orcit{0000-0002-6923-3756}\inst{\ref{inst:0028}}
\and S.G.~Baker\orcit{0000-0002-6436-1257}\inst{\ref{inst:0063}}
\and L.~Balaguer-N\'{u}\~{n}ez\orcit{0000-0001-9789-7069}\inst{\ref{inst:0010},\ref{inst:0008},\ref{inst:0009}}
\and Z.~Balog\orcit{0000-0003-1748-2926}\inst{\ref{inst:0037}}
\and C.~Barache\inst{\ref{inst:0105}}
\and A.~Barbieri\orcit{0009-0004-8303-0076}\inst{\ref{inst:0203},\ref{inst:0027},\ref{inst:0041}}
\and M.A.~Barstow\orcit{0000-0002-7116-3259}\inst{\ref{inst:0003}}
\and S.~Bartolom\'{e}\orcit{0000-0002-6290-6030}\inst{\ref{inst:0074},\ref{inst:0008},\ref{inst:0010}}
\and D.~Bashi\orcit{0000-0002-9035-2645}\inst{\ref{inst:0210},\ref{inst:0211},\ref{inst:0040}}
\and J.-L.~Bassilana\inst{\ref{inst:0213}}
\and N.~Baudeau\orcit{0009-0002-9116-3296}\inst{\ref{inst:0214}}
\and U.~Becciani\orcit{0000-0002-4389-8688}\inst{\ref{inst:0145}}
\and M.~Bellazzini\orcit{0000-0001-8200-810X}\inst{\ref{inst:0118}}
\and W.~Beordo\orcit{0000-0002-5094-1306}\inst{\ref{inst:0064},\ref{inst:0218}}
\and M.~Bernet\orcit{0000-0001-7503-1010}\inst{\ref{inst:0008},\ref{inst:0009},\ref{inst:0010}}
\and C.~Bertolotto\inst{\ref{inst:0089}}
\and S.~Bertone\orcit{0000-0001-9885-8440}\inst{\ref{inst:0064},\ref{inst:0224}}
\and L.~Bianchi\orcit{0000-0002-7999-4372}\inst{\ref{inst:0225}}
\and A.~Binnenfeld\orcit{0000-0002-9319-3838}\inst{\ref{inst:0226}}
\and J.~Bland-Hawthorn\orcit{0000-0001-7516-4016}\inst{\ref{inst:0227}}
\and T.~Boch\orcit{0000-0001-5818-2781}\inst{\ref{inst:0005}}
\and C.~Boeche\inst{\ref{inst:0027}}
\and F.~Boix Duran\orcit{0009-0000-6092-1256}\inst{\ref{inst:0010},\ref{inst:0008},\ref{inst:0009}}
\and A.~Bombrun\inst{\ref{inst:0233}}
\and D.~Bossini\orcit{0000-0002-9480-8400}\inst{\ref{inst:0203},\ref{inst:0027}}
\and S.~Bouquillon\inst{\ref{inst:0105}}
\and J.~Braine\orcit{0000-0003-1740-1284}\inst{\ref{inst:0039}}
\and L.~Bramante\inst{\ref{inst:0089}}
\and E.~Breedt\orcit{0000-0001-6180-3438}\inst{\ref{inst:0040}}
\and N.~Brouillet\orcit{0000-0002-3274-7024}\inst{\ref{inst:0039}}
\and B.~Bucciarelli\orcit{0000-0002-5303-0268}\inst{\ref{inst:0064},\ref{inst:0218}}
\and A.G.~Butkevich\orcit{0000-0002-4098-3588}\inst{\ref{inst:0064}}
\and R.~Buzzi\orcit{0000-0001-9389-5701}\inst{\ref{inst:0064}}
\and I.~Caballero\orcit{0000-0001-7675-7956}\inst{\ref{inst:0245}}
\and D.~Cabezas\inst{\ref{inst:0117}}
\and E.~Caffau\orcit{0000-0001-6011-6134}\inst{\ref{inst:0033}}
\and R.~Cancelliere\orcit{0000-0002-9120-3799}\inst{\ref{inst:0248}}
\and T.~Cantat-Gaudin\orcit{0000-0001-8726-2588}\inst{\ref{inst:0002}}
\and D.~Capilla Guilarte\inst{\ref{inst:0040}}
\and R.~Carballo\orcit{0000-0001-7412-2498}\inst{\ref{inst:0251}}
\and M.I.~Carnerero\orcit{0000-0001-5843-5515}\inst{\ref{inst:0064}}
\and L.~Casamiquela\orcit{0000-0001-5238-8674}\inst{\ref{inst:0033}}
\and A.R.~Casey\orcit{0000-0003-0174-0564}\inst{\ref{inst:0254},\ref{inst:0255}}
\and M.~Castellani\orcit{0000-0002-7650-7428}\inst{\ref{inst:0083}}
\and A.~Castro-Ginard\orcit{0000-0002-9419-3725}\inst{\ref{inst:0009},\ref{inst:0008},\ref{inst:0010}}
\and V.~Cesare\orcit{0000-0003-1119-4237}\inst{\ref{inst:0260}}
\and S.~Chamarthi\inst{\ref{inst:0040}}
\and P.~Charlot\orcit{0000-0002-9142-716X}\inst{\ref{inst:0039}}
\and C.~Chaudet\orcit{0000-0003-2535-0202}\inst{\ref{inst:0091}}
\and A.~Chiavassa\orcit{0000-0003-3891-7554}\inst{\ref{inst:0006}}
\and N.~Chornay\orcit{0000-0002-8767-3907}\inst{\ref{inst:0091}}
\and D.~Chosson\orcit{0009-0009-2092-5514}\inst{\ref{inst:0032},\ref{inst:0033}}
\and M.~Chritin\inst{\ref{inst:0041}}
\and W.J.~Cooper\orcit{0000-0003-3501-8967}\inst{\ref{inst:0195},\ref{inst:0064}}
\and T.~Cornez\inst{\ref{inst:0213}}
\and A.~Couanon\inst{\ref{inst:0213}}
\and S.~Cowell\inst{\ref{inst:0040}}
\and N.~Cristi-Cambiaso\orcit{0009-0005-2053-1671}\inst{\ref{inst:0006},\ref{inst:0275}}
\and M.~Crosta\orcit{0000-0003-4369-3786}\inst{\ref{inst:0064},\ref{inst:0277}}
\and C.~Crowley\orcit{0000-0002-9391-9360}\inst{\ref{inst:0278}}
\and M.~Cruz Reyes\orcit{0000-0003-2443-173X}\inst{\ref{inst:0279}}
\and C.~Dafonte\orcit{0000-0003-4693-7555}\inst{\ref{inst:0127},\ref{inst:0128}}
\and M.~Dal Ponte\orcit{0000-0003-1056-2747}\inst{\ref{inst:0027}}
\and M.~David\orcit{0000-0002-4172-3112}\inst{\ref{inst:0283}}
\and P.~de Laverny\orcit{0000-0002-2817-4104}\inst{\ref{inst:0006}}
\and R.~De March\orcit{0000-0003-0567-842X}\inst{\ref{inst:0089}}
\and G.~De Somma\orcit{0000-0002-5819-3461}\inst{\ref{inst:0286},\ref{inst:0287}}
\and R.~de Souza\orcit{0009-0007-7669-0254}\inst{\ref{inst:0288}}
\and A.~de Torres\inst{\ref{inst:0278}}
\and E.F.~del Peloso\inst{\ref{inst:0037}}
\and M.~Delbo\orcit{0000-0002-8963-2404}\inst{\ref{inst:0006}}
\and A.~Delgado\inst{\ref{inst:0126}}
\and J.-B.~Delisle\orcit{0000-0001-5844-9888}\inst{\ref{inst:0041}}
\and L.~Denglos\inst{\ref{inst:0036}}
\and T.E.~Dharmawardena\orcit{0000-0002-9583-5216}\inst{\ref{inst:0002},\ref{inst:0255},\ref{inst:0254}}
\and F.~Di Giacomo\orcit{0000-0002-9180-1019}\inst{\ref{inst:0027}}
\and C.~Diener\inst{\ref{inst:0040},\ref{inst:0300}}
\and E.~Distefano\orcit{0000-0002-2448-2513}\inst{\ref{inst:0145}}
\and C.~Dolding\orcit{0009-0003-7199-6108}\inst{\ref{inst:0063}}
\and I.~Dolgakov\orcit{0009-0009-8144-3789}\inst{\ref{inst:0045}}
\and K.~Dsilva\orcit{0000-0002-1476-9772}\inst{\ref{inst:0167},\ref{inst:0168}}
\and K.~El-Badry\orcit{0000-0002-6871-1752}\inst{\ref{inst:0306},\ref{inst:0002}}
\and H.~Enke\orcit{0000-0002-2366-8316}\inst{\ref{inst:0172}}
\and J.J.~Escribano\inst{\ref{inst:0056}}
\and P.~Esquej\inst{\ref{inst:0126}}
\and M.~Fabrizio\orcit{0000-0001-5829-111X}\inst{\ref{inst:0083},\ref{inst:0151}}
\and S.~Faes\orcit{0009-0005-3013-7774}\inst{\ref{inst:0032}}
\and S.~Faigler\orcit{0000-0002-8368-5724}\inst{\ref{inst:0314}}
\and M.~Fatovi\'{c}\orcit{0000-0003-1911-4326}\inst{\ref{inst:0315},\ref{inst:0316},\ref{inst:0286}}
\and G.~Fedorets\orcit{0000-0002-8418-4809}\inst{\ref{inst:0318}}
\and A.~Fernandez Centeno\inst{\ref{inst:0117}}
\and J.~Fern\'{a}ndez-Hern\'{a}ndez\inst{\ref{inst:0126}}
\and P.~Fernique\orcit{0000-0002-3304-2923}\inst{\ref{inst:0005}}
\and A.~Fienga\orcit{0000-0002-4755-7637}\inst{\ref{inst:0322},\ref{inst:0323}}
\and F.~Figueras\orcit{0000-0002-3393-0007}\inst{\ref{inst:0008},\ref{inst:0009},\ref{inst:0010}}
\and L.~Filipello\orcit{0009-0004-1059-5316}\inst{\ref{inst:0064},\ref{inst:0218}}
\and C.~Fouron\inst{\ref{inst:0214}}
\and M.~Gai\orcit{0000-0001-9008-134X}\inst{\ref{inst:0064}}
\and N.~Gaillard\orcit{0009-0007-9914-4109}\inst{\ref{inst:0028},\ref{inst:0332}}
\and M.~Galinier\orcit{0000-0001-7920-0133}\inst{\ref{inst:0333}}
\and A.~Garcia-Serrano\orcit{0009-0001-7124-2766}\inst{\ref{inst:0010},\ref{inst:0008},\ref{inst:0009}}
\and A.~Garofalo\orcit{0000-0002-5907-0375}\inst{\ref{inst:0118}}
\and E.~Gerlach\orcit{0000-0002-9533-2168}\inst{\ref{inst:0045}}
\and R.~Geyer\orcit{0000-0001-6967-8707}\inst{\ref{inst:0045}}
\and P.~Giacobbe\orcit{0000-0001-7034-7024}\inst{\ref{inst:0064}}
\and G.~Gilmore\orcit{0000-0003-4632-0213}\inst{\ref{inst:0040},\ref{inst:0342}}
\and S.~Girona\orcit{0000-0002-1975-1918}\inst{\ref{inst:0343}}
\and G.~Giuffrida\orcit{0000-0002-8979-4614}\inst{\ref{inst:0083}}
\and A.~Gomboc\orcit{0000-0002-0908-914X}\inst{\ref{inst:0345}}
\and A.~Gomez\orcit{0000-0002-3796-3690}\inst{\ref{inst:0127}}
\and J.~Gonz\'{a}lez-N\'{u}\~{n}ez\orcit{0000-0001-5311-5555}\inst{\ref{inst:0117},\ref{inst:0348}}
\and E.~Gosset\inst{\ref{inst:0120}}
\and M.~Granvik\orcit{0000-0002-5624-1888}\inst{\ref{inst:0155},\ref{inst:0351}}
\and V.~Gregori Barrera\inst{\ref{inst:0010},\ref{inst:0008},\ref{inst:0009}}
\and B.~Grieger\orcit{0000-0002-9420-4295}\inst{\ref{inst:0148}}
\and R.~Guerra\orcit{0000-0002-9850-8982}\inst{\ref{inst:0028}}
\and R.~Guti\'{e}rrez-S\'{a}nchez\orcit{0009-0003-1500-4733}\inst{\ref{inst:0357}}
\and S.~Harnqvist\orcit{0000-0002-6315-5531}\inst{\ref{inst:0122}}
\and M.~Haywood\orcit{0000-0003-0434-0400}\inst{\ref{inst:0033}}
\and A.~Helmi\orcit{0000-0003-3937-7641}\inst{\ref{inst:0360}}
\and S.L.~Hidalgo\orcit{0000-0002-0002-9298}\inst{\ref{inst:0361},\ref{inst:0362}}
\and T.~Hilger\orcit{0000-0003-1646-0063}\inst{\ref{inst:0045}}
\and D.~Hobbs\orcit{0000-0002-2696-1366}\inst{\ref{inst:0001}}
\and C.~Hottier\orcit{0000-0002-3498-3944}\inst{\ref{inst:0032}}
\and H.E.~Huckle\inst{\ref{inst:0063}}
\and P.~Huijse\orcit{0000-0003-3541-1697}\inst{\ref{inst:0058},\ref{inst:0368}}
\and J.~Hurtado Moreno\inst{\ref{inst:0074},\ref{inst:0008},\ref{inst:0010}}
\and M.~Illingworth\inst{\ref{inst:0122}}
\and A.~Jorissen\orcit{0000-0002-1883-4578}\inst{\ref{inst:0167},\ref{inst:0168}}
\and J.~Juaristi Campillo\inst{\ref{inst:0037}}
\and T.~Juhasz\inst{\ref{inst:0175}}
\and Z.~Kaczmarek\orcit{0009-0007-4089-5012}\inst{\ref{inst:0037}}
\and I.N.~Kallimanis\orcit{0009-0003-9842-7087}\inst{\ref{inst:0027},\ref{inst:0203}}
\and P.~Kervella\orcit{0000-0003-0626-1749}\inst{\ref{inst:0033},\ref{inst:0381}}
\and S.~Khanna\orcit{0000-0002-2604-4277}\inst{\ref{inst:0064}}
\and \'{A}.~K\'{o}sp\'{a}l\orcit{0000-0001-7157-6275}\inst{\ref{inst:0175}}
\and Z.~Kostrzewa-Rutkowska\inst{\ref{inst:0026},\ref{inst:0130}}
\and K.~Kruszy\'{n}ska\orcit{0000-0002-2729-5369}\inst{\ref{inst:0386},\ref{inst:0387}}
\and V.~Lainey\orcit{0000-0003-1618-4281}\inst{\ref{inst:0105}}
\and S.~Lambert\orcit{0000-0001-6759-5502}\inst{\ref{inst:0389}}
\and A.F.~Lanza\orcit{0000-0001-5928-7251}\inst{\ref{inst:0145}}
\and C. F. P.~Laporte\inst{\ref{inst:0033},\ref{inst:0392}}
\and A.~Latorre\inst{\ref{inst:0008}}
\and J.-F.~Le Campion\inst{\ref{inst:0039}}
\and Y.~Lebreton\orcit{0000-0002-4834-2144}\inst{\ref{inst:0033},\ref{inst:0396}}
\and T.~Lebzelter\orcit{0000-0002-0702-7551}\inst{\ref{inst:0176}}
\and S.~Leccia\orcit{0000-0001-5685-6930}\inst{\ref{inst:0286}}
\and N.~Leclerc\orcit{0009-0001-5569-6098}\inst{\ref{inst:0032},\ref{inst:0033}}
\and I.~Lecoeur-Taibi\orcit{0000-0003-0029-8575}\inst{\ref{inst:0091}}
\and G.~Lecoutre\inst{\ref{inst:0164}}
\and S.~Liao\orcit{0000-0002-9346-0211}\inst{\ref{inst:0403},\ref{inst:0064},\ref{inst:0405}}
\and L.~Liberato\orcit{0000-0003-3433-6269}\inst{\ref{inst:0006}}
\and E.~Licata\orcit{0000-0002-5203-0135}\inst{\ref{inst:0064}}
\and T.A.~Lister\orcit{0000-0002-3818-7769}\inst{\ref{inst:0386}}
\and Z.~Liu\orcit{0009-0004-6815-5794}\inst{\ref{inst:0105}}
\and J.~L\'{o}pez-Miralles\orcit{0000-0002-6187-2713}\inst{\ref{inst:0245}}
\and C.~Loup\inst{\ref{inst:0005}}
\and M.~Madar\'{a}sz\orcit{0009-0005-4037-5506}\inst{\ref{inst:0175},\ref{inst:0413}}
\and L.~Mahy\orcit{0000-0003-0688-7987}\inst{\ref{inst:0012}}
\and K.~Makan\orcit{0000-0003-3157-1191}\inst{\ref{inst:0172}}
\and H.~Manche\inst{\ref{inst:0105}}
\and R.~Manick\orcit{0000-0001-7633-7038}\inst{\ref{inst:0032}}
\and R.G.~Mann\orcit{0000-0002-0194-325X}\inst{\ref{inst:0122}}
\and M.~Manteiga\orcit{0000-0002-7711-5581}\inst{\ref{inst:0127},\ref{inst:0128}}
\and C.P.~Marcellino\orcit{0009-0004-1508-1218}\inst{\ref{inst:0145}}
\and J.M.~Marchant\orcit{0000-0002-3678-3145}\inst{\ref{inst:0422}}
\and M.~Marconi\orcit{0000-0002-1330-2927}\inst{\ref{inst:0286}}
\and D.~Mar\'{i}n Pina\orcit{0000-0001-6482-1842}\inst{\ref{inst:0008},\ref{inst:0010},\ref{inst:0426}}
\and S.~Marinoni\orcit{0000-0001-7990-6849}\inst{\ref{inst:0083},\ref{inst:0151}}
\and D.J.~Marshall\orcit{0000-0003-3956-3524}\inst{\ref{inst:0429}}
\and J.~Mart\'{i}n Lozano\orcit{0009-0001-2435-6680}\inst{\ref{inst:0117}}
\and L.~Martin Polo\inst{\ref{inst:0117}}
\and J.M.~Mart\'{i}n-Fleitas\orcit{0000-0002-8594-569X}\inst{\ref{inst:0148}}
\and G.~Marton\orcit{0000-0002-1326-1686}\inst{\ref{inst:0175}}
\and C.~Mas\inst{\ref{inst:0041}}
\and D.~Mascarenhas\orcit{0000-0003-1574-4304}\inst{\ref{inst:0213}}
\and A.~Masip\orcit{0000-0003-1419-0020}\inst{\ref{inst:0074},\ref{inst:0008},\ref{inst:0010}}
\and S.~Massalkhi\orcit{0000-0002-7387-9787}\inst{\ref{inst:0439}}
\and T.~Mazeh\orcit{0000-0002-3569-3391}\inst{\ref{inst:0314}}
\and J.~Meichsner\orcit{0000-0002-9900-7864}\inst{\ref{inst:0045}}
\and J.~Merc\orcit{0000-0001-6355-2468}\inst{\ref{inst:0442},\ref{inst:0361}}
\and S.~Messina\orcit{0000-0002-2851-2468}\inst{\ref{inst:0145}}
\and Sz.~M\'{e}sz\'{a}ros\orcit{0000-0001-8237-5209}\inst{\ref{inst:0175},\ref{inst:0446}}
\and N.R.~Millar\inst{\ref{inst:0040}}
\and A.~Mints\orcit{0000-0002-8440-1455}\inst{\ref{inst:0172}}
\and D.~Mohamed\inst{\ref{inst:0449}}
\and A.~Mohandasan\orcit{0000-0001-5182-0330}\inst{\ref{inst:0164}}
\and D.~Molina\orcit{0000-0003-4814-0275}\inst{\ref{inst:0009},\ref{inst:0008},\ref{inst:0010}}
\and R.~Molinaro\orcit{0000-0003-3055-6002}\inst{\ref{inst:0286}}
\and L.~Moln\'{a}r\orcit{0000-0002-8159-1599}\inst{\ref{inst:0175},\ref{inst:0456}}
\and G.~Monari\orcit{0000-0002-6863-0661}\inst{\ref{inst:0005}}
\and M.~Mongui\'{o}\orcit{0000-0002-4519-6700}\inst{\ref{inst:0008},\ref{inst:0459}}
\and A.~Montero\inst{\ref{inst:0117}}
\and L.~Monti\orcit{0000-0002-2087-0535}\inst{\ref{inst:0118}}
\and S.~Moreira\orcit{0009-0008-5421-9979}\inst{\ref{inst:0152},\ref{inst:0153}}
\and D.~Morris\orcit{0000-0002-1952-6251}\inst{\ref{inst:0122}}
\and N.~Mowlavi\orcit{0000-0003-1578-6993}\inst{\ref{inst:0041}}
\and R.~Mudimadugula\inst{\ref{inst:0172}}
\and T.~Muraveva\orcit{0000-0002-0969-1915}\inst{\ref{inst:0118}}
\and C.~Murphy\inst{\ref{inst:0028}}
\and I.~Musella\orcit{0000-0001-5909-6615}\inst{\ref{inst:0286}}
\and Z.~Nagy\orcit{0000-0002-3632-1194}\inst{\ref{inst:0175}}
\and N.~Nardetto\orcit{0000-0002-7399-0231}\inst{\ref{inst:0006}}
\and B.~O'Brien\orcit{0009-0004-2026-9952}\inst{\ref{inst:0122}}
\and A.~Ogden\inst{\ref{inst:0040}}
\and J.~Oliveira\inst{\ref{inst:0245}}
\and C.~Ordenovic\inst{\ref{inst:0006}}
\and O.~Orenstein\orcit{0009-0008-5052-6226}\inst{\ref{inst:0314},\ref{inst:0477}}
\and I.~Ortiz de Landaluce\orcit{0000-0003-4899-1184}\inst{\ref{inst:0056}}
\and C.~Pagani\orcit{0000-0001-5477-4720}\inst{\ref{inst:0003}}
\and I.~Pagano\orcit{0000-0001-9573-4928}\inst{\ref{inst:0145}}
\and J.~Palacios Calatayud\inst{\ref{inst:0117}}
\and L.~Palaversa\orcit{0000-0003-3710-0331}\inst{\ref{inst:0316}}
\and P.A.~Palicio\orcit{0000-0002-7432-8709}\inst{\ref{inst:0006},\ref{inst:0361},\ref{inst:0362}}
\and L.~Pallas-Quintela\orcit{0000-0001-9296-3100}\inst{\ref{inst:0127},\ref{inst:0128}}
\and M.~Pawlak\orcit{0000-0002-5632-9433}\inst{\ref{inst:0001}}
\and S.~Payne-Wardenaar\inst{\ref{inst:0037}}
\and S.~Pearson\inst{\ref{inst:0026}}
\and A.~Penttil\"{a}\orcit{0000-0001-7403-1721}\inst{\ref{inst:0155}}
\and X.~P\'{e}rez-Couto\orcit{0000-0001-5797-252X}\inst{\ref{inst:0127},\ref{inst:0128}}
\and S.~Perina\orcit{0000-0001-6189-3883}\inst{\ref{inst:0064}}
\and J.~Phillips\inst{\ref{inst:0040}}
\and M.~Pinamonti\orcit{0000-0002-4445-1845}\inst{\ref{inst:0064}}
\and F.-X.~Pineau\orcit{0000-0002-2335-4499}\inst{\ref{inst:0005}}
\and E.~Plachy\orcit{0000-0002-5481-3352}\inst{\ref{inst:0175}}
\and G.~Plum\inst{\ref{inst:0499}}
\and E.~Poggio\orcit{0000-0003-3793-8505}\inst{\ref{inst:0064}}
\and A.~Polidoro\inst{\ref{inst:0213}}
\and D.~Pourbaix$^\dagger$\orcit{0000-0002-3020-1837}\inst{\ref{inst:0167},\ref{inst:0503}}
\and A.~Pr\v{s}a\orcit{0000-0002-1913-0281}\inst{\ref{inst:0504}}
\and L.~Pulone\orcit{0000-0002-5285-998X}\inst{\ref{inst:0083}}
\and M.~Rainer\orcit{0000-0002-8786-2572}\inst{\ref{inst:0506}}
\and C.M.~Raiteri\orcit{0000-0003-1784-2784}\inst{\ref{inst:0064}}
\and P.~Ramos\orcit{0000-0002-5080-7027}\inst{\ref{inst:0508},\ref{inst:0008},\ref{inst:0010}}
\and M.~Ramos-Lerate\orcit{0009-0005-4677-8031}\inst{\ref{inst:0056}}
\and M.~Ratajczak\orcit{0000-0002-3218-2684}\inst{\ref{inst:0387}}
\and P.~Re Fiorentin\orcit{0000-0002-4995-0475}\inst{\ref{inst:0064}}
\and C.~Reyl\'{e}\orcit{0000-0003-2258-2403}\inst{\ref{inst:0164}}
\and L.~Rimoldini\orcit{0000-0002-0306-585X}\inst{\ref{inst:0091}}
\and C.~Rios Diaz\inst{\ref{inst:0126}}
\and V.~Ripepi\orcit{0000-0003-1801-426X}\inst{\ref{inst:0286}}
\and A.~Riva\orcit{0000-0002-6928-8589}\inst{\ref{inst:0064}}
\and H.-W.~Rix\orcit{0000-0003-4996-9069}\inst{\ref{inst:0002}}
\and G.~Rixon\orcit{0000-0003-4399-6568}\inst{\ref{inst:0040}}
\and N.~Robichon\orcit{0000-0003-4545-7517}\inst{\ref{inst:0033}}
\and C.~Robin\inst{\ref{inst:0213}}
\and N.~Rowell\orcit{0000-0003-3809-1895}\inst{\ref{inst:0122}}
\and D.~Ruz Mieres\orcit{0000-0002-9455-157X}\inst{\ref{inst:0040}}
\and K.A.~Rybicki\orcit{0000-0002-9326-9329}\inst{\ref{inst:0387}}
\and G.~Sadowski\orcit{0000-0002-3411-1003}\inst{\ref{inst:0167},\ref{inst:0168}}
\and A.~S\'{a}ez N\'{u}\~{n}ez\orcit{0009-0001-6078-0868}\inst{\ref{inst:0010},\ref{inst:0008},\ref{inst:0009}}
\and A.~Sagrist\`{a} Sell\'{e}s\orcit{0000-0001-6191-2028}\inst{\ref{inst:0037}}
\and L.~Sairam\orcit{0000-0001-8102-3033}\inst{\ref{inst:0040}}
\and J.~Saiz Santos\inst{\ref{inst:0126}}
\and V.~Sanchez Gimenez\orcit{0000-0003-1797-3557}\inst{\ref{inst:0010},\ref{inst:0008},\ref{inst:0009}}
\and N.~Sanna\orcit{0000-0001-9275-9492}\inst{\ref{inst:0049}}
\and T.~Santana-Ros\orcit{0000-0002-0143-9440}\inst{\ref{inst:0538},\ref{inst:0008}}
\and M.~Sarasso\orcit{0000-0001-5121-0727}\inst{\ref{inst:0064}}
\and M.~Schultheis\orcit{0000-0002-6590-1657}\inst{\ref{inst:0006}}
\and E.~Sciacca\orcit{0000-0002-5574-2787}\inst{\ref{inst:0145}}
\and D.~S\'{e}gransan\orcit{0000-0003-2355-8034}\inst{\ref{inst:0041}}
\and E.~Serpell\orcit{0009-0005-2537-1793}\inst{\ref{inst:0544}}
\and S.~Shahaf\orcit{0000-0001-9298-8068}\inst{\ref{inst:0545}}
\and A.~Siebert\orcit{0000-0001-8059-2840}\inst{\ref{inst:0005},\ref{inst:0547}}
\and L.~Siltala\orcit{0000-0002-6938-794X}\inst{\ref{inst:0155},\ref{inst:0549}}
\and E.~Slezak\inst{\ref{inst:0006}}
\and R.L.~Smart\orcit{0000-0002-4424-4766}\inst{\ref{inst:0064},\ref{inst:0195}}
\and O.N.~Snaith\orcit{0000-0003-1414-1296}\inst{\ref{inst:0499},\ref{inst:0554},\ref{inst:0555}}
\and E.~Solano\orcit{0000-0003-1885-5130}\inst{\ref{inst:0357}}
\and T.~Soler-Terricabras\orcit{0009-0004-1989-9754}\inst{\ref{inst:0008},\ref{inst:0009},\ref{inst:0010}}
\and F.~Solitro\inst{\ref{inst:0089}}
\and D.~Souami\orcit{0000-0003-4058-0815}\inst{\ref{inst:0033},\ref{inst:0562}}
\and F.~Spoto\orcit{0000-0001-7319-5847}\inst{\ref{inst:0563}}
\and L.A.~Squillante\orcit{0009-0007-6460-9279}\inst{\ref{inst:0089}}
\and I.A.~Steele\orcit{0000-0001-8397-5759}\inst{\ref{inst:0422}}
\and H.~Steidelm\"{u}ller\inst{\ref{inst:0045}}
\and M.~Stuhlinger\inst{\ref{inst:0117}}
\and L.~Szabados\orcit{0000-0002-2046-4131}\inst{\ref{inst:0175}}
\and M.~Szil\'{a}gyi\orcit{0000-0002-3648-433X}\inst{\ref{inst:0175}}
\and F.~Taris\inst{\ref{inst:0105}}
\and M.B.~Taylor\orcit{0000-0002-4209-1479}\inst{\ref{inst:0571}}
\and R.~Teixeira\orcit{0000-0002-6806-6626}\inst{\ref{inst:0288}}
\and T.~Tepper-Garcia\orcit{0000-0002-1081-883X}\inst{\ref{inst:0227}}
\and W.~Thuillot\orcit{0000-0002-5203-6932}\inst{\ref{inst:0105}}
\and L.~Tolomei\orcit{0000-0002-3541-3230}\inst{\ref{inst:0089}}
\and N.~Tonello\orcit{0000-0003-0550-1667}\inst{\ref{inst:0343}}
\and F.~Torra\orcit{0000-0002-8429-299X}\inst{\ref{inst:0126},\ref{inst:0008},\ref{inst:0010}}
\and G.~Torralba Elipe\orcit{0000-0001-8738-194X}\inst{\ref{inst:0127},\ref{inst:0581},\ref{inst:0128}}
\and M.~Trabucchi\orcit{0000-0002-1429-2388}\inst{\ref{inst:0203},\ref{inst:0027},\ref{inst:0041}}
\and E.~Trentin\orcit{0000-0002-3899-566X}\inst{\ref{inst:0286}}
\and M.~Tsantaki\orcit{0000-0002-0552-2313}\inst{\ref{inst:0049}}
\and C.~Turon\orcit{0000-0003-1236-5157}\inst{\ref{inst:0033}}
\and A.~Ulla\orcit{0000-0001-6424-5005}\inst{\ref{inst:0589},\ref{inst:0590}}
\and N.~Unger\orcit{0000-0003-3993-7127}\inst{\ref{inst:0041}}
\and M.~van Leeuwen\orcit{0000-0001-9698-2392}\inst{\ref{inst:0040}}
\and O.~Vanel\orcit{0000-0002-7898-0454}\inst{\ref{inst:0032},\ref{inst:0033}}
\and A.~Vecchiato\orcit{0000-0003-1399-5556}\inst{\ref{inst:0064}}
\and M.~Dirk\orcit{0009-0000-5181-7924}\inst{\ref{inst:0596},\ref{inst:0064}}
\and D.~Vicente\orcit{0000-0002-1584-1182}\inst{\ref{inst:0343}}
\and E.~Villar\orcit{0009-0004-9526-4224}\inst{\ref{inst:0130},\ref{inst:0008},\ref{inst:0010}}
\and S.~Voutsinas\inst{\ref{inst:0122}}
\and M.~Weiler\inst{\ref{inst:0010},\ref{inst:0008},\ref{inst:0009}}
\and M.~Wicker\orcit{0009-0006-7642-0943}\inst{\ref{inst:0387}}
\and \L{}.~Wyrzykowski\orcit{0000-0002-9658-6151}\inst{\ref{inst:0387},\ref{inst:0608}}
\and A.~Yoldas\inst{\ref{inst:0040}}
\and J.~Zorec\orcit{0000-0003-1257-6915}\inst{\ref{inst:0610}}
\and S.~Zucker\orcit{0000-0003-3173-3138}\inst{\ref{inst:0611},\ref{inst:0314}}
\and A.~\v{Z}upi\'{c}\orcit{0009-0002-0811-2931}\inst{\ref{inst:0127},\ref{inst:0128}}
}
\institute{
\and Lund Observatory, Division of Astrophysics, Department of Physics, Lund University, Box 118, 22100 Lund, Sweden\label{inst:0001}
\and Max Planck Institute for Astronomy, K\"{o}nigstuhl 17, 69117 Heidelberg, Germany\label{inst:0002}
\and School of Physics and Astronomy, University of Leicester, University Road, Leicester LE1 7RH, United Kingdom\label{inst:0003}
\and Universidad Andres Bello, Facultad de Ciencias Exactas, Departamento de Ciencias F\'{\i}sicas - Instituto de Astrof\'{\i}sica, Fernandez Concha 700, Las Condes, Santiago, Chile\label{inst:0004}
\and Universit\'{e} de Strasbourg, CNRS, Observatoire astronomique de Strasbourg, UMR 7550,  11 rue de l'Universit\'{e}, 67000 Strasbourg, France\label{inst:0005}
\and Universit\'{e} C\^{o}te d'Azur, Observatoire de la C\^{o}te d'Azur, CNRS, Laboratoire Lagrange, Bd de l'Observatoire, CS 34229, 06304 Nice Cedex 4, France\label{inst:0006}
\and Departamento de F\'{i}sica, Universidad T\'{e}cnica Federico Santa Mar\'{i}a, Vicu\~{n}a Mackenna 3939, San Joaqu\'{i}n, Santiago de Chile, Chile\label{inst:0007}
\and Institut de Ci\`{e}ncies del Cosmos (ICCUB), Universitat  de  Barcelona  (UB), Mart\'{i} i  Franqu\`{e}s  1, 08028 Barcelona, Spain\label{inst:0008}
\and Departament de F\'{i}sica Qu\`{a}ntica i Astrof\'{i}sica (FQA), Universitat de Barcelona (UB), c. Mart\'{i} i Franqu\`{e}s 1, 08028 Barcelona, Spain\label{inst:0009}
\and Institut d'Estudis Espacials de Catalunya (IEEC), c. Esteve Terradas 1, 08860 Castelldefels (Barcelona), Spain\label{inst:0010}
\and Department of Physics, Section of Astrophysics, Astronomy and Mechanics, National and Kapodistrian University of Athens, University Campus Zografos, GR 15784, Athens, Greece\label{inst:0011}
\and Royal Observatory of Belgium, Ringlaan 3, 1180 Brussels, Belgium\label{inst:0012}
\and Observational Astrophysics, Division of Astronomy and Space Physics, Department of Physics and Astronomy, Uppsala University, Box 524, 751 20 Uppsala, Sweden\label{inst:0016}
\and Deutsches Zentrum f\"{u}r Astrophysik, Postplatz 1, 02826 G\"{o}rlitz, Germany\label{inst:0019}
\and Leiden Observatory, Leiden University, Einsteinweg 55, 2333 CC Leiden, The Netherlands\label{inst:0026}
\and INAF - Osservatorio astronomico di Padova, Vicolo Osservatorio 5, 35122 Padova, Italy\label{inst:0027}
\and European Space Agency (ESA), European Space Astronomy Centre (ESAC), Camino bajo del Castillo, s/n, 28692 Villanueva de la Ca\~{n}ada, 28692 Madrid, Spain\label{inst:0028}
\and European Space Agency (ESA), European Space Research and Technology Centre (ESTEC), Keplerlaan 1, 2201AZ Noordwijk, The Netherlands\label{inst:0029}
\and Department of Theoretical Physics and Astrophysics, Faculty of Science, Masaryk University, Kotl\'{a}\v{r}sk\'{a} 2, 611 37 Brno, Czechia\label{inst:0030}
\and UNIDIA, Observatoire de Paris, Universit\'{e} PSL, CNRS, 5 Place Jules Janssen, 92190 Meudon, France\label{inst:0032}
\and LIRA, Observatoire de Paris, Universit\'{e} PSL, Sorbonne Universit\'{e}, Universit\'{e} Paris Cit\'{e}, CY Cergy Paris Universit\'{e}, CNRS, 5 Place Jules Janssen, 92190 Meudon, France\label{inst:0033}
\and Univ. Grenoble Alpes, CNRS, IPAG, 38000 Grenoble, France\label{inst:0034}
\and CNES Centre Spatial de Toulouse, 18 avenue Edouard Belin, 31401 Toulouse Cedex 9, France\label{inst:0036}
\and Astronomisches Rechen-Institut, Zentrum f\"{u}r Astronomie der Universit\"{a}t Heidelberg, M\"{o}nchhofstr. 12-14, 69120 Heidelberg, Germany\label{inst:0037}
\and Laboratoire d'astrophysique de Bordeaux, Univ. Bordeaux, CNRS, B18N, all{\'e}e Geoffroy Saint-Hilaire, 33615 Pessac, France\label{inst:0039}
\and Institute of Astronomy, University of Cambridge, Madingley Road, Cambridge CB3 0HA, United Kingdom\label{inst:0040}
\and Department of Astronomy, University of Geneva, Chemin Pegasi 51, 1290 Versoix, Switzerland\label{inst:0041}
\and Institut d'Estudis Catalans (IEC), c. del Carme 47, 08001 Barcelona, Spain\label{inst:0044}
\and Lohrmann Observatory, Technische Universit\"{a}t Dresden, Mommsenstra{\ss}e 13, 01062 Dresden, Germany\label{inst:0045}
\and INAF - Osservatorio Astrofisico di Arcetri, Largo Enrico Fermi 5, 50125 Firenze, Italy\label{inst:0049}
\and Nicolaus Copernicus Astronomical Center, Polish Academy of Sciences, ul. Bartycka 18, 00-716 Warsaw, Poland\label{inst:0052}
\and Telespazio UK S.L. for European Space Agency (ESA), European Space Astronomy Centre (ESAC), Camino bajo del Castillo, s/n, 28692 Villanueva de la Ca\~{n}ada, 28692 Madrid, Spain\label{inst:0056}
\and Institute of Astronomy, KU Leuven, Celestijnenlaan 200D, 3001 Leuven, Belgium\label{inst:0058}
\and Department of Astrophysics/IMAPP, Radboud University, P.O.Box 9010, 6500 GL Nijmegen, The Netherlands\label{inst:0059}
\and Mullard Space Science Laboratory, University College London, Holmbury St Mary, Dorking, Surrey RH5 6NT, United Kingdom\label{inst:0063}
\and INAF - Osservatorio Astrofisico di Torino, via Osservatorio 20, 10025 Pino Torinese (TO), Italy\label{inst:0064}
\and European Space Agency (ESA, retired), European Space Research and Technology Centre (ESTEC), Keplerlaan 1, 2201AZ Noordwijk, The Netherlands\label{inst:0066}
\and DAPCOM Data Services, Vilabella, 5-7, 08500 Vic, Barcelona, Spain\label{inst:0074}
\and INAF - Osservatorio Astronomico di Roma, Via Frascati 33, 00078 Monte Porzio Catone (Roma), Italy\label{inst:0083}
\and ALTEC S.p.a, Corso Marche, 79,10146 Torino, Italy\label{inst:0089}
\and Sednai S\`{a}rl, Geneva, Switzerland\label{inst:0090}
\and Department of Astronomy, University of Geneva, Chemin d'Ecogia 16, 1290 Versoix, Switzerland\label{inst:0091}
\and Gaia DPAC Project Office, ESAC, Camino bajo del Castillo, s/n, Urbanizaci\'{o}n Villafranca del Castillo, Villanueva de la Ca\~{n}ada, 28692 Madrid, Spain\label{inst:0098}
\and LTE, Observatoire de Paris, Universit\'{e} PSL, Sorbonne Universit\'{e}, Universit\'{e} de Lille, LNE, CNRS, 61 avenue de l'Observatoire, Paris, 75014, France\label{inst:0105}
\and Serco Gesti\'{o}n de Negocios for European Space Agency (ESA), European Space Astronomy Centre (ESAC), Camino bajo del Castillo, s/n, 28692 Villanueva de la Ca\~{n}ada, 28692 Madrid, Spain\label{inst:0117}
\and INAF - Osservatorio di Astrofisica e Scienza dello Spazio di Bologna, via Piero Gobetti 93/3, 40129 Bologna, Italy\label{inst:0118}
\and CRAAG - Centre de Recherche en Astronomie, Astrophysique et G\'{e}ophysique, Route de l'Observatoire Bp 63 Bouzareah 16340 Algiers, Algeria\label{inst:0119}
\and Institut d'Astrophysique et de G\'{e}ophysique, Universit\'{e} de Li\`{e}ge, 19c, All\'{e}e du 6 Ao\^{u}t, B-4000 Li\`{e}ge, Belgium\label{inst:0120}
\and Research Center in Applied Mathematics, CRMA. Sidi Abdellah Scientific and Technological Hub, Algeria\label{inst:0121}
\and Institute for Astronomy, University of Edinburgh, Royal Observatory, Blackford Hill, Edinburgh EH9 3HJ, United Kingdom\label{inst:0122}
\and Starion for European Space Agency (ESA), European Space Astronomy Centre (ESAC), Camino bajo del Castillo, s/n, 28692 Villanueva de la Ca\~{n}ada, 28692 Madrid, Spain\label{inst:0126}
\and Universidade da Coru\~{n}a (UDC), Department of Computer Science and Information Technologies, Campus de Elvi\~{n}a s/n, 15071, A Coru\~{n}a, Galicia, Spain\label{inst:0127}
\and CIGUS CITIC, Centre for Information and Communications Technologies Research, Universidade da Coru\~{n}a, Campus de Elvi\~{n}a s/n, 15071 A Coru\~{n}a, Galicia, Spain\label{inst:0128}
\and ATG Europe for European Space Agency (ESA), European Space Astronomy Centre (ESAC), Camino bajo del Castillo, s/n, 28692 Villanueva de la Ca\~{n}ada, 28692 Madrid, Spain\label{inst:0130}
\and Donald Bren School of Information and Computer Sciences, University of California, Irvine, CA 92697, USA\label{inst:0143}
\and Instituto de Astrof\'{i}sica e Ci\^{e}ncias do Espa\c{c}o, Faculdade de Ci\^{e}ncias, Universidade de Lisboa, Campo Grande, 1749-016 Lisboa, Portugal\label{inst:0144}
\and INAF - Osservatorio Astrofisico di Catania, via S. Sofia 78, 95123 Catania, Italy\label{inst:0145}
\and Dipartimento di Fisica e Astronomia "Ettore Majorana", Universit\`{a} di Catania, Via S. Sofia 64, 95123 Catania, Italy\label{inst:0146}
\and Aurora Technology for European Space Agency (ESA), European Space Astronomy Centre (ESAC), Camino bajo del Castillo, s/n, 28692 Villanueva de la Ca\~{n}ada, 28692 Madrid, Spain\label{inst:0148}
\and Space Science Data Center - ASI, Via del Politecnico SNC, 00133 Roma, Italy\label{inst:0151}
\and Universidade de Lisboa - Faculdade de Ci\^{e}ncias, Campo Grande, 1749-016 Lisboa, Portugal\label{inst:0152}
\and LIP, Laboratory for Instrumentation and Experimental Particle Physics, Av. Prof. Gama Pinto 2, Lisbon 1649-003, Portugal\label{inst:0153}
\and Department of Physics, University of Helsinki, P.O. Box 64, 00014 Helsinki, Finland\label{inst:0155}
\and Finnish Geospatial Research Institute FGI, Vuorimiehentie 5, 02150 Espoo, Finland\label{inst:0156}
\and Universit\'{e} Marie et Louis Pasteur, CNRS, Observatoire des Sciences de l’Univers THETA Franche-Comt\'{e} Bourgogne, Institut UTINAM, Observatoire de Besan\c{c}on, BP~1615, 25010 Besan\c{c}on Cedex, France\label{inst:0164}
\and HE Space Operations BV for European Space Agency (ESA), European Space Research and Technology Centre (ESTEC), Keplerlaan 1, 2201AZ Noordwijk, The Netherlands\label{inst:0165}
\and Dpto. de Inteligencia Artificial, UNED, c/ Juan del Rosal 16, 28040 Madrid, Spain\label{inst:0166}
\and Institut d'Astronomie et d'Astrophysique, Universit\'{e} Libre de Bruxelles CP 226, Avenue Franklin Roosevelt 50, 1050 Brussels, Belgium\label{inst:0167}
\and Brussels Laboratory of the Universe (BLU-ULB), Universit\'{e} libre de Bruxelles, Brussels, Belgium\label{inst:0168}
\and Aurora Technology for European Space Agency (ESA), European Space Astronomy Centre (ESAC), Camino bajo del Castillo, s/n, 28692 Villanueva de la Ca\~{n}ada, 28692 Madrid, Spain\label{inst:0171}
\and Leibniz Institute for Astrophysics Potsdam (AIP), An der Sternwarte 16, 14482 Potsdam, Germany\label{inst:0172}
\and Institute of Astronomy and Physics, Inner Mongolia University, Hohhot 010021, People's Republic of China\label{inst:0173}
\and Konkoly Observatory, HUN-REN Research Centre for Astronomy and Earth Sciences, MTA Centre of Excellence, H-1121, Konkoly Thege Mikl\'os \'ut 15-17, Budapest, Hungary\label{inst:0175}
\and University of Vienna, Department of Astrophysics, T\"{u}rkenschanzstra{\ss}e 17, A1180 Vienna, Austria\label{inst:0176}
\and Universidad Complutense de Madrid, Av. Complutense, s/n, Moncloa - Aravaca, 28040 Madrid, Spain\label{inst:0177}
\and Main Astronomical Observatory, National  Academy of Sciences of Ukraine, 27 Akademika Zabolotnoho St, 03143 Kyiv, Ukraine\label{inst:0180}
\and Institute of Astronomy, V.N.Karazin Kharkiv National University, Svobody sq. 4, 61022, Kharkiv, Ukraine\label{inst:0181}
\and CENTRA - Centro de Astrof\'{i}sica e Gravita\c{c}\~{a}o, IST, Universidade de Lisboa, 1049-001 Lisboa, Portugal\label{inst:0185}
\and Institut f\"ur Astrophysik und Geophysik, Georg-August-Universit\"at G\"ottingen, Friedrich-Hund-Platz 1, 37077 G\"ottingen, Germany\label{inst:0190}
\and Centre for Astrophysics Research, University of Hertfordshire, College Lane, AL10 9AB, Hatfield, United Kingdom\label{inst:0195}
\and Department of Physics and Astronomy G. Galilei, University of Padova, Vicolo dell'Osservatorio 3, 35122, Padova, Italy\label{inst:0203}
\and Astrophysics Group, Cavendish Laboratory, University of Cambridge, JJ Thomson Avenue, Cambridge CB3 0HE, United Kingdom\label{inst:0210}
\and Department of Physics, Bar-Ilan University, Ramat Gan 5290002, Israel\label{inst:0211}
\and Thales Services for CNES Centre Spatial de Toulouse, 18 avenue Edouard Belin, 31401 Toulouse Cedex 9, France\label{inst:0213}
\and Telespazio for CNES Centre Spatial de Toulouse, 18 avenue Edouard Belin, 31401 Toulouse Cedex 9, France\label{inst:0214}
\and University of Turin, Department of Physics, Via Pietro Giuria 1, 10125 Torino, Italy\label{inst:0218}
\and University of Maryland, College Park, MD, USA\label{inst:0224}
\and EURIX S.r.l., Corso Vittorio Emanuele II 61, 10128, Torino, Italy\label{inst:0225}
\and Institute of Physics, Ecole Polytechnique F\'ed\'erale de Lausanne (EPFL), Observatoire de Sauverny, 1290 Versoix, Switzerland\label{inst:0226}
\and Sydney Institute for Astronomy, School of Physics, University of Sydney, NSW 2006, Australia\label{inst:0227}
\and bombrunbecker GmbH, Bergstr. 6, 69120 Heidelberg, Germany\label{inst:0233}
\and SSC Space for European Space Agency (ESA), European Space Astronomy Centre (ESAC), Camino bajo del Castillo, s/n, 28692 Villanueva de la Ca\~{n}ada, 28692 Madrid, Spain\label{inst:0245}
\and University of Turin, Department of Computer Sciences, Corso Svizzera 185, 10149 Torino, Italy\label{inst:0248}
\and Dpto. de Matem\'{a}tica Aplicada y Ciencias de la Computaci\'{o}n, Univ. de Cantabria, ETS Ingenieros de Caminos, Canales y Puertos, Avda. de los Castros s/n, 39005 Santander, Spain\label{inst:0251}
\and Monash University, 10 College Walk, Monash University, Clayton, VIC 3800, Australia\label{inst:0254}
\and Center for Computational Astrophysics, Flatiron Institute, 162 Fifth Ave, New York, NY 10010, USA\label{inst:0255}
\and IRA, Medicina Radio Astronomical Station, INAF, Via Fiorentina 3513, 40059, Medicina (BO), Italy\label{inst:0260}
\and Centre d’Etudes et de Recherche de Grasse (CERGA), ACRI-ST, Avenue Nicolas Copernic, Grasse, 06130, Provence-Alpes-C\^{o}te-d’Azur, France\label{inst:0275}
\and University of Turin, Mathematical Department "G.Peano", Via Carlo Alberto 10, 10123 Torino, Italy\label{inst:0277}
\and HE Space Operations BV for European Space Agency (ESA), European Space Astronomy Centre (ESAC), Camino bajo del Castillo, s/n, 28692 Villanueva de la Ca\~{n}ada, 28692 Madrid, Spain\label{inst:0278}
\and Department of Physics and Astronomy, Johns Hopkins University, Baltimore, MD 21218, USA\label{inst:0279}
\and University of Antwerp, Onderzoeksgroep Toegepaste Wiskunde, Middelheimlaan 1, 2020 Antwerp, Belgium\label{inst:0283}
\and INAF - Osservatorio Astronomico di Capodimonte, Via Moiariello 16, 80131, Napoli, Italy\label{inst:0286}
\and Istituto Nazionale di Fisica Nucleare (INFN) -- Sezione di Napoli, Complesso Universitario di Monte Sant'Angelo, Edificio G, Via Cinthia, 80126 Napoli, Italy\label{inst:0287}
\and Instituto de Astronomia, Geof\`{i}sica e Ci\^{e}ncias Atmosf\'{e}ricas, Universidade de S\~{a}o Paulo, Rua do Mat\~{a}o, 1226, Cidade Universitaria, 05508-900 S\~{a}o Paulo, SP, Brazil\label{inst:0288}
\and State Secretariat for Education, Research and Innovation (SERI), Switzerland\label{inst:0300}
\and Department of Astronomy, California Institute of Technology, 1200 E. California Blvd., Pasadena, CA 91125, USA\label{inst:0306}
\and School of Physics and Astronomy, Tel Aviv University, Tel Aviv 6997801, Israel\label{inst:0314}
\and Dipartimento di Fisica "Ettore Pancini'', Universit\`{a} di Napoli Federico II, Via Cintia 80126, Naples, Italy\label{inst:0315}
\and Ru{\dj}er Bo\v{s}kovi\'{c} Institute, Bijeni\v{c}ka cesta 54, 10000 Zagreb, Croatia\label{inst:0316}
\and Finnish Centre for Astronomy with ESO, University of Turku, FI-20014 Turku, Finland\label{inst:0318}
\and Universit\'{e} C\^{o}te d'Azur, Observatoire de la C\^{o}te d'Azur, CNRS, Laboratoire G\'{e}oazur, Bd de l'Observatoire, CS 34229, 06304 Nice Cedex 4, France\label{inst:0322}
\and IMCCE, Observatoire de Paris, Universit\'{e} PSL, CNRS, Sorbonne Universit{\'e}, Univ. Lille, 77 av. Denfert-Rochereau, 75014 Paris, France\label{inst:0323}
\and Forest, Nature and Landscape Unit, KU Leuven, Celestijnenlaan 200E, 3001 Leuven-Heverlee, Belgium\label{inst:0332}
\and Istituto di Astrofisica e Planetologia Spaziali, Istituto Nazionale di Astrofisica, via del Fosso del Cavaliere, 100, Rome, Italy\label{inst:0333}
\and Institute of Astrophysics, FORTH, Crete, Greece\label{inst:0342}
\and Barcelona Supercomputing Center (BSC), Pla\c{c}a Eusebi G\"{u}ell 1-3, 08034-Barcelona, Spain\label{inst:0343}
\and Center for Astrophysics and Cosmology, University of Nova Gorica, Vipavska 13, 5000 Nova Gorica, Slovenia\label{inst:0345}
\and Escola de Enxe\~{n}ar\'{i}a de Telecomunicaci\'{o}n, Universidade de Vigo, Campus Lagoas-Marcosende, 36310 Vigo, Galicia, Spain\label{inst:0348}
\and Asteroid Engineering Laboratory, Lule\aa{} University of Technology, Box 848, 981 28 Kiruna, Sweden\label{inst:0351}
\and Departamento de Astrof\'{i}sica, Centro de Astrobiolog\'{i}a (CSIC-INTA), ESA-ESAC. Camino Bajo del Castillo s/n. 28692 Villanueva de la Ca\~{n}ada, Madrid, Spain\label{inst:0357}
\and Kapteyn Astronomical Institute, University of Groningen, Landleven 12, 9747 AD Groningen, The Netherlands\label{inst:0360}
\and IAC - Instituto de Astrofisica de Canarias, Via L\'{a}ctea s/n, 38200 La Laguna S.C., Tenerife, Spain\label{inst:0361}
\and Department of Astrophysics, University of La Laguna, Via L\'{a}ctea s/n, 38200 La Laguna S.C., Tenerife, Spain\label{inst:0362}
\and Millennium Institute of Astrophysics, Nuncio Monse\~{n}or Sotero Sanz 100, Of. 104, Providencia, Santiago, Chile\label{inst:0368}
\and French-Chilean Laboratory for Astronomy, IRL 3386, CNRS and U. de Chile, Casilla 36-D, Santiago, Chile\label{inst:0381}
\and Las Cumbres Observatory, 6740 Cortona Drive Suite 102, Goleta, CA 93117, USA\label{inst:0386}
\and Astronomical Observatory, University of Warsaw, Al. Ujazdowskie 4, 00-478 Warszawa, Poland\label{inst:0387}
\and SYRTE, Observatoire de Paris, Universit\'{e} PSL, CNRS, Sorbonne Universit\'{e}, LNE, 61 avenue de l'Observatoire 75014 Paris, France\label{inst:0389}
\and Kavli IPMU (WPI), UTIAS, The University of Tokyo, Kashiwa, Chiba 277-8583, Japan\label{inst:0392}
\and Universit\'{e} Rennes, CNRS, IPR (Institut de Physique de Rennes) - UMR 6251, 35000 Rennes, France\label{inst:0396}
\and Shanghai Astronomical Observatory, Chinese Academy of Sciences, 80 Nandan Road, Shanghai 200030, People's Republic of China\label{inst:0403}
\and University of Chinese Academy of Sciences, No.19(A) Yuquan Road, Shijingshan District, Beijing 100049, People's Republic of China\label{inst:0405}
\and Department of Experimental Physics, Institute of Physics, University of Szeged, D\'{o}m t\'{e}r 9, 6720 Szeged, Hungary\label{inst:0413}
\and Astrophysics Research Institute, Liverpool John Moores University, 146 Brownlow Hill, Liverpool L3 5RF, United Kingdom\label{inst:0422}
\and Institut f\"{u}r Theoretische Astrophysik, Zentrum f\"{u}r Astronomie der Universit\"{a}t Heidelberg, M\"{o}nchhofstr. 12-14, 69120 Heidelberg, Germany\label{inst:0426}
\and Institut de Recherche en Astrophysique et Plan\'{e}tologie (IRAP), CNRS, CNES, Universit\'{e} de Toulouse, France\label{inst:0429}
\and Quasar Science Resources, S.L. for European Space Agency (ESA), European Space Astronomy Centre (ESAC), Camino bajo del Castillo, s/n, 28692 Villanueva de la Ca\~{n}ada, 28692 Madrid, Spain\label{inst:0439}
\and Astronomical Institute, Faculty of Mathematics and Physics, Charles University, V Hole\v{s}ovi\v{c}k{\'a}ch 2, 180 00 Prague, Czech Republic\label{inst:0442}
\and ELTE E\"{o}tv\"{o}s Lor\'and University, Gothard Astrophysical Observatory, 9700, Szombathely, Szent Imre H. st. 112, Hungary\label{inst:0446}
\and SII for CNES Centre Spatial de Toulouse, 18 avenue Edouard Belin, 31401 Toulouse Cedex 9, France\label{inst:0449}
\and Institute of Physics and Astronomy, ELTE E\"{o}tv\"{o}s Lor\'and University, H-1117, P\'azm\'any P\'eter s\'et\'any 1A, Budapest, Hungary\label{inst:0456}
\and Dribia Data Research S.L., Pg. de Gr\`acia, 55, 3r 4a, 08007 Barcelona\label{inst:0459}
\and Department of Computer Science and Applied Mathematics, Weizmann Institute of Science, Rehovot 7610001, Israel\label{inst:0477}
\and GEPI, Observatoire de Paris, Universit\'{e} PSL, CNRS, 5 Place Jules Janssen, 92190 Meudon, France\label{inst:0499}
\and F.R.S.-FNRS, Rue d'Egmont 5, 1000 Brussels, Belgium\label{inst:0503}
\and Villanova University, Department of Astrophysics and Planetary Science, 800 E Lancaster Avenue, Villanova PA 19085, USA\label{inst:0504}
\and INAF - Osservatorio Astronomico di Brera, via E. Bianchi, 46, 23807 Merate (LC), Italy\label{inst:0506}
\and National Astronomical Observatory of Japan, 2-21-1 Osawa, Mitaka, Tokyo 181-8588, Japan\label{inst:0508}
\and Departamento de F\'{\i}sica, Ingenier\'{\i}a de Sistemas y Teor\'{\i}a de la Se\~{n}al, Universidad de Alicante, Carr. San Vicente del Raspeig, s/n, 03690 San Vicente del Raspeig, Alicante, Spain\label{inst:0538}
\and Telespazio Germany for European Space Agency (ESA), European Space Operations Centre (ESOC), Robert-Bosch Strasse 5, 64293 Darmstadt, Germany\label{inst:0544}
\and Department of Particle Physics and Astrophysics, Weizmann Institute of Science, Rehovot 7610001, Israel\label{inst:0545}
\and Centre de Donn\'{e}es Astronomique de Strasbourg, Strasbourg, France\label{inst:0547}
\and Department of Systems Innovation, University of Tokyo, Tokyo, 113-8656, Japan\label{inst:0549}
\and Research Software Engineering, Newcastle University, Newcastle upon Tyne,  NE4 5TG, England, United Kingdom\label{inst:0554}
\and Astrophysics Group, Department of Physics and Astronomy, University of Exeter, Exeter EX4 4QL, United Kingdom\label{inst:0555}
\and naXys, Department of Mathematics, University of Namur, Rue de Bruxelles 61, 5000 Namur, Belgium\label{inst:0562}
\and Harvard-Smithsonian Center for Astrophysics, 60 Garden St., MS 15, Cambridge, MA 02138, USA\label{inst:0563}
\and H H Wills Physics Laboratory, University of Bristol, Tyndall Avenue, Bristol BS8 1TL, United Kingdom\label{inst:0571}
\and Escuela Superior de Ingenier\'{i}a y Tecnolog\'{i}a - Universidad Internacional de la Rioja, Spain\label{inst:0581}
\and Applied Physics Department, Universidade de Vigo, 36310 Vigo, Spain\label{inst:0589}
\and Centro de Investigaci\~{o}n Mari\~{n}a, Universidade de Vigo, CIM/GEOMA, 36310 Vigo, Galicia, Spain\label{inst:0590}
\and University of Hertfordshire, Hertfordshire, United Kingdom\label{inst:0596}
\and Astrophysics Division, National Centre for Nuclear Research, Pasteura 7, 02-093, Warsaw, Poland\label{inst:0608}
\and Sorbonne Universit\'{e}, CNRS, UMR7095, Institut d'Astrophysique de Paris, 98bis bd. Arago, 75014 Paris, France\label{inst:0610}
\and Department of Earth and Planetary Sciences, Tel Aviv University, Tel Aviv 6997801, Israel\label{inst:0611}
}
\vfill

\date{}

\abstract
    {The Local Group is the only galaxy system where individual stars can be resolved across environments from dwarf satellites to Milky Way-mass galaxies. \gaia DR4 delivers substantially improved astrometric and spectroscopic capabilities compared to DR3, opening a new regime for spatially resolved dynamical studies of the Magellanic Clouds and the Andromeda system.}
    {This paper assesses \gaia DR4 performance in the dynamical regime using the Large and Small Magellanic Clouds (LMC and SMC) and the Andromeda system (M31 and M33), which span distances of $\sim50$-$850$~kpc and serve as calibrated benchmarks. It quantifies the advances of DR4 over previous releases and explores the new dynamical information that can be extracted, while also characterising the remaining observational limitations.}
    {Clean stellar samples for the four galaxies were constructed using a neural network classifier to remove Milky Way foreground contamination. The resulting datasets were compared with \gaia DR3, focussing on improved astrometry, expanded line-of-sight velocity coverage, and sources recovered from dedicated Service Interface Function (SIF) images that enable measurements in regions too dense for standard processing.}
    {\gaia DR4 shows marked improvements over DR3, reducing scanning-law-induced systematics and enabling more reliable kinematic modelling. The LMC shows evidence consistent with a warped disc, while the SMC exhibits a dominant approximately radial expansion pattern. Disc rotation is detected in M31 and M33, enabling revised systemic motions and rotation curves, while different photometric selections were used to explore their morphological structures. The SIF observations allowed us to extend the stellar census in crowded regions, although with reduced astrometric precision. GSP-Spec provides temperatures, metallicities, and $\alpha$ abundances for thousands of LMC stars, opening up new opportunities for chemodynamical studies, although a dedicated calibration is needed. The XP spectra reach much larger samples, but generic regression methods do not yet provide sufficient abundance precision for these faint populations.}
    {This paper demonstrates major advances of \gaia DR4 in mapping the internal dynamics of nearby galaxies and probing previously inaccessible crowded regions. Together with expanded spectroscopic information, DR4 provides a powerful dataset for investigating the dynamical evolution of the Magellanic Clouds and the Andromeda system, whose full potential will benefit from further spectroscopic calibration and analysis.}


\maketitle
\nolinenumbers

\section{Introduction}
\label{sec:introduction}

The Local Group is the only nearby galaxy system where individual stars can be resolved across the full mass spectrum from dwarf satellites to Milky Way-mass (MW-mass) galaxies. Extending over only a few megaparsecs, it is dominated by a small number of large galaxies and their satellite systems and therefore offers a uniquely detailed, low-density environment for studying galaxy formation and evolution \citep{mateo98, vanderbergh99, mcconnachie12}. Within this setting, the Local Group contains two key dynamical regimes that are particularly well suited for detailed study with modern astrometric data: (i) the strongly interacting, nearby pair formed by the Large and Small Magellanic Clouds (LMC and SMC) and (ii) the more massive external system of Andromeda (M31) and its companion Triangulum (M33). Together, these systems probe galaxy interaction and evolution across a range of mass scales and environments.

The LMC, at $D \sim 49.5$~kpc \citep{pietrzynski19}, is a barred, asymmetric dwarf spiral characterised by a warped disc \citep{vandermarel01, Choi2018, jimenez-arranz25a}, a tilted and off-centre bar \citep{Zaritsky2004}, and a prominent one-armed spiral structure \citep{Ruiz-Lara20}. The SMC, at $D \sim 62.8$~kpc \citep{cionivdm00}, is a lower-mass dwarf irregular with a disturbed morphology, significant line-of-sight depth and complex internal kinematics \citep{hatzidimitriou89, stanimirovic04, subramanian-subramanian12}. Both galaxies are clearly out of equilibrium, consistent with strong tidal interactions over the past few Gyr. At larger distances, M31 at $D \sim 785$~kpc \citep{2005MNRAS.356..979M} is an SA(s)b galaxy with weak spiral arms, a prominent ring at $\sim 10$~kpc and extended stellar loops and streams \citep{ferguson02, ibata05}. Its companion M33 at $D \sim 840$~kpc \citep{2023ApJ...951..118B} is a late-type spiral showing evidence of tidal perturbations associated with a hypothetical past interaction with M31 \citep{mcconnachie09, putman09, semczuk18}, although the orbital history of the M31--M33 system remains uncertain \citep{wu25, patel26}.

The \gaia mission has progressively transformed the view of these systems. The \gaia DR2 Performance Verification Paper (PVP) \citet{helmi18} transformed the study of the LMC and SMC dynamics by providing proper motions for millions of individual stars, while the \gaia EDR3 PVP \citet{luri20} extended these analyses to different stellar populations. \gaia DR3 enlarged the samples further and supplied both line-of-sight velocities and low-resolution XP spectra with astrophysical parameters \citep{jimenez-arranz23a, jimenez-arranz23b, 2023A&A...674A..33G}. Key limitations emerged: the XP coverage was restricted to $G \lesssim 17.65$~mag, the parallax zero-point exhibited a scan-law-dependent sawtooth pattern, and crowded field regions suffered from severe source confusion. For M31 and M33, whose systemic proper motions had previously been measured using HST and VLBA observations, respectively \citep{sohn12,brunthaler05}, \gaia DR2 provided the first opportunity to investigate their motions using a large and homogeneous all-sky astrometric dataset \citep{vdm19}. Subsequent studies based on \gaia DR3 further exploited this capability and investigated the impact of systematic uncertainties on these measurements \citep{2021salomon,hammer21,evans23,rusterucci24}.

\gaia DR4 represents a significant step forward from DR3, driven by the extended mission baseline, the denser quasar (QSO) anchoring of the Celestial Reference Frame 4 (CRF4), expanded RVS and XP coverage, and larger sample sizes. The longer baseline reduces the random component of proper motion uncertainty, the denser QSO anchoring cuts the systematic floor (Gaia Collaboration, Gerlach, E., et al., in prep.), and the RVS and BP/RP spectra extend to fainter magnitudes than the DR3 limit \citep{DR4-DPACP-297}. These improvements have a direct bearing on chemodynamical studies: membership selection reaches substantially fainter magnitudes, kinematic maps are less contaminated, and chemical abundance maps become feasible for larger samples.

The four target galaxies span $\sim 50$--$850$~kpc and provide the range of distances, metallicities, crowding conditions, and dynamical states needed to test these capabilities in a controlled way. Because each galaxy is individually well characterised, it serves as a calibrated benchmark: a measurement that fails in a well-understood system signals a survey limitation rather than an astrophysical uncertainty. This PVP exploits that property to separate fundamental performance floors from observational biases, identifying where \gaia DR4 extends the chemodynamical frontier and where caution is required.

The paper is organised as follows. Section~\ref{sec:data} describes the sample selection and validation. Section~\ref{sec:observ} compares the new \gaia DR4 dataset with \gaia DR3 in the observable space. Section~\ref{sec:internal_kinem} investigates the internal kinematics of the Local Group galaxies. Section~\ref{sec:cf} assesses the performance in the LMC and SMC crowded field regions. Section~\ref{sec:limitations} discusses the limitations of the dataset and summarises the lessons learned. Section~\ref{sec:legacy} describes the legacy datasets and data products associated with this PVP. Section~\ref{sec:conclusions} presents the main conclusions.

\section{Sample selection}
\label{sec:data}

This section outlines the construction of the samples used in this study. The selection proceeded in two stages. First, Sect.~\ref{subsec:spatial_sel} details the spatial cuts used to construct base samples for the LMC, SMC, M31, and M33, selecting sources in the direction of each galaxy. Second, Sect.~\ref{subsec:classifier} describes the machine learning filter applied to each sample to remove MW foreground contamination and background objects. Sect.~\ref{subsec:validation} evaluates the completeness of the clean samples and quantifies the contamination fraction in each one.

\subsection{Spatial selection}
\label{subsec:spatial_sel}

We applied a broad angular-cone selection on the sky to construct base samples of \gaia sources aligned with the LMC, the SMC, M31, and M33. We restrict the selection to the \texttt{gaia\_source} table rather than the larger DR4 ``all'' tables, as it provides a homogeneous sample with astrometric solutions from the primary AGIS processing, prioritising astrometric reliability and homogeneity for the kinematic analyses presented here.

For the LMC (SMC), we selected sources within $15^\circ$ ($10^\circ$) of the LMC (SMC) centre and impose $G < 20.5$\,mag. This magnitude limit is chosen to restrict the sample to sources with sufficiently precise astrometric measurements for our kinematic analyses. The adopted centres are $(\alpha_0,\delta_0) = (81.28^\circ, -69.78^\circ)$ for the LMC from \citet{vandermarel01} and $(\alpha_0,\delta_0) = (12.75^\circ, -73.12^\circ)$ for the SMC from \citet{gonidakis09}. These selections yield 20~005~601 LMC sources and 4~231~915 SMC sources.

For M31, we selected sources within $2.5^\circ$ of $(\alpha_0,\delta_0) = (10.68^\circ, 41.27^\circ)$ from \citet{vdm19}, obtaining 275~579 sources. For M33, we select sources within $1.5^\circ$ of $(\alpha_0,\delta_0) = (23.46^\circ, 30.66^\circ)$ from \citet{vdm19}, obtaining 67~105 sources. The ADQL queries used to reproduce each selection are provided in Appendix~\ref{app:queries}, while Table~\ref{table:centre_distances} summarizes the adopted centres (and distances) used throughout this work.

\begingroup
\setlength{\tabcolsep}{8pt}
\renewcommand{\arraystretch}{1.15}
\begin{table}
\caption{Adopted centres and distances of the LMC, SMC, M31, and M33 used throughout this work. }
\centering
\begin{tabular}{lccc}
\hline\hline
 & $\alpha_0$ ($^\circ$) & $\delta_0$ ($^\circ$) & Distance (kpc) \\
\hline
LMC & 81.28 & $-69.78$ & 49.6 \\
SMC & 12.75 & $-73.12$ & 62.8 \\
M31 & 10.68 & 41.27 & 785 \\
M33 & 23.46 & 30.66 & 840 \\
\hline
\end{tabular}
\tablefoot{Centre coordinates are taken from \citet{vandermarel01,gonidakis09,vdm19}, and distances from \citet{pietrzynski19,cionivdm00,2005MNRAS.356..979M,2023ApJ...951..118B}. For the LMC, in this work we additionally report a new centre,
$(\alpha_0,\delta_0)=(80.98^{+0.33}_ {-0.07}\,^\circ,-69.30^{+0.04}_ {-0.14}\,^\circ)$,
derived from a fit to the rotation model (Sect.~\ref{subsec:LMC_inplane}).}
\label{table:centre_distances}
\end{table}
\endgroup

\subsection{Decontamination of MW foreground stars}
\label{subsec:classifier}

We defined a machine learning selection strategy to separate LMC, SMC, M31, and M33 stars from MW foreground contamination. Because these populations overlap strongly in individual astrometric or photometric dimensions, we use a multi-dimensional classifier approach tuned for each sample.

\subsubsection{LMC/SMC classifier}
\label{subsubsec:XMC_classif}

We obtained \textit{clean} LMC and SMC samples following the same methodology as \citet{jimenez-arranz23a, jimenez-arranz23b} for \gaia DR3, based on neural networks. We constructed supervised classifiers with the Multi-layer Perceptron implementation from \texttt{scikit-learn} \citep[][]{sklearn} and trained them on Gaia Object Generator (GOG) simulations \citep{luri14} available in the \texttt{gaiadr4.gaia\_source\_simulation} table of the \gaia archive. Because these simulations include the LMC and SMC, they provide a realistic \gaia DR4-like training set, which we built by applying the spatial selection from Sect.~\ref{subsec:spatial_sel} directly to them\footnote{The DR3 and DR4 classifiers use the same neural-network architecture, but are trained on different samples appropriate to each data release. Consequently, their classification performance may differ.}.

Each neural network classifier takes 11 \gaia astrometric and photometric observables as input: positions, parallaxes and their uncertainties, proper motions and their uncertainties, and the $G$, $G_{\text{BP}}$, and $G_{\text{RP}}$ magnitudes. The network has three hidden layers (of six, three and two neurons each) and one output node that returns a membership score, expressed as $S$. Sources with $S\approx1$ are likely LMC or SMC members; those with $S\approx0$ are likely contaminants. We refer to \citet{jimenez-arranz23a, jimenez-arranz23b} for full methodological details.

After training, we applied each classifier to its base sample (Sect.~\ref{subsec:spatial_sel}) to obtain a score $S$ for every source\footnote{\label{fn:score}The archive publishes $S$ in the \texttt{gaiadr4.lmc\_smc\_members} table for the LMC/SMC and in the \texttt{gaiadr4.m31\_m33\_members} table for M31/M33.}. Figure~\ref{fig:score_dist} shows the LMC score distribution. It has two peaks near $0$ (MW) and $1$ (LMC), with a relatively flat tail of intermediate scores between them. The SMC classifier behaves analogously.

We converted the continuous score, $S$, into a binary classification by thresholding at $S_{\mathrm{cut}}$. Sources with $S > S_{\mathrm{cut}}$ are LMC or SMC members; those with $S < S_{\mathrm{cut}}$ are MW contaminants. Lower thresholds retain more genuine stars but admit more MW interlopers; higher thresholds produce cleaner samples at the cost of completeness.

We adopted $S_{\mathrm{cut}} = 0.01$, the value proposed by \citet{jimenez-arranz23a, jimenez-arranz23b} for the LMC and SMC `complete' sample. In this work, however, we refer to this selection as the `clean' sample, since we adopt only a single sample and do not distinguish between `complete' and `clean' selections. More restrictive values as in the cited works would remove a significant fraction of stars from the outskirts of the proper motion distribution, introducing biases in the spatial distribution and selection artifacts in the kinematics \citep{scholch25}. We therefore defined the clean LMC and SMC samples by applying $S > 0.01$ to their base samples, yielding 14~013~185 LMC sources and 2~356~728 SMC sources. Table~\ref{table:summary_astrom} lists the median astrometric and spectroscopic properties of both clean samples.

This approach improves upon the clean \gaia EDR3 sample of \citet{luri20}, which relied solely on proper motion selections. The neural network classifiers increase completeness without raising MW contamination \citep[see][]{jimenez-arranz23a, jimenez-arranz23b}. We trained one network for the LMC and another for the SMC.

\begingroup
\setlength{\tabcolsep}{7pt}
\renewcommand{\arraystretch}{1.2}
\begin{table*}
\caption{Comparison of the LMC, SMC, M31, and M33 clean samples.}
\centering
\begin{tabular}{lcccccccccc}
\hline
\hline
                               &
$N$                            &
$N_{V\mathrm{los}}$            &
$\tilde{\varpi}$               &
$\mathrm{MAD}~[\varpi]$        &
$\tilde{\mu_{\alpha*}}$        &
$\mathrm{MAD}~[\mu_{\alpha*}]$ &
$\tilde{\mu_{\delta}}$         &
$\mathrm{MAD}~[\mu_{\delta}]$  &
$\tilde{V_{\mathrm{los}}}$     &
$\mathrm{MAD}~[V_{\mathrm{los}}]$
\\ \hline
LMC  & 14~013~185 & 209~766 & 0.021 & 0.120 & 1.802 & 0.206 &  0.334  & 0.313 &  264.1       & 22.2    \\
SMC  & 2~356~728  & 31~659 &  0.020 & 0.113 & 0.700 & 0.165 & -1.234  & 0.109 &  147.8       & 20.1    \\
M31  & 52~190     & 33  &  0.085    & 0.778 & 0.006 & 0.649 & -0.132  & 0.729 & -235.3       & 65.7    \\
M33  & 28~236     & 22 & 0.016      & 0.536 & 0.049 & 0.337 &  0.003  & 0.323 & -128.5       & 48.8    \\
\hline
\end{tabular}
\tablefoot{From left to right: total number of sources ($N$), number of sources with line-of-sight velocity measurements ($N_{V\mathrm{los}}$), and median (\textasciitilde) astrometric and spectroscopic properties with their median absolute deviations (MAD), namely parallax (after applying the bias correction, $\varpi$), proper motions $(\mu_{\alpha*}, \mu_\delta)$, and line-of-sight velocity $V_{\mathrm{los}}$. Parallaxes are in mas, proper motions in \masyrnospace, and line-of-sight velocities in \kmsnospace.}
\label{table:summary_astrom}
\end{table*}
\endgroup

To interpret how the classifiers compute $S$, we analysed SHapley Additive exPlanations \citep[SHAP;][]{2017arXiv170507874L}, which quantify each feature's contribution to the model output and reveal the decision logic. Figure~\ref{fig:shap} (top panels) shows the results for a random subsample of 10~000 test-set stars; colour encodes the feature value and the position along the $x$-axis shows the SHAP value.

We ordered the features by mean absolute SHAP value. The spread along the $x$-axis indicates how strongly each feature influences the score: for example, low $G_{\text{RP}}$ values (blue) push predictions toward one class, while high values (red) push them toward the other. This analysis clarifies which features drive the classifiers' decisions and provides interpretability that complex models often lack. Proper motions ($\mu_{\alpha*}$ and $\mu_\delta$) dominate for both the LMC and SMC classifiers.

\subsubsection{M31/M33 classifier}
\label{subsubsec:M3X_classif}

Unlike the LMC and SMC classifiers, there are no GOG simulations available for M31 and M33 from which to construct a training set. The training set was therefore constructed with an unsupervised method following the approach of \citet{scholch26}, originally developed for LMC-SMC bridge stars in \gaia DR3. A neural network classifier was then trained on these sets and applied to all stars in the M31 and M33 footprints, following the same procedure as for the LMC and SMC classifiers (Sect.~\ref{subsubsec:XMC_classif}).

We started from the M31 and M33 base samples (Sect.~\ref{subsec:spatial_sel}) and fed their \gaia astrometric and photometric observables, namely sky positions, parallaxes and uncertainties, proper motions and uncertainties, and $G$, $G_{\text{BP}}$, and $G_{\text{RP}}$ magnitudes, into a UMAP model \citep{2018arXiv180203426M}. We applied UMAP separately to each galaxy, producing one 2D embedding for M31 and another for M33. These embeddings cluster stars with similar astrometric and photometric properties, separating galaxy members from contaminants (Fig.~\ref{fig:umap}). The separation is clearer for M33 than for M31. For each galaxy we delineated a region in the embedding with a red polygon and adopted it as the UMAP-based training sample.

We trained separate neural networks for M31 and M33 using these training samples. For the negative class, we randomly selected MW foreground stars from the \gaia footprint of each galaxy. Using the same astrometric and photometric features as the LMC and SMC classifiers (Sect.~\ref{subsubsec:XMC_classif}), we built a network with two hidden layers (of 64 and 32 neurons) and one output node that returns a score $S\in[0,1]$\textsuperscript{\footref{fn:score}}. Values near 1 indicate likely galaxy members; values near 0 indicate MW foreground contamination.

In addition to the circular spatial selection described in Sect.~\ref{subsec:spatial_sel}, we applied an elliptical spatial cut to isolate each galaxy and exclude MW sources from its outskirts. We adopted axis ratios of $q = 1/2$ and $q = 0.5/0.7$, with position angles of $53^\circ$ and $65^\circ$ for M31 and M33, respectively. These cuts yield elliptical-cut subsamples of 114~657 M31 sources and 32~595 M33 sources. We applied the neural network classifiers to these elliptical-cut subsamples, not to the full circular-cone base samples from Sect.~\ref{subsec:spatial_sel}. Adopting $S_{\mathrm{cut}} = 0.01$ (as for the LMC and SMC), we defined the final clean samples: 52~190 sources for M31 and 28~236 sources for M33. Table~\ref{table:summary_astrom} lists their median astrometric and spectroscopic properties.

Figure~\ref{fig:shap} (bottom panels) shows the SHAP distributions for M31 and M33. For M31, $G_{\text{RP}}$ is the dominant feature; for M33, sky position ($\alpha$ and $\delta$) dominates.

\subsection{Validation of the classifiers}
\label{subsec:validation}

We assessed the completeness and MW contamination in all four clean samples. Section~\ref{subsubsec:XMC_validation} covers the LMC and SMC; Sect.~\ref{subsubsec:M3X_validation} covers M31 and M33.

Figure~\ref{fig:class_MW} compares sky density distributions for the clean samples ($S>S_{\mathrm{cut}}=0.01$) and MW samples ($S \leq S_{\mathrm{cut}}=0.01$). The classifiers remove most MW contamination from the clean samples, demonstrating strong separation between Galactic and extragalactic sources. However, the MW panels show overdensities in the most crowded regions of each galaxy, likely caused by source confusion and blending in high-density environments. Despite this localized effect, the classifiers retain high overall purity. We quantify this trend below.

\subsubsection{LMC/SMC clean samples}
\label{subsubsec:XMC_validation}

We evaluated the LMC–MW and SMC–MW classifiers using Receiver Operating Characteristic (ROC) curves and the corresponding Area Under the Curve (AUC) values following \citet{jimenez-arranz23a, jimenez-arranz23b}. The ROC curve shows the trade-off between true and false positive rates across thresholds; the AUC summarises overall performance \citep[$1$ = perfect separation, $0.5$ = random, e.g.][]{powers20}.

Figure~\ref{fig:roc} shows the LMC results; the SMC classifier performs identically. The top panel is the ROC curve with AUC $= 0.9997$, indicating excellent separation between LMC and MW stars in the simulated test sample. The bottom panel is the precision–recall curve (AUC $= 0.9997$), which is particularly informative for imbalanced data. Precision is the fraction of true positives among stars classified as LMC; recall is the fraction of true LMC stars recovered. Both curves illustrate the precision–recall trade-off as the threshold varies. These near-perfect results apply to the simulated test subset only.

We assessed the classifier on real data using the independent \gaia DR4 RR Lyrae catalogue \citep{DR4-DPACP-274} as a truth sample. These tracers have reliable distances, making them well suited for completeness estimates. Starting from 221~013 \gaia DR4 RR Lyrae stars, we applied the same $15^\circ$ ($10^\circ$) radius cuts as in the base sample (Sect.~\ref{subsec:spatial_sel}), together with distance cuts of 40 (55) kpc for the LMC (SMC). This yields final validation samples of 32~445 LMC and 4~170 SMC RR Lyrae stars. These samples provide a direct measurement of completeness, defined as the fraction of true LMC and SMC stars recovered by our classifier. Table~\ref{table:validation} summarises the cross-match between our clean samples and the RR Lyrae validation samples. We recovered 30~866 LMC and 3~961 SMC RR Lyrae stars, corresponding to a completeness of $\sim$95\%.

\begingroup
\setlength{\tabcolsep}{10pt}
\renewcommand{\arraystretch}{1.2}
\begin{table}
\caption{Cross-matches between the LMC and SMC clean samples and the corresponding \gaia DR4 RR Lyrae validation samples.}
\centering
\begin{tabular}{lcc}
\hline \hline
         & RR Lyrae & Completeness \\ \hline
LMC      & 30~866   & 95.1\%       \\
SMC      &  3~961   & 95.0\%       \\ \hline
\end{tabular}
\tablefoot{The completeness is calculated relative to the total number of RR Lyrae stars in each validation sample, corresponding to 32~445 and 4~170 stars in the LMC and SMC, respectively.}
\label{table:validation}
\end{table}
\endgroup

To assess MW contamination, we use \gaia DR4 line-of-sight velocities, available only for a bright subset of the full sample (Table~\ref{table:summary_astrom}). These velocities have distinct mean values for the LMC and SMC and the MW and were not used in the classification, providing an independent check. Figure~\ref{fig:vlos_XMC} shows line-of-sight velocity histograms for stars classified as LMC ($S>0.01$, first panel) and MW ($S \leq 0.01$, second panel) in the LMC base sample, and for SMC ($S>0.01$, third panel) and MW ($S \leq 0.01$, fourth panel) in the SMC base sample. We estimate MW contamination at approximately $2\%$ for both the LMC and SMC clean samples, using a simple separation at $V_{\mathrm{los}} < 125$ ($75$) \kms for the LMC (SMC). This estimate is a lower limit, however, because stars with measured line-of-sight velocities are limited to the bright end ($G \lesssim 17$).

\subsubsection{M31/M33 clean samples}
\label{subsubsec:M3X_validation}

We evaluated the M31/M33 classifier with ROC and precision–recall curves. We obtained AUC values of $0.9994$ for the ROC and $0.9993$ for the precision–recall curve in M31, and $0.9998$ for both metrics in M33. The curves for both galaxies are similar to the LMC result in Fig.~\ref{fig:roc}. Because of the large distances to M31 and M33, \gaia detects too few RR Lyrae stars and Cepheids in these galaxies for the same completeness analysis to be feasible. Thus, we could not use them to assess the completeness of the clean samples.

Only very small subsamples of stars in the M31 and M33 clean samples have line-of-sight velocity measurements (33 and 22 sources, respectively). Figure~\ref{fig:vlos_M3X} shows line-of-sight velocity histograms for stars classified as M31 ($S>0.01$, first panel) and MW ($S \leq 0.01$, second panel) in the M31 base sample, and for M33 ($S>0.01$, third panel) and MW ($S \leq 0.01$, fourth panel) in the M33 base sample. We estimated MW contamination at approximately $15\%$ ($18\%$) for the M31 (M33) clean sample, adopting simple separations at $V_{\mathrm{los}} > -150$ ($-85$) \kmsnospace. This estimate is an upper limit, however, because the velocity subsample is very limited, biased toward bright stars ($G \lesssim 17$), and may preferentially include brighter MW contaminants. See the left panels of Fig.~\ref{fig:class_MW}.

\section{\gaia observable space}
\label{sec:observ}

\begin{figure*}
    \centering
    \includegraphics[width=0.48\textwidth]{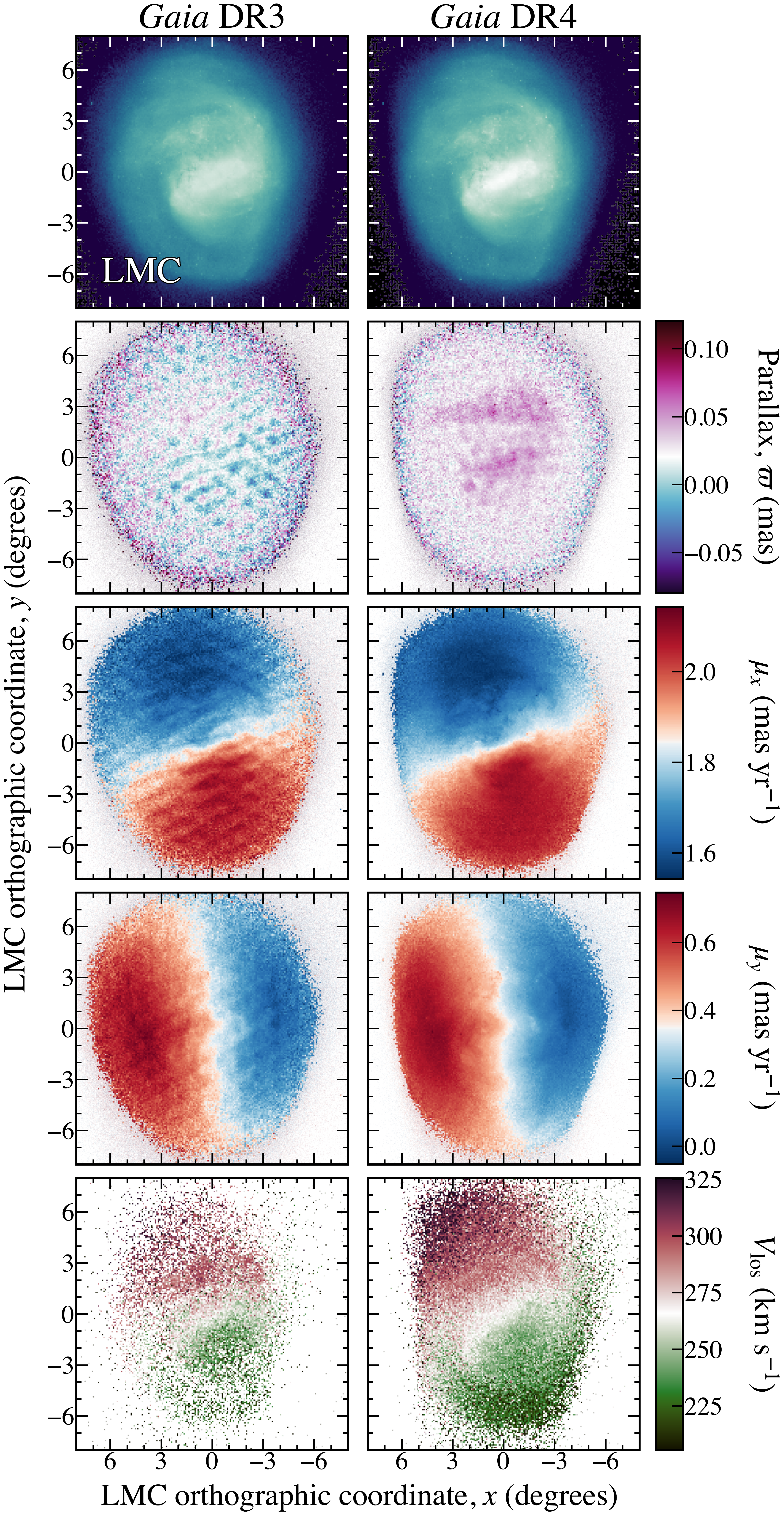}
    \hspace{0.5cm}
    \includegraphics[width=0.48\textwidth]{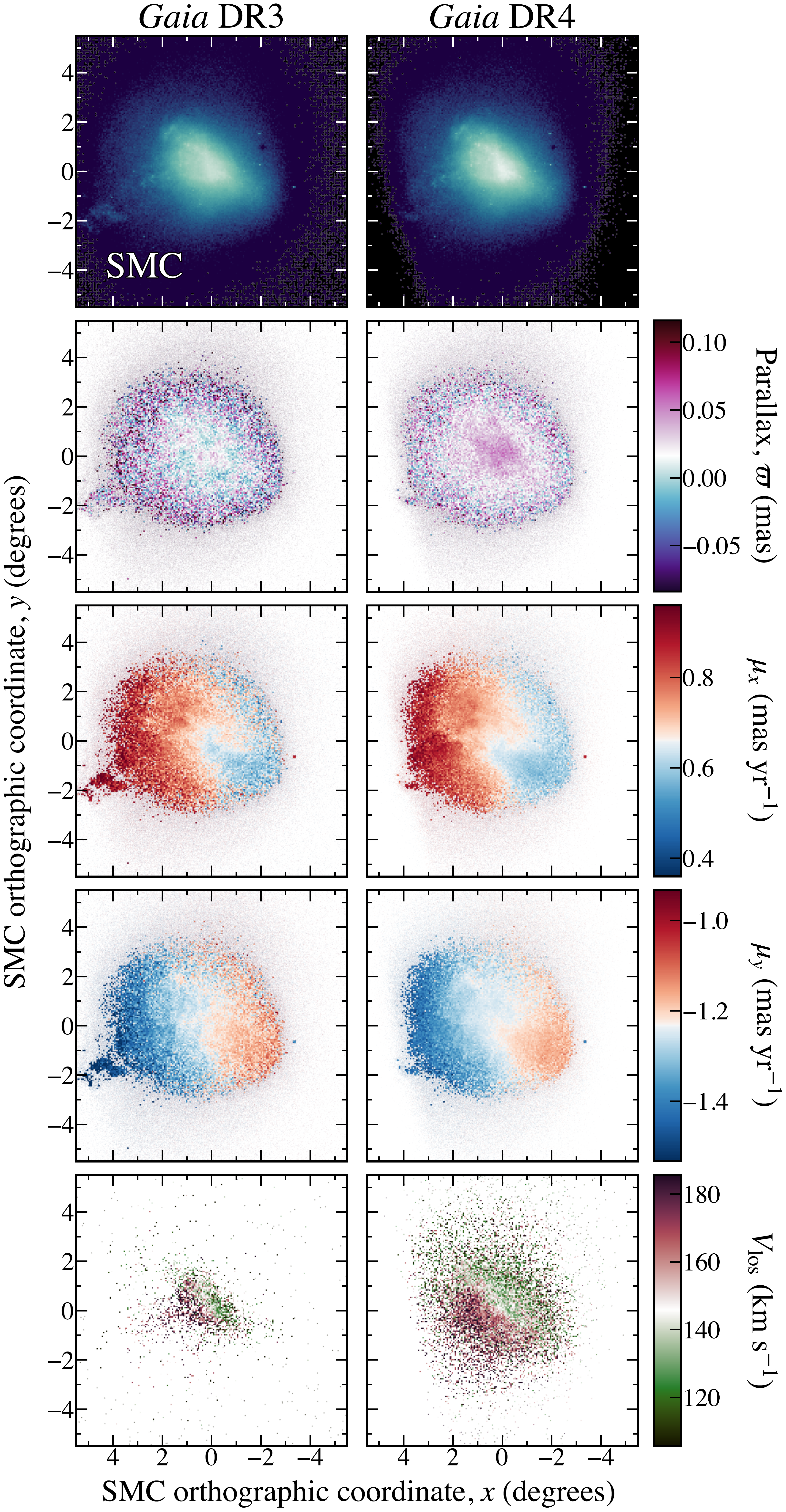}
    \caption{Comparison of the \gaia DR3 (first and third columns) and DR4 (second and fourth columns) datasets, with the left panels showing the LMC and the right panels the SMC. From top to bottom: maps of stellar density, median parallax $\varpi$ (after applying the bias correction), proper motions in the $x$ and $y$ directions ($\mu_x, \mu_y$), and line-of-sight velocity $V_{\mathrm{los}}$. In the density maps, brighter colours indicate regions of higher stellar density. In the parallax maps, the colour bar is centred on the expected mean values, corresponding to $0.020$~mas \citep[$D_{\text{LMC}}\sim 49.5$ kpc,][]{pietrzynski19} for the LMC, and $0.016$~mas \citep[$D_{\text{SMC}}\sim 62.8$ kpc,][]{cionivdm00} for the SMC, respectively. In the proper motion and line-of-sight velocity maps, the colour bars for the LMC are centred on the values derived from the 3D modelling (see Sect.~\ref{subsec:LMC_inplane}), namely $1.843$~\masyrnospace, $0.347$~\masyrnospace, and $265.6$~\kmsnospace, respectively. For the SMC, the colour bars are centred on the median values measured within the innermost $0.5$ kpc region, corresponding to $0.660$~\masyrnospace, $-1.233$~\masyrnospace, and $145.6$~\kmsnospace, respectively. For the astrometric (spectroscopic) maps, regions with at least 20 (10) stars, respectively, are shown as maps; regions with fewer stars are instead plotted as semi-transparent (solid) individual points. All panels are presented in an orthographic Cartesian coordinate system $(x, y)$ centred on the LMC and SMC, with $(\alpha_0,\delta_0) = (81.28^\circ, -69.78^\circ)$ and $(\alpha_0,\delta_0)=(12.75^\circ, -73.12^\circ)$, respectively.}
    \label{fig:XMC_observables}
\end{figure*}

We compare astrometric and spectroscopic measurements for the LMC, SMC, M31, and M33 from \gaia DR3 to \gaia DR4, with the LMC line-of-sight velocity sample growing from $\sim 31\,\mathrm{k}$ to $\sim 210\,\mathrm{k}$ sources to illustrate the scale of the DR4 improvement. For the LMC and SMC, the DR3 comparison sources come from the complete samples of \citet{jimenez-arranz23a} and \citet{jimenez-arranz23b}, constructed with the same selection strategy and score threshold ($S_{\text{cut}}=0.01$) used in this work. For M31 and M33, we applied the same selection strategy described in Sect.~\ref{subsubsec:M3X_classif}, recovering 48~361 and 19~863 sources, respectively.

Following the \gaia DR2 \citep[][]{helmi18} and \gaia EDR3 \citep[][]{luri20} PVPs that analysed the LMC and SMC, we adopt the orthographic projection of the standard celestial coordinates $(x,y)$ and proper motions $(\mu_x,\mu_y)$. This representation facilitates the interpretation of proper motions in terms of internal velocities. The projection maps positions on the celestial sphere onto a tangent plane viewed at infinite distance, preserving relative directions on the sky and providing a locally Cartesian description of both positions and proper motions. The orthographic centres coincide with those used in the spatial selection of the base sample (see Sect.~\ref{subsec:spatial_sel}): $(\alpha_0,\delta_0) = (81.28^\circ, -69.78^\circ)$ for the LMC, $(12.75^\circ, -73.12^\circ)$ for the SMC, $(10.68^\circ, 41.27^\circ)$ for M31, and $(23.46^\circ, 30.66^\circ)$ for M33. Mathematical details are provided in Appendix~\ref{subapp:orth}.

\begin{figure*}
    \centering
    \includegraphics[width=0.48\textwidth]{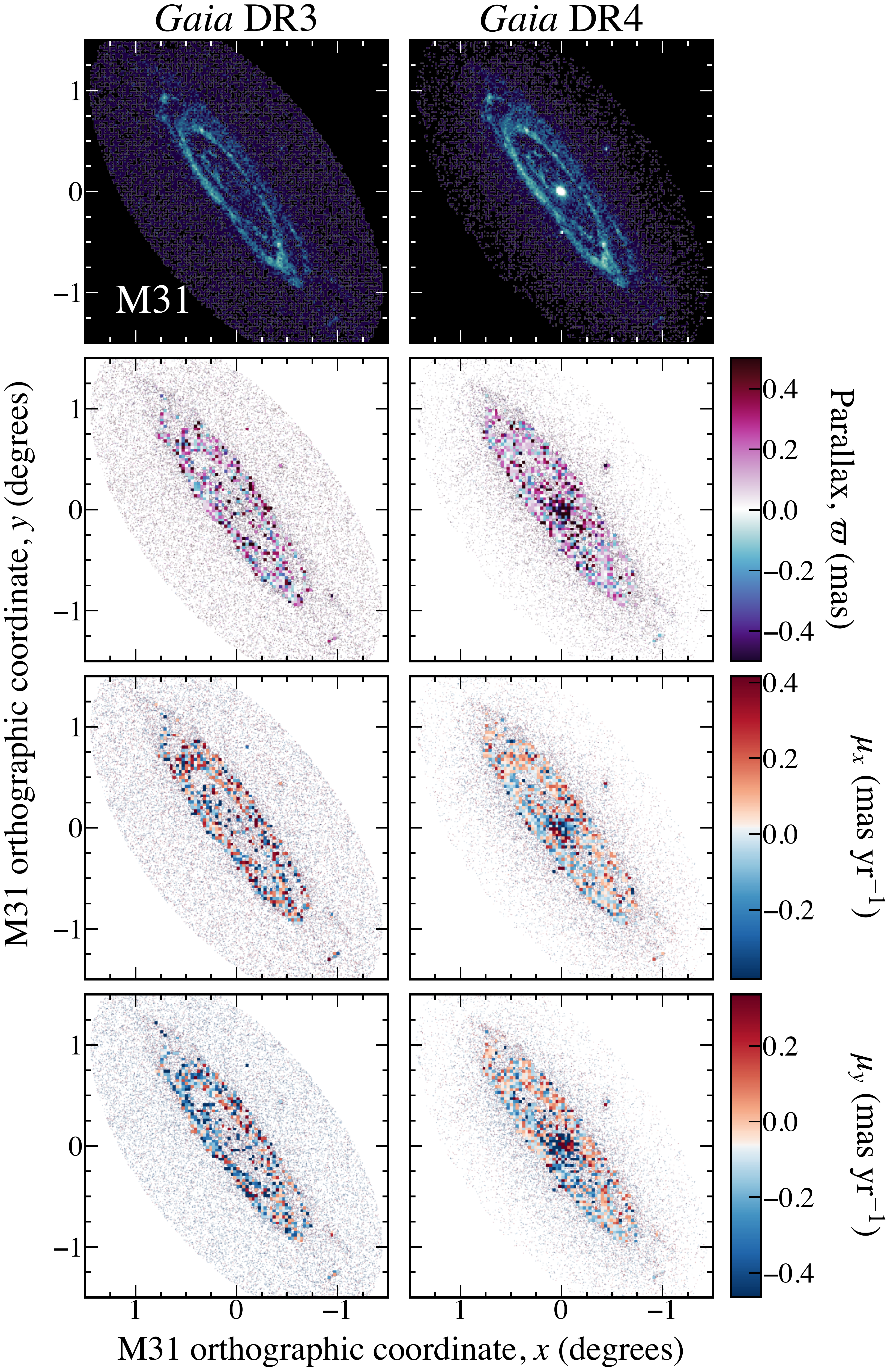}
    \hspace{0.5cm}
    \includegraphics[width=0.48\textwidth]{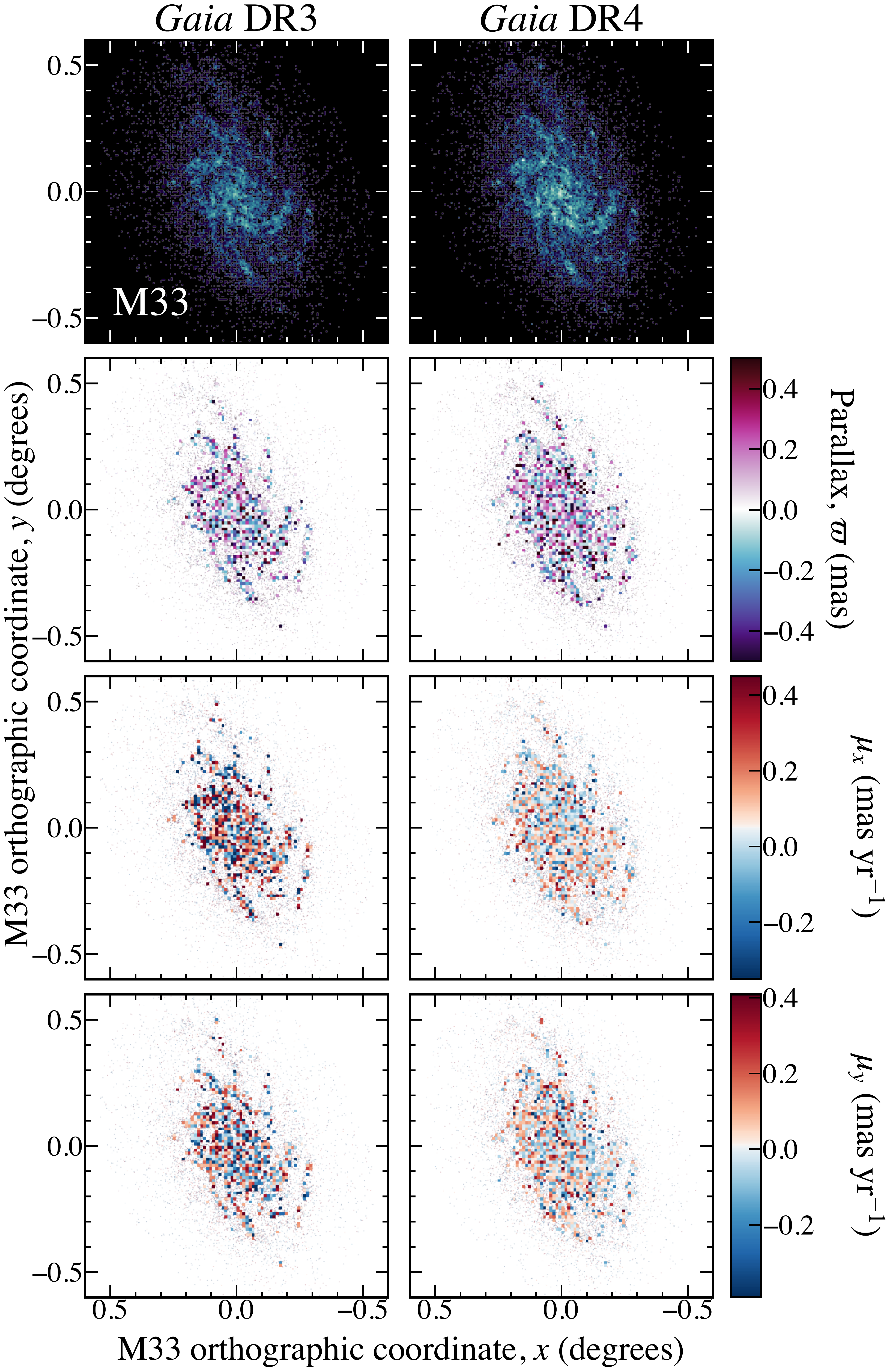}
    \caption{Same as Fig.~\ref{fig:XMC_observables}, but for the M31 (left panels) and M33 (right panels) clean samples. In the parallax maps, the colour bar is centred on the expected mean values, corresponding to $0.001$~mas \citep[$D_{\text{M31}}\sim 785$ kpc,][]{2005MNRAS.356..979M} for M31, and $0.001$~mas \citep[$D_{\text{M33}}\sim 840$ kpc,][]{2015kam} for M33, respectively. In the proper motion maps, the colour scales are centred on the values obtained from the 3D modelling (see Sect.~\ref{subsec:M3X_inplane}). For M31, these are $0.0118$~\masyr and $-0.0798$~\masyrnospace, while for M33 they are $0.0511$~\masyr and $-0.0085$~\masyrnospace. For the M31 (M33) astrometric maps, regions with at least 15 (8) stars, respectively, are shown as maps; regions with fewer stars are instead plotted as semi-transparent individual points. All panels are presented in an orthographic Cartesian coordinate system $(x, y)$ centred on M31 and M33, with $(\alpha_0,\delta_0) = (10.68^\circ, 41.27^\circ)$ and $(\alpha_0,\delta_0)=(23.46^\circ, 30.66^\circ)$, respectively.}
    \label{fig:M3X_observables}
\end{figure*}
\begin{figure}
    \centering
    \includegraphics[width=\columnwidth]{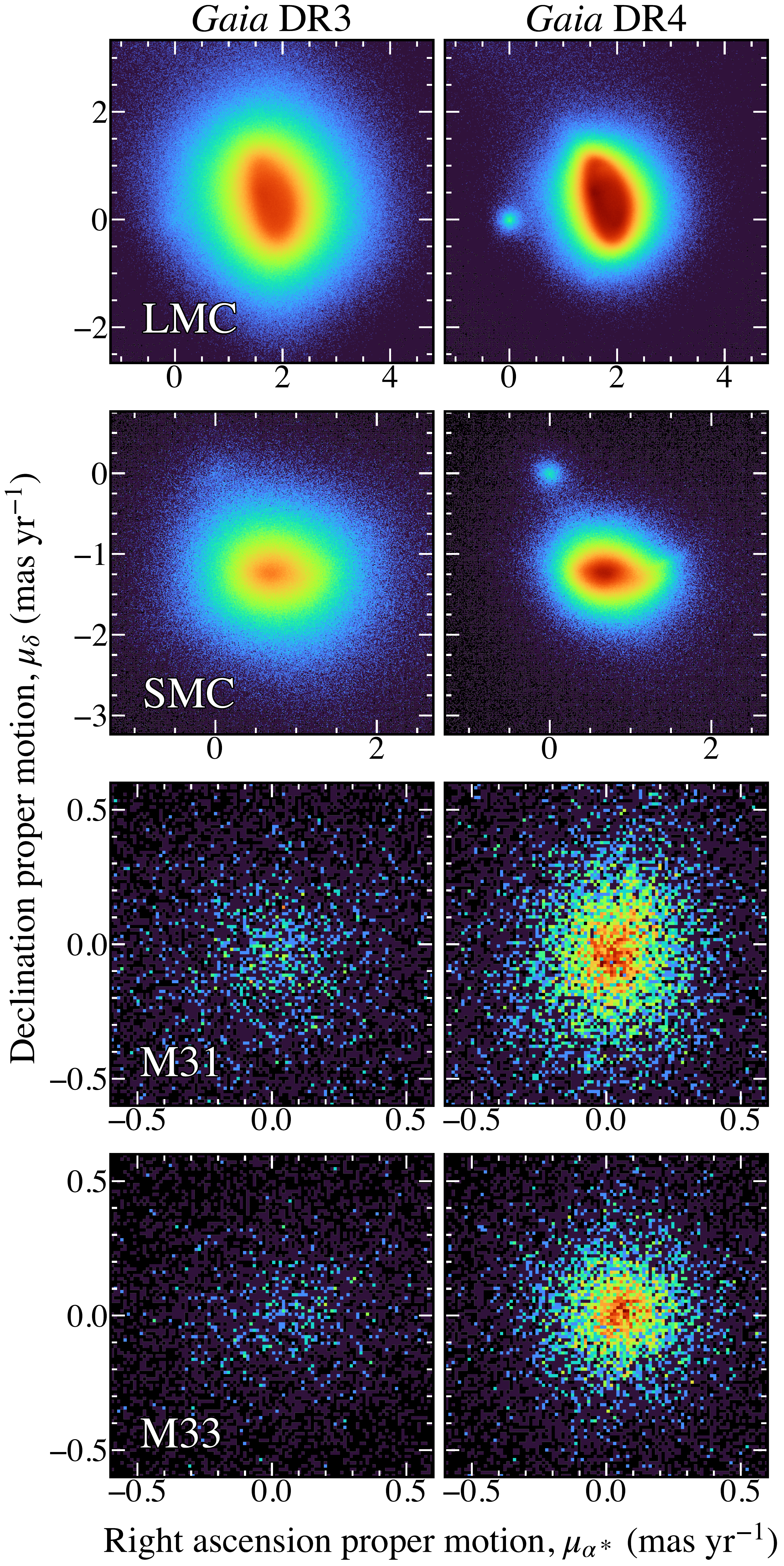}
    \caption{Comparison of the proper motion distributions in \gaia DR3 (left panels) and DR4 (right panels). From top to bottom, the panels show the LMC, SMC, M31, and M33 base samples (including MW contamination). The colour scale in each row is independently normalised to improve visibility, with redder (bluer) colours indicating regions of higher (lower) density.}
    \label{fig:pm_comparison}
\end{figure}

Figure~\ref{fig:XMC_observables} compares the \gaia DR3 (first and third columns) and DR4 (second and fourth columns) datasets, with the left-hand panels showing the LMC and the right-hand panels the SMC. All panels adopt the orthographic Cartesian coordinate system $(x, y)$ described above. The top-row stellar density maps show DR4 improvements in the innermost regions of both galaxies, most notably in the LMC bar. Quantitatively, the clean LMC sample grows from $\sim 12.1\,\mathrm{M}$ sources in DR3 to $\sim 14.0\,\mathrm{M}$ in DR4, while for the SMC the increase is more modest (from $\sim 2.2\,\mathrm{M}$ to $\sim 2.4\,\mathrm{M}$ sources). The \gaia DR4 classifier does not recover LMC-SMC bridge stars reliably (bottom right region in the SMC panels); addressing that population would require the dedicated classification approach of \citet{scholch26}, which lies outside the scope of this work.

The second row shows the median parallax after the bias correction. For DR4 we apply the per-source correction provided by the new field \texttt{tentative\_parallax\_bias} in \texttt{gaiadr4.gaia\_source}; for DR3 we use a uniform correction of $-0.02\,\mathrm{mas}$ \citep[e.g.][]{Lindegren2021a, groenewegen21}. The characteristic DR3 sawtooth pattern induced by the mission scanning law is substantially reduced in DR4. Structures coincident with stellar overdensities, namely the LMC bar, the spiral features, and the innermost SMC region, remain apparent; they likely reflect residual biases in the data. For a more detailed analysis of the LMC parallax and 3D geometry using \gaia DR4 data, we refer the reader to \citet{DR4-DPACP-294}.

The third and fourth rows compare the proper motions ($\mu_x, \mu_y$), and the last row presents the line-of-sight velocities. The most dramatic DR4 gain is in line-of-sight coverage: source counts increase from $\sim 31\,\mathrm{k}$ to $\sim 210\,\mathrm{k}$ for the LMC and from $\sim 4\,\mathrm{k}$ to $\sim 32\,\mathrm{k}$ for the SMC. The proper motion sawtooth pattern is also strongly suppressed, yielding a smoother distribution in which the LMC bimodal red–blue disc-rotation pattern is clearly visible. 

Figure~\ref{fig:M3X_observables} presents the same comparison for M31 (left panels) and M33 (right panels). The stellar density maps (top row) show how DR4 recovers the M31 bulge: sources in the innermost region that were classified as MW contaminants in DR3 ($S_{\text{cut}} \leq 0.01$) now appear as M31 members. DR4 also reduces MW contamination in the outer regions of both galaxies. The M31 and M33 clean samples increased from 48~361 and 19~863 sources in DR3 to 52~190 and 28~236 sources in DR4, respectively.

The bias-corrected parallax maps (second row) show no clear trends in either \gaia DR3 or DR4, as expected for sources at this distance, where photometric noise dominates. The proper motion maps (third and fourth rows) show a clear DR4 improvement with reduced saturation and cleaner structure. Some of these residual trends may already indicate rotation (see Sect.~\ref{subsec:M3X_inplane}).

Figure~\ref{fig:pm_comparison} compares the proper motion distributions of the LMC, SMC, M31, and M33 base samples (with MW contamination retained) in \gaia DR3 (left panels) and DR4 (right panels). The DR4 panels show improved visibility of dynamical substructures and the emergence of background QSOs around $(\mu_{\alpha*},\mu_\delta) \sim (0,0)$ \masyr in the LMC and SMC samples, while the M31 and M33 panels show a substantially tighter concentration around their systemic motions (see Table~\ref{table:3d_models}). These astrometric gains feed directly into the flat-disc models fitted in Sect.~\ref{sec:internal_kinem}.

\section{Internal kinematics}
\label{sec:internal_kinem}

We fit disc models to the LMC, M31, and M33, whose well-defined disc structures make a rotating-disc interpretation meaningful. The SMC, which exhibits a more complex and irregular morphology, receives a descriptive analysis without a disc model. Section~\ref{subsec:inplane_methods} sets out the methodology and tools used for the disc-model analysis; the results for the LMC are presented in Sect.~\ref{subsec:LMC_inplane}, for M31 and M33 in Sect.~\ref{subsec:M3X_inplane}, and for the SMC in Sect.~\ref{subsec:SMC}.

\subsection{Methodology and tools}
\label{subsec:inplane_methods}

For the LMC, M31, and M33, we fit a simple kinematic model of a flat, rotating disc to the data we have available. For M31 and M33 we only have proper motion measurements, while for the LMC we also fit the line-of-sight velocity. The model is identical to that fit by \citet{luri20}, but we repeat its basic definition here.

The discs are centred on-sky at $(\alpha_0,\delta_0)$ at a distance $D_0$ and have bulk proper motions $(\mu_{\alpha*,0}, \mu_{\delta,0})$\footnote{We note that $\mu_{\alpha*,0} = \mu_{x,0}$ and $\mu_{\delta,0} = \mu_{y,0}$; both conventions are used interchangeably throughout this work.}, and the bulk motion along the line of sight is parameterised as $\mu_{z,0} = V_{\text{los},0}/D_0$ to put it on the same scale as proper motion. Each disc has an inclination $i$, where $i=0^\circ$ is face-on, and an orientation angle $\Omega$, defined as the position angle of the disc major axis measured anti-clockwise from the north through the east. The angle $\Omega$ therefore sets the orientation of the receding side, and the rotation angle entering the coordinate transformation is $\theta = \Omega - 90^\circ$; full details are given in Appendix~\ref{subapp:in_plane}.
We approximate that on average the stars rotate around the centre of the galaxy with no net radial or vertical flow patterns, and parameterise the average speed of rotation as a function of radius as
\begin{equation} \label{eq:rotcurve}
v_{\phi}(R) = v_0\left[1+\left({\frac{r_0}{R}}\right)^{\alpha_{\rm RC}}\right]^{-1/\alpha_{\rm RC}},
\end{equation}
with parameters of $v_0$, $r_0$, and $\alpha_{\rm RC}$.

For the LMC, as in \citet{luri20}, we leave all these parameters free except $D_0$, which we fix at the \cite{pietrzynski19} value of $D_{\text{LMC}} = 49.5$\,kpc\footnote{Having line-of-sight velocity measurements in addition to proper motions would allow $D_0$ to remain free; the resulting kinematic distance is close to the \cite{pietrzynski19} value but depends sensitively on the relative weight assigned to $V_{\text{los}}$ versus proper motion data via the parameter $W_{\text{los}}$ in Eq.~\ref{eq:chisq}.}. For M31 and M33, the data are too sparse to constrain the full parameter set, so we leave only $\mu_{\alpha*,0}, \mu_{\delta,0}, i, \Omega$ and $v_0$ free and fix the rest to the literature values listed in Table~\ref{table:3d_models}. For a given parameter set, the model produces $\mu_{x,m}, \mu_{y,m}$ and $V_{\text{los},m}$ as a function of $x$ and $y$.

\begingroup
\setlength{\tabcolsep}{3pt}
\renewcommand{\arraystretch}{1.15}
\begin{table*}
\caption{Best-fitting parameters for the LMC, M31, and M33 in-plane kinematic models.}
\centering
\begin{tabular}{lcccccccccc}
\hline
\hline
 & $\alpha_0$ & $\delta_0$ & $\mu_{\alpha*,0}$ & $\mu_{\delta,0}$ & $V_{\mathrm{los},0}$ & $i$ & $\Omega$ & $v_0$ & $r_0$ & $\alpha_{\rm RC}$ \\
& (deg) & (deg) & (\masyrnospace) & (\masyrnospace) & (\kmsnospace) & (deg) & (deg) & (\kms) & (kpc) & \\
\hline
LMC & $80.98^{+0.33}_{-0.07}$ & $-69.30^{+0.04}_{-0.14}$ & $1.843^{+0.006}_{-0.002}$ & $0.347^{+0.015}_{-0.004}$ & $266^{+1}_{-0}$ & $28.5^{+5.7}_{-2.8}$ & $318^{+7}_{-7}$ & $76^{+7}_{-3}$ & $2.7^{+0.4}_{-0.1}$ & $3.9^{+2.4}_{-1.0}$  \\
M31 & [10.68] & [41.27] &
$0.019^{+0.002}_{-0.007}\,{}^{+0.001}_{-0.002}$ &
$-0.068^{+0.002}_{-0.017}\,{}^{+0.005}_{-0.004}$ &
[-300] &
$80.0^{+5.2}_{-3.2}\,{}^{+0.2}_{-0.9}$ &
$37^{+2}_{-2}\,{}^{+0}_{-1}$ &
$221^{+210}_{-21}\,{}^{+12}_{-11}$ &
[6.85] & [2] \\
M33 & [23.46] & [30.66] &
$0.067^{+0.004}_{-0.004}\,{}^{+0.001}_{-0.000}$ &
$0.009^{+0.003}_{-0.006}\,{}^{+0.001}_{-0.001}$ &
[-180] &
$56.7^{+14.2}_{-8.1}\,{}^{+0.8}_{-3.0}$ &
$211^{+14}_{-8}\,{}^{+0}_{-6}$ &
$108^{+21}_{-27}\,{}^{+0}_{-3}$ &
[1.47] & [2] \\
\hline
\end{tabular}
\tablefoot{Values in square brackets have been assumed rather than fit. For the LMC model, the quoted uncertainties are systematic. For the M31 and M33 models, the first and second uncertainties represent the statistical and systematic contributions, respectively. The statistical uncertainties are estimated from the 15.9\% and 84.1\% percentiles of the bootstrap distributions. The M31 and M33 centres are taken from the NASA/IPAC Extragalactic Database. Their distances are $785\,{\rm kpc}$ \citep{2005MNRAS.356..979M} and $840\,{\rm kpc}$ \citep{2015kam}, respectively, and their systemic line-of-sight velocities are $-300$ \kms\ and $-180$ \kmsnospace, consistent with optical and 21-cm observations of the ionized and neutral hydrogen gas \citep{chemin09,2015kam,2017kam}. The LMC and M33 rotate clockwise on-sky, while M31 rotates anti-clockwise. The rotation-curve shape parameters for M31 and M33 are fixed to approximately literature-consistent values, with $r_0$ corresponding to $0.5^\circ$ and $0.1^\circ$ on-sky, respectively. The equivalences $\mu_{\alpha*,0}=\mu_{x,0}$ and $\mu_{\delta,0}=\mu_{y,0}$ also hold.}
\label{table:3d_models}
\end{table*}
\endgroup

To fit the models we bin the data on-sky in $x$ and $y$, and determine median proper motions or line-of-sight velocities per bin, estimating their uncertainties by bootstrapping. For proper motion this gives us an error covariance matrix for the bin, $\tens {C_{\mu_{xy},i}}$, while for $V_{\text{los}}$ it is a simple uncertainty, $\sigma_{V_{\text{los}}}$. The bins used for the different samples are listed in Table~\ref{table:modelfitting}. Note particularly that the proper motion and $V_{\text{los}}$ data for the LMC are binned separately because the $V_{\text{los}}$ sample is much smaller. We apply systematic uncertainties to the binned medians (quadratically with the bootstrapped uncertainties) to allow for mismatch between the simplistic model and the data. These are $0.01$ \masyr and $2.5$ \kms for the components of the proper motions and line-of-sight velocities, respectively. This corresponds to approximately the same velocity scale at the distance of the LMC.

\begingroup
\setlength{\tabcolsep}{10pt}
\renewcommand{\arraystretch}{1.2}
\begin{table}
\caption{Number and positions of bins used in the kinematic model fitting.}
\centering
\begin{tabular}{lccc}
\hline \hline
         & Bins & Range & $N_{\text{min}}$ \\ \hline
LMC ($\mu_x,\mu_y$)      & 200 x 200   & $|x|<8^\circ$, $|y|<8^\circ$ & 100   \\
LMC ($V_{\rm los})$      & 60 x 60   & $|x|<8^\circ$, $|y|<8^\circ$ & 20    \\
M31 & 40 x 40 & $|x|<2^\circ$, $|y|<2^\circ$ & 25 \\
M33 & 40 x 40 & $|x|<1^\circ$, $|y|<1^\circ$ & 10 \\\hline
\end{tabular}
\tablefoot{In each case only bins with more than $N_{\text{min}}$ stars were considered when fitting the model. These values were chosen to balance sample coverage, sample purity and Poisson noise per bin.}
\label{table:modelfitting}
\end{table}
\endgroup

The best fit is found by minimising the chi-squared-like statistic, calculated over the $N_\mu$ bins in proper motion and (for the LMC) $N_{\text{los}}$ bins in $V_{\text{los}}$ via
\begin{equation} \label{eq:chisq}
	\tilde\chi^2 = \sum_{i=1}^{N_{\mu}} \vec{(\Delta \mu_i)}^T \tens {C_{\mu_{xy},i}}
						\vec{(\Delta \mu_i)} + W_{\text{los}}  \sum_{j=1}^{N_{\text{los}}} \frac{\Delta V_{\text{los}_j}^2}{\sigma_{V_{\text{los}},j}^2},
\end{equation}
with $\vec{(\Delta \mu_i)} = (\mu_{x,i}-\mu_{x,m,i},\,\mu_{y,i}-\mu_{y,m,i})$ and $\Delta V_{\text{los}} = V_{\text{los}} - V_{\text{los},m}$. The weighting factor $W_{\text{los}}$ is included to give the line-of-sight velocity sample for the LMC similar statistical power to the proper motion sample, as we found that the line-of-sight sample was rather poorly fit if we did not do this. We have set $W_\text{los}=10$ for our main analysis, as this compensates for the different sizes of the two samples and ensures we have a comparably good fit to both, with similar spreads of normalised residuals.

As an additional step, after determining the best-fitting LMC model, we divided the data into $0.5$ kpc radial bins about the centre to investigate disc warping. We fix the centre ($\alpha_0, \delta_0$), bulk motion ($\mu_{\alpha*,0}, \mu_{\delta,0}, V_{\textrm{los},0}$) and rotation curve shape parameters ($r_0, \alpha_{\text{RC}}$). This allows us to independently fit $i, \Omega$, and $v_0$ for each ring.

We estimated the systematic uncertainties by perturbing the modelling choices and inspecting how the fits shift. For the LMC, this means varying $W_{\text{los}}$ between $1$ and $100$, and excluding the central $1$–$3^\circ$ to bypass the bar-affected region. For M31 and M33 this includes different minimum numbers of points per bin, different values of $r_0$ over an order of magnitude, and values of $\alpha_{\text{RC}}$ or systematic uncertainty on proper motion that differ by a factor of $2$ from the default values in either direction.

Once the rotation model has fixed the global parameters, we transform the heliocentric observables $(\alpha,\delta,\mu_{\alpha*},\mu_{\delta},V_{\mathrm{los}})$ into the galaxy reference frame, yielding projected in-plane positions and velocities $(x',y',v_{x'},v_{y'},v_{z'})$, using the formalism introduced by \citet{vdmcioni01} and \citet{vdm02} for disc-galaxy kinematics. We extend the coordinate-transformation approach of \citet{luri20} by explicitly incorporating line-of-sight velocities, which enables a fuller reconstruction of the 3D velocity field. Full mathematical detail is given in Appendix~\ref{subapp:in_plane}.

Briefly, the method first defines an orthographic Cartesian coordinate system $(x,y,z)$ centred on the galaxy at $(\alpha_0,\delta_0,D_0)$, where the $x$-axis is anti-parallel to right ascension, the $y$-axis is parallel to declination, and the $z$-axis points towards the observer. This system is then rotated into the galaxy in-plane frame through two successive rotations. The first rotation is about the $z$-axis by an angle $\theta$, taking the $x$-axis to the line of nodes; it is related to the disc major-axis position angle $\Omega$ by $\theta = \Omega - 90^\circ$. The second rotation is about the resulting $x'$-axis by the inclination angle $i$, bringing the $(x',y')$ plane into coincidence with the galactic disc plane.

Reliable individual distances are generally unavailable for stars in external galaxies because parallaxes are too small and noise-dominated \citep{luri20, edr3_astrometric}. We therefore project every star onto the disc plane by imposing $z'=0$ and assign each an effective distance $D_{z'=0}$ corresponding to its projection rather than its true distance \citep[see Fig.~11 of][]{jimenez-arranz23a}.

The transformation requires sky positions, proper motions, and (when available) line-of-sight velocities, together with the adopted global galaxy parameters: disc inclination $i$, orientation $\Omega$ (equivalently the position angle $\theta$), the centre coordinates $(\alpha_0,\delta_0)$, the systemic motion $(\mu_{\alpha*,0}, \mu_{\delta,0}, V_{\mathrm{los},0})$, and the distance $D_0$ to the galaxy centre, all as determined from the rotation model.

Internal velocities follow from subtracting the systemic motion of the galaxy. We can then convert the in-plane Cartesian velocities $(v_{x'},v_{y'})$ into cylindrical components $(v_{R},v_{\phi})$.

We applied the transformation in two ways, depending on available observables. We analysed the complete LMC, M31, and M33 samples (which lack individual line-of-sight velocities; second column of Table~\ref{table:summary_astrom}) and the LMC sub-sample with measured $V_{\mathrm{los}}$ (third column of Table~\ref{table:summary_astrom}). For the former, the line-of-sight velocity of each star is estimated from its position, proper motion, and the adopted disc-plane parameters, assuming that stars follow the global disc kinematics (details in Appendix~\ref{subsubapp:no_vlos}). \citet{jimenez-arranz23a} showed that including or excluding $V_{\mathrm{los}}$ in the computation of in-plane velocities has only a minor impact on the resulting velocity fields (see their Fig.~13). The inclusion of line-of-sight velocities nevertheless provides access to the out-of-plane component $v_{z'}$, which cannot be recovered from astrometry alone \citep[see also][]{jimenez-arranz25a}.

\begin{figure*}
    \centering
    \includegraphics[width=0.48\textwidth, valign=t]{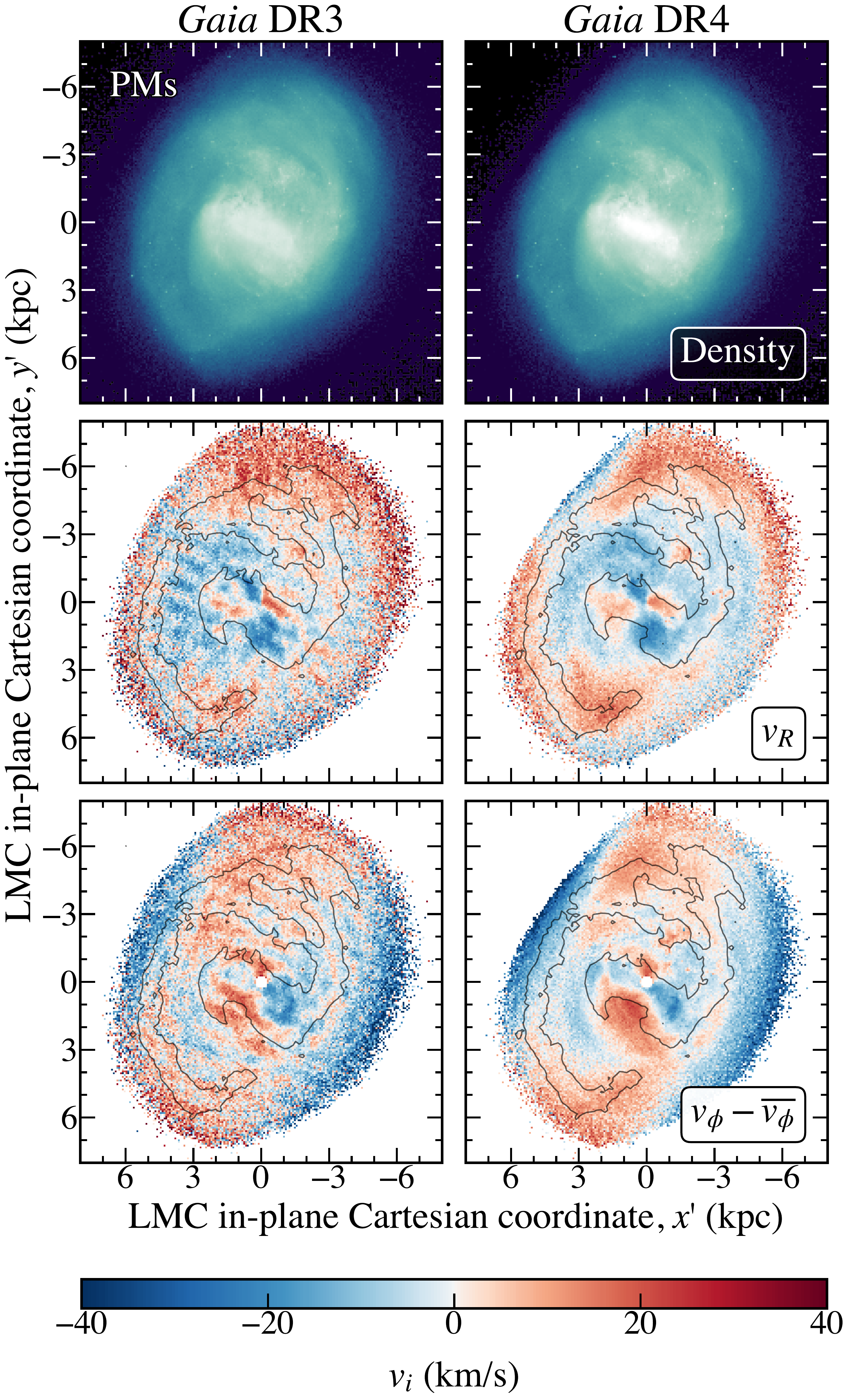}
    \hspace{0.5cm}
    \includegraphics[width=0.48\textwidth, valign=t]{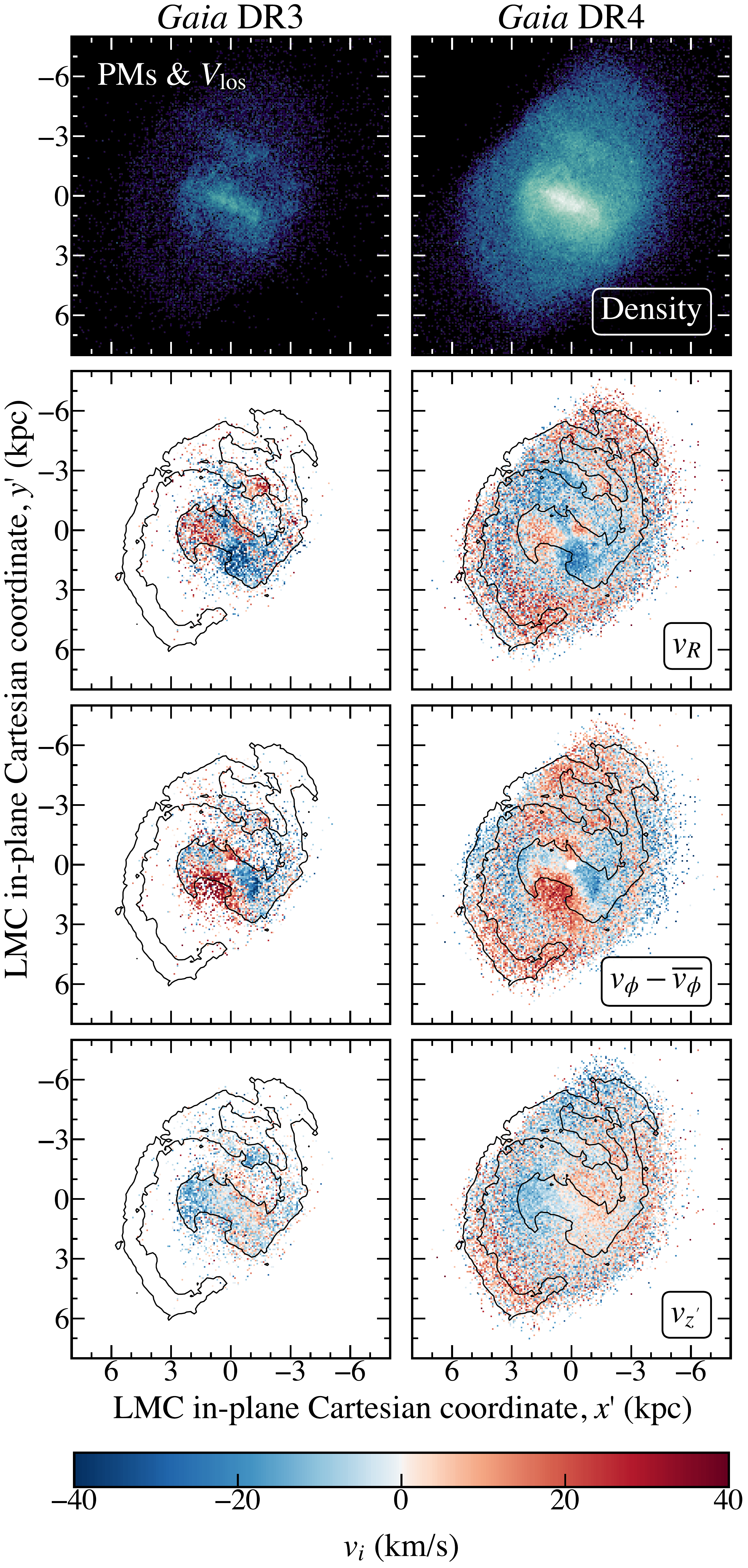}
    \caption{Comparison of the internal kinematics of the LMC derived from \gaia DR3 (first and third columns) and DR4 (second and fourth columns). The left panels show results obtained without including line-of-sight velocities in the computation of the in-plane velocities (labelled 'PMs'), comprising $12~116~762$ and $14~013~185$ stars for DR3 and DR4, respectively. The right panels include line-of-sight velocity information (labelled “PMs \& $V_{\mathrm{los}}$”), with samples of $30~749$ and $209~766$ stars for DR3 and DR4, respectively. From top to bottom, the rows display: the surface density, the median radial velocity $v_R$ maps, the median residual tangential velocity $v_\phi-\overline{v_\phi}$ maps, and the vertical velocity $v_{z'}$ maps. For each colormap, we overplot a black contour separating overdense (LMC bar and spiral arm) and underdense regions, defined using a 0.4 kpc-bandwidth kernel density estimate \citep[see Sect.~4.2 of][]{jimenez-arranz23a}. A minimum threshold of 20 stars per bin is imposed when the line-of-sight velocity is not included, and of 3 stars per bin when it is incorporated. All maps are shown in the LMC in-plane $(x', y')$ Cartesian coordinate system. To mimic how the LMC is seen in the sky, the plotted data has both axes inverted.}
    \label{fig:XMC_inplane}
\end{figure*}

\subsection{LMC planar analysis}
\label{subsec:LMC_inplane}

Disc models combining proper motions and line-of-sight velocities were first fitted to the LMC using Hubble Space Telescope (HST) data by \citet{vandermarel&kallivayalil2014} and subsequently using \gaia DR1 data by \citet{vdm16}, adopting a modelling framework similar to that used here. These studies established the main features of the LMC disc kinematics and provided constraints on its fundamental dynamical parameters. Building on this work, the substantially larger samples, improved astrometric precision, and expanded line-of-sight velocity coverage of subsequent \gaia releases allow these models to be tested and constrained with unprecedented statistical power and spatial sampling. As shown below, the global disc parameters inferred from \gaia DR4 are broadly consistent with these earlier measurements, while the increased precision and spatial resolution provide a more detailed view of the LMC velocity field and its departures from a simple planar rotating-disc model.

The rotation model results for the LMC are summarised in Table~\ref{table:3d_models}. In \gaia DR4 the centre is at $(\alpha_0,\delta_0)=(80.98^{+0.33}_ {-0.07}\,^\circ,-69.30^{+0.04}_ {-0.14}\,^\circ)$, agreeing with the DR3 "Centre free" estimate $(81.07^\circ,-69.41^\circ)$ \citep{luri20} and differing by $\sim0.4^\circ$ from the photometric centre of \citet{vandermarel01}. The systemic motion is $(\mu_{\alpha*,0},\mu_{\delta,0})=(1.843^{+0.006}_{-0.002},0.347^{+0.015}_{-0.004})$~\masyr and $V_{\mathrm{los},0}=266^{+1}_{-0}$~\kmsnospace. The global solution is broadly consistent with DR3; the main changes are in disc geometry: the inclination drops from $i=34.08^\circ$ (DR3) to $i=28.5^{+5.7}_{-2.8}\,^\circ$ (DR4) and the orientation increases from $\Omega=309.92^\circ$ to $\Omega=318^{+7}_{-7}\,^\circ$, almost entirely due to the inclusion of line-of-sight velocities. Indeed, a DR4 proper-motion-only fit yields $i=34.2^\circ$ and $\Omega=311.0^\circ$, closely matching the DR3 values and indicating that the improved DR4 proper motions alone do not significantly change the inferred disc geometry. The results agree better with recent vertical-kinematics determinations \citep[$i=24^\circ\pm3^\circ$, $\Omega=327^\circ\pm3^\circ$;][]{jimenez-arranz25a}. Rotation-curve parameters $v_0$ and $r_0$ remain consistent with DR3, while the slope parameter decreases from $\alpha_{\rm RC}\sim5$–$6$ (DR3) to $3.9^{+2.4}_{-1.0}$ (DR4). Figure~\ref{fig:model_vs_data_comp} shows good agreement between DR4 data and the model in observable space.

Figure~\ref{fig:XMC_inplane} compares the LMC internal kinematics derived from \gaia DR3 \citep[first and third columns,][]{jimenez-arranz23a} and DR4 (second and fourth columns). The left panels show results computed without line-of-sight velocities (proper-motion-only), with $12~116~762$ and $14~013~185$ stars for DR3 and DR4, respectively. The right panels include $V_{\mathrm{los}}$ information, with $30~749$ and $209~766$ stars for DR3 and DR4, respectively.

The main trends in the DR4 velocity maps match those in DR3; the maps appear smoother (see also Fig.~\ref{fig:XMC_observables}). The bar governs the dynamics of the inner disc, with faster rotation along the bar minor axis and slower rotation along the major axis, producing an asymmetric $v_R$ quadrupole pattern. The spiral arm overdensity shows inward motion ($v_R<0$) and a rotation faster than the disc average ($v_\phi-\overline{v_{\phi}}>0$) where the arm connects to the bar. The vertical velocity $v_{z'}$ is bimodal across the disc, consistent with the warped geometry of the LMC \citep{jimenez-arranz25a}.

\begin{figure}
    \centering
    \includegraphics[width=\columnwidth]{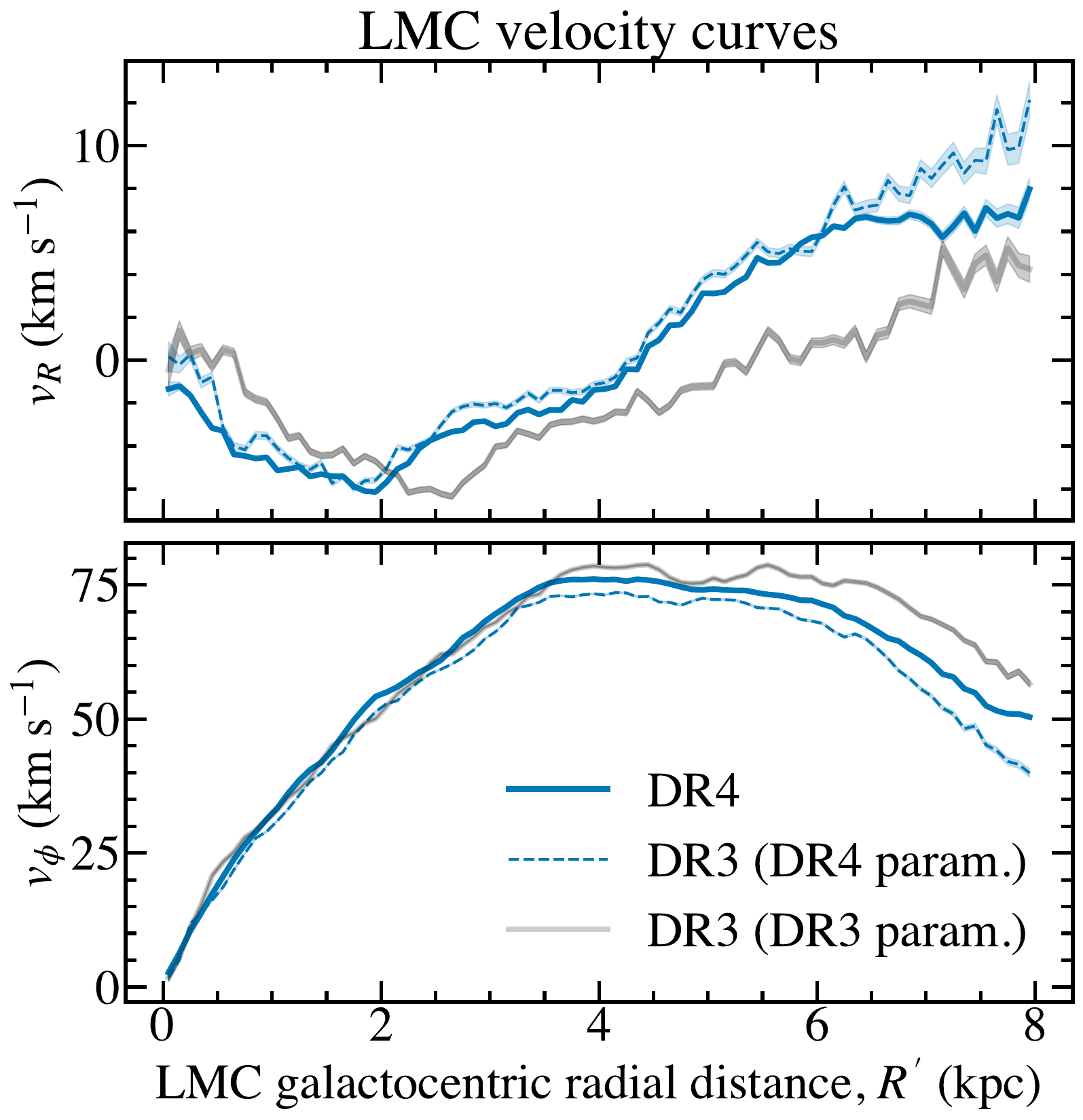}
    \caption{Comparison of the velocity profiles derived from the \gaia DR3 and DR4 LMC clean samples. Top: Median radial velocity $v_R$. Bottom: Median tangential velocity $v_\phi$. The blue curves correspond to the LMC 3D parameters derived in this work using \gaia DR4 data (see Table \ref{table:3d_models}), while the grey curves show the velocity profiles obtained using the LMC parameters derived from \gaia (E)DR3 \citep[the "Main model" in Table 5 of][]{luri20}. The shaded regions indicate the uncertainty in the median velocity of each bin, estimated as MAD/$\sqrt{N}$. Because these uncertainties are generally small, the shaded bands are often barely distinguishable from the curves themselves.}
    \label{fig:vel_curves_comparison}
\end{figure}

Figure~\ref{fig:vel_curves_comparison} compares the radial and tangential velocity profiles for the clean DR3 and DR4 LMC samples, using the astrometric data ($12~116~762$ and $14~013~185$ stars for DR3 and DR4). The curves show median $v_R$ and $v_\phi$ as a function of LMC galactocentric radius $R'$, with uncertainties estimated as the median absolute deviation per bin. Both samples have consistent shapes. Radial motions are inwards at low radius and outwards at large radius. The minimum of $v_R$ ($R'\sim2$ kpc for DR4, $2.5$ kpc for DR3) approximately marks the bar extent \citep[$R'_{\text{bar}}<2.3$ kpc,][]{jimenez-arranz24a,araya25}: the bar perturbation drives $v_R<0$ at low radius because the two contraction regions within the bar $v_R$ quadrupole dominate over the expansion regions. In the outer disc, radial motions are larger for DR4 than DR3.
The DR3 and DR4 rotation curves agree at low radius. Beyond $R'\sim6$ kpc, the DR4 curve drops by $\sim20$~\kms\ relative to DR3. This difference comes from both improved astrometry and updated kinematic parameters, but the new parameters dominate: agreement improves when the DR4 parameters are applied to the DR3 sample (solid light-grey curves). The main effect of improved proper motions is therefore the shallower decrease of $v_\phi$ at large radius. Regardless of the sample, the velocity drop for $R'\gtrsim6$ kpc may reflect our axisymmetric model; the outer LMC disc is lopsided and warped \citep{vandermarel01, Olsen2002, Choi2018, jimenez-arranz25a, oden2026}. Fitting velocity profiles that include kinematic asymmetries is beyond the scope of this PVP.

\begin{figure}
    \centering
    \includegraphics[width=\columnwidth]{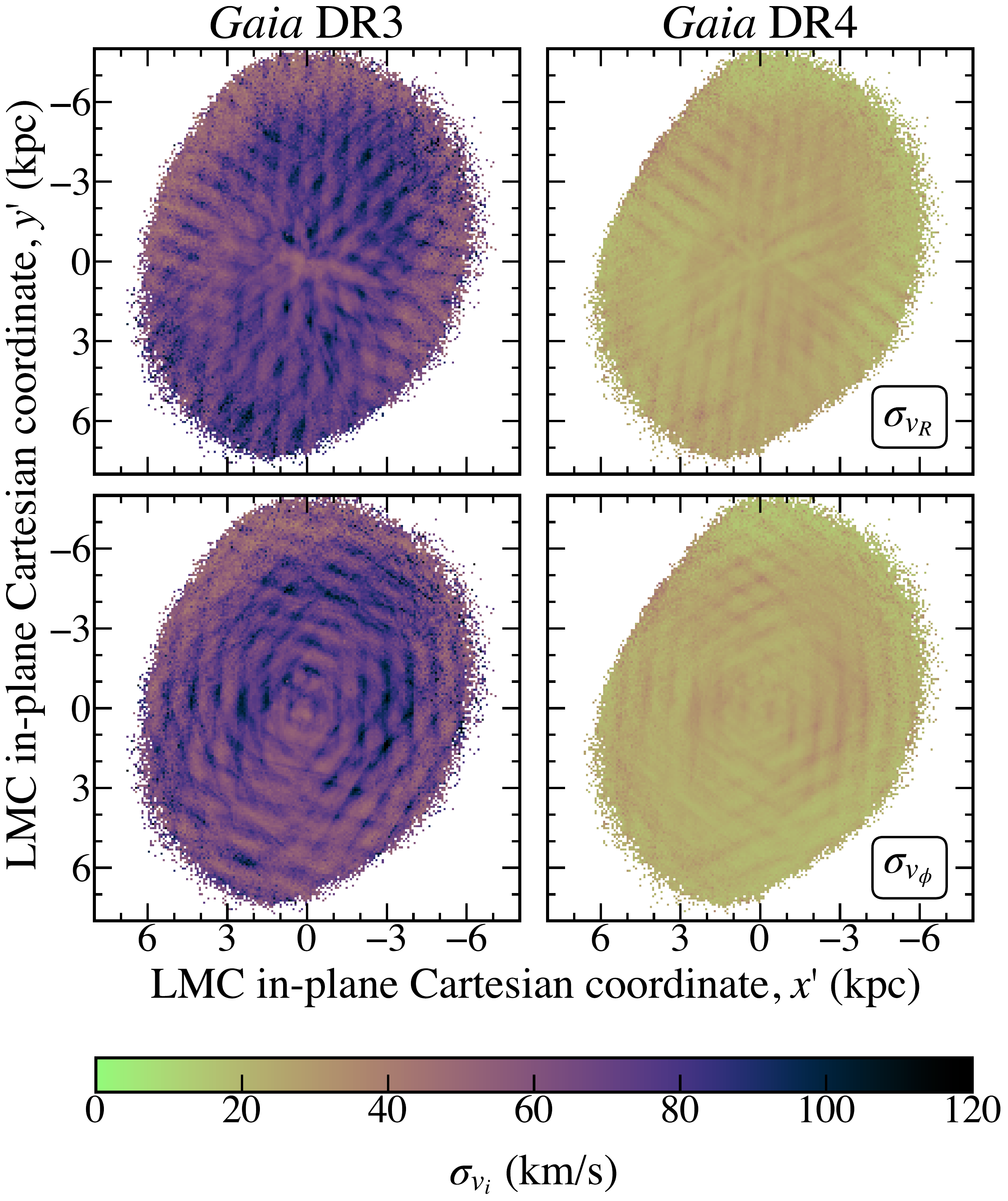}
    \caption{Comparison of the LMC in-plane median velocity uncertainties $\sigma_{v_i}$ derived from \gaia DR3 (left panels) and DR4 (right panels). Top panels: Uncertainties in radial velocity $\sigma_{v_R}$ maps. Bottom panels: Uncertainties in tangential velocity $\sigma_{v_\phi}$ maps. All maps are shown in the LMC in-plane $(x', y')$ Cartesian coordinate system. To mimic how the LMC is seen in the sky, the plotted data has both axes inverted.}
    \label{fig:dispersion_comparison}
\end{figure}

\citet{luri20} reported very large central velocity dispersions in the LMC from \gaia EDR3 data (see their Fig.~13), with values exceeding $100$~\kmsnospace. These values are much larger than the intrinsic velocity dispersions measured from line-of-sight velocities \citep[e.g.][]{alves-nelson00} and from high-resolution HST and JWST proper motions in the LMC bar \citep{libralato23}. The elevated dispersions measured with \gaia EDR3 therefore reflect limitations of the dataset in the central regions, primarily driven by severe crowding. Here, we present the in-plane velocity uncertainties $\sigma_{v_R}$ and $\sigma_{v_\phi}$ to assess the improvement in \gaia DR4 astrometry. The characteristic uncertainty decreases from $\sim70$ \kms in DR3 to $\sim25$ \kms in DR4 (see Fig.~\ref{fig:dispersion_comparison}), demonstrating a substantial improvement in astrometric precision. This reduction is expected to alleviate the artificial inflation of the bar-region velocity dispersion reported by \citet{luri20}. The analysis does not, however, address the underestimation of proper motion uncertainties in crowded fields reported in \gaia EDR3 by \citet{fabricius21}; assessing the impact of this effect on the inferred velocity dispersions is beyond the scope of this work.

\begin{figure}
    \centering
    \includegraphics[width=\columnwidth]{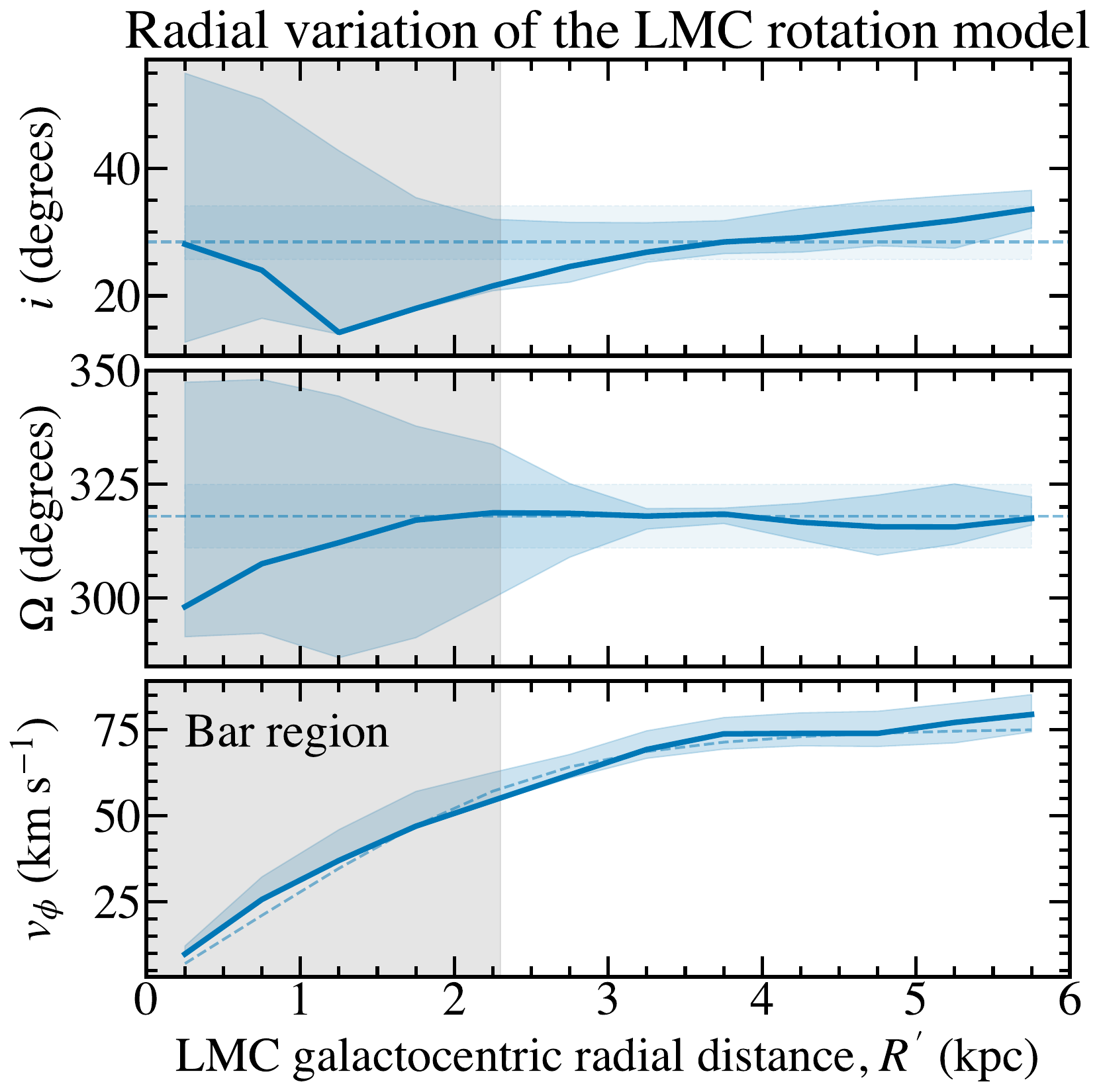}
    \caption{Variation in the LMC disc plane fitting as a function of the LMC galactocentric radius $R'$. Top: Inclination, $i$. Center: Orientation, $\Omega$. Bottom: Rotation speed, $v_\phi$. The global fit derived in Sect.~\ref{subsec:LMC_inplane} is displayed by the dashed lines. We use a grey shaded area to draw attention to the bar region \citep[$R'_{\text{bar}}<2.3$ kpc,][]{jimenez-arranz24a,araya25}.}
    \label{fig:model_vs_r}
\end{figure}

Figure~\ref{fig:model_vs_r} presents the radial behaviour of the LMC rotation model as a function of galactocentric radius $R'$. The inclination $i$ is poorly constrained in the central regions, falls to a minimum of $\sim15^\circ$ at $R'\sim1$ kpc, and rises to $\sim33^\circ$ in the outermost bins, crossing the global value $i=28.5^{+5.7}_{-2.8}\,^\circ$ at $R'\sim4$ kpc. The orientation angle $\Omega$ increases from $\sim300^\circ$ in the centre to $\sim320^\circ$ at the edge of the bar \citep[$R'_{\rm bar}<2.3$ kpc,][]{jimenez-arranz24a,araya25}, then remains nearly constant and agrees with the global solution $\Omega=318^{+7}_{-7}\,^\circ$. These parameters are more robustly constrained in the outer LMC, where their uncertainties decrease with radius, and the results are in qualitative agreement with the 3D structure derived by \citet{jimenez-arranz25a} from vertical velocities $v_{z'}$ using \gaia DR3 and \textit{SDSS} data. The modelled rotation curve $v_\phi$ (bottom panel) agrees well with the observed curve in Fig.~\ref{fig:vel_curves_comparison}.

\subsection{M31 and M33 planar analysis}
\label{subsec:M3X_inplane}

The proper motions of stars in M31 and M33 lie very close to the astrometric precision limit of the \gaia mission. Consequently, the large measurement uncertainties and intrinsic scatter preclude the construction of individual star velocity maps, such as those presented for the LMC in Fig.~\ref{fig:XMC_inplane}.  In addition, spatial variations in the astrometric proper motion zero-point can mimic or cancel the expected disc rotation signal, making their characterization a prerequisite for any kinematic analysis of M31 and M33 \citep[e.g.][]{rusterucci24,wu25}. 

To correct for these systematics, following an approach similar to that of \citet{rusterucci24} for \gaia DR3, we mapped the zero-point proper motion field using quasars from the \gaia Celestial Reference Frame 4 (Gaia Collaboration, Gerlach, E., et al., in prep.), whose true proper motions and parallaxes are effectively zero. We queried CRF4 sources from the \texttt{gaiadr4.gaia\_crf4} table joined on \sourceid to the \texttt{gaiadr4.gaia\_source} table in
the \gaia archive. We then projected the sky positions onto a tangent plane using a gnomonic (TAN) projection\footnote{The tangent-plane coordinates $(\xi,\eta)$ used here are closely related to the orthographic coordinates $(x,y)$ adopted elsewhere in this work. The two projections coincide to first order for small angular separations from the galaxy centre, but differ at larger separations: the projected radial distance scales as $\tan\theta$ for the gnomonic projection and as $\sin\theta$ for the orthographic projection, where $\theta$ is the angular separation from the projection centre.} centred on each galaxy (see Table~\ref{table:centre_distances}). A spatial grid of $501 \times 501$ circular bins, each with radius $\sim$2.5 arcmin, spans a $\pm$5° field around each centre. For every bin, we computed the median proper motion components ($\mu_{\alpha*}$, $\mu_\delta$) of the quasars falling within it; these medians represent the local astrometric zero-point.

\begin{figure*}
    \centering
    \includegraphics[width=0.9\textwidth]{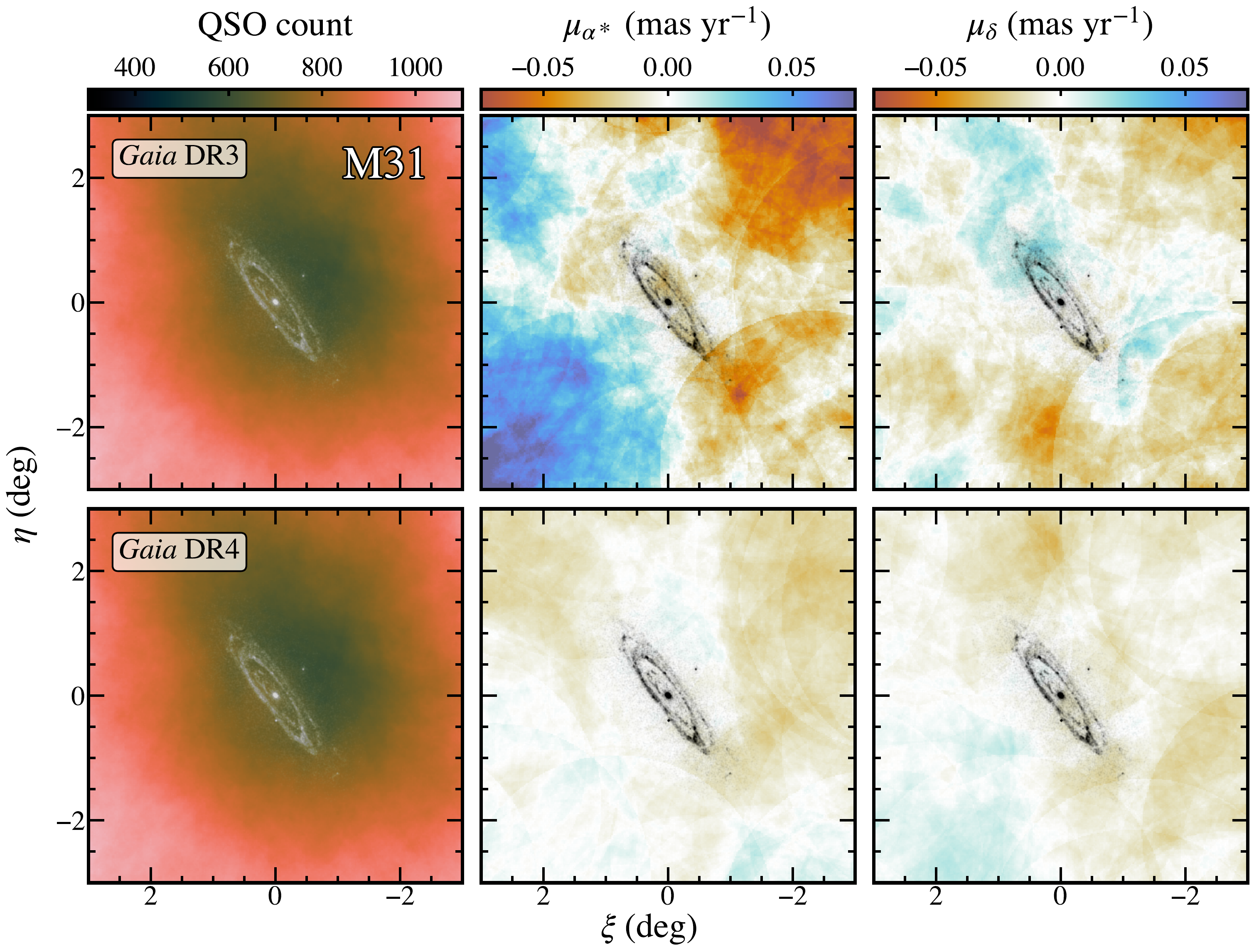}
    \caption{Comparison of the CRF4 quasar proper motions between \gaia DR3 (top) and DR4 (bottom) across a $\pm3^\circ$ region around M31. From left to right: QSO counts, median proper motion in right ascension, $\mu_{\alpha*}$, and median proper motion in declination, $\mu_{\delta}$ in radial (overlapping) bins of 2.5 degrees projected onto the tangent-plane $(\xi,\eta)$ centred on M31. For reference, we overlaid the M31 clean sample (see Sect.~\ref{subsubsec:M3X_classif}) on each panel.
    We use these maps to apply proper motion zero-point offsets across the field of view of M31 in our analysis Sect.~\ref{subsec:M3X_inplane}.}
    \label{fig:zero_point_M31}
\end{figure*}

Figure~\ref{fig:zero_point_M31} shows the comparison of the proper motion for quasars across the field of view of M31 between \gaia DR3 and DR4. These motions are statistically varying across the area translating directly the systematics in the proper motion zero-points. \gaia DR4 (bottom panels) represents a magnitude improvement over DR3 (top panels) for this calibration, with the amplitude of the fluctuations reduced by a factor of $\sim3$ across the region shown \gaia DR3 astrometry calibration was based on CRF3 \citep{2022A&A...667A.148G}. However, many additional quasars were included in the definition of CRF4, in particular increasing the density in this region which reduces the systematic floor (Gaia Collaboration, Gerlach, E., et al., in prep.), and the longer mission baseline lowers random proper motion uncertainty and substantially suppresses the scanning-law-induced sawtooth pattern that dominated DR3 zero-point maps \citep[e.g.][]{2024A&A...692A..30R}. We find similar improvements in the field of M33 (see Fig.~\ref{fig:zero_point_M33}). These improvements feed directly into more reliable kinematic modelling.

With this, the rotation-model fitting enables us to recover the global kinematic properties of these galaxies. The results of the rotation modelling are summarised in Table~\ref{table:3d_models}. The larger astrometric uncertainties for M31 and M33 require fixing several parameters, which are indicated by square brackets in the table. We fix the galaxy centres at $(\alpha_0,\delta_0)=(10.68^\circ,41.27^\circ)$ for M31 and $(23.46^\circ,30.66^\circ)$ for M33, adopted from the NASA/IPAC Extragalactic Database; the systemic line-of-sight velocity $V_{\textrm{los},0}$ at $-300$ and $-180$~\kms for M31 and M33, respectively \citep[adopted from $\rm H\alpha$ and/or H\textsc{i} gas kinematics,][]{chemin09,2015kam}; and the rotation curve shape parameters to $r_0=6.85$ and $1.47$~kpc and $\alpha_{\text{RC}}=2$ for M31 and M33, respectively. 

In addition, unlike the case of the LMC, where systematic uncertainties dominate, the substantially smaller stellar samples available for M31 and M33 result in non-negligible statistical uncertainties. Therefore, we performed a bootstrap analysis to quantify the statistical uncertainties on the fitted parameters, in addition to the systematic uncertainties. We create $5\,000$ samples of stars through a random selection, with replacement, of the sources in each galaxy. Each of these random samples contains the same number of sources as the original. We then calculate the parameters for each of these new samples, and take the asymmetric uncertainty on our parameters from the $15.9\%$ and $84.1\%$ percentiles of the parameters found for these bootstrap samples. Hereafter, for the M31 and M33 models, the first and second uncertainties correspond to the statistical and systematic contributions, respectively.

For M31, the rotation model yields a systemic motion of $(\mu_{\alpha*,0},\mu_{\delta,0})=(19^{+2}_{-7}\,{}^{+1}_{-2},-68^{+2}_{-17}\,{}^{+5}_{-4})$~\micasyr. The inferred disc geometry has a best-fitting inclination of $i=80.0^{+5.2}_{-3.2}\,{}^{+0.2}_{-0.9}\,^\circ$ and a major-axis position angle of $\Omega=37^{+2}_{-2}\,{}^{+0}_{-1}\,^\circ$. These values are consistent with the known morphological parameters of the M31 disc inferred from optical photometry \citep{1987walterbos}, although our inclination is larger than the mean kinematic inclination of the H\textsc{i} gas disc \citep[$i=74\degr$,][]{chemin09}. Finally, the rotation-curve model yields an asymptotic velocity of $v_0=221^{+210}_{-21}\,{}^{+12}_{-11}$~\kmsnospace. The large upper uncertainty on $v_0$ is strongly correlated with the inferred inclination: lower inclinations imply higher asymptotic velocities and, because M31 is viewed close to edge-on, relatively small changes in inclination translate into large changes in the inferred $v_0$.

For M33, the rotation model yields a systemic motion of $(\mu_{\alpha*,0},\mu_{\delta,0})=(67^{+4}_{-4}\,{}^{+1}_{-0},9^{+3}_{-6}\,{}^{+1}_{-1})$~\micasyr, an inclination of $i=56.7^{+14.2}_{-8.1}\,{}^{+0.8}_{-3.0}\,^\circ$, a disc major-axis position angle of $\Omega=211^{+16}_{-15}\,{}^{+0}_{-6}\,^\circ$, and an asymptotic velocity of $v_0=108^{+21}_{-27}\,{}^{+0}_{-3}$~\kmsnospace. These parameters are compatible with the optical kinematic parameters \citep[$i=52\degr$, $\Omega=202\degr$,][]{2015kam}.

DR3 astrometry led \citet{rusterucci24} to find $\mu_{\alpha*,0} = 47 \pm 12_{\rm stat} \pm 51_{\rm sys}$ \micasyr\ and $\mu_{\delta,0} = -29 \pm 9_{\rm stat} \pm 36_{\rm sys}$ \micasyr\ for M31, and $\mu_{\alpha*,0} = 67 \pm 13_{\rm stat} \pm 55_{\rm sys}$ \micasyr\ and $\mu_{\delta,0} = -11 \pm 10_{\rm stat} \pm 35_{\rm sys}$ \micasyr\ for M33. These DR3 uncertainties are at the $\mu$as\,yr$^{-1}$ level and are substantially larger than the statistical precision reached with DR4. Our measurements are consistent with the values of \citet{rusterucci24} within their quoted DR3 systematic uncertainties. However, our M31 systemic proper motion, and particularly its declination component, differs from the more recent determination of \citet{wu25} using blue and red samples. This discrepancy highlights the sensitivity of systemic proper motion measurements to residual astrometric systematics and to the adopted sample selection.

To investigate the latter, we repeated the M31 and M33 modelling independently for our blue and red stellar samples defined later in Sect.~\ref{subsec:CMD_limitations}, and again used bootstrapping to determine statistical uncertainties. For M31, we obtain $(\mu_{\alpha*,0},\mu_{\delta,0})=(34^{+7}_{-18},-25^{+1}_{-41})$~\micasyr\ for the blue sample and $(34^{+8}_{-17},-56^{+21}_{-10})$~\micasyr\ for the red sample, approximately consistent within the uncertainties with $(19,-68)$~\micasyr\ for the full sample. The inferred disc parameters also vary between the different stellar populations. For M33, the corresponding systemic motions are $(64^{+18}_{-2},12^{+8}_{-12})$~\micasyr\ and $(71^{+11}_{-9},6^{+14}_{-5})$~\micasyr\ for the blue and red samples, respectively, which are broadly consistent with the full-sample result of $\sim(67,9)$~\micasyr. It is worth noting that since the red and blue samples are subsets of the whole population, one would usually expect the agreement to be better than $1\sigma$.

These differences illustrate the sensitivity of the inferred global kinematic parameters to the adopted stellar population. Different stellar populations do not necessarily trace identical kinematics, and colour-dependent astrometric effects may introduce additional differences. We therefore adopt the full stellar sample for our fiducial measurements, avoiding an explicit selection of a particular stellar population in the hope of obtaining parameters that are more representative of the overall disc. At the same time, the differences between the colour-selected samples, together with the discrepancy with \citet{wu25}, indicate that caution is required when interpreting the systemic proper motions at their formal precision. A detailed investigation of the origin of these differences, including residual astrometric systematics and sample-selection effects, is beyond the scope of this performance-verification analysis.

\begin{figure}
    \centering
    \includegraphics[width=\columnwidth]{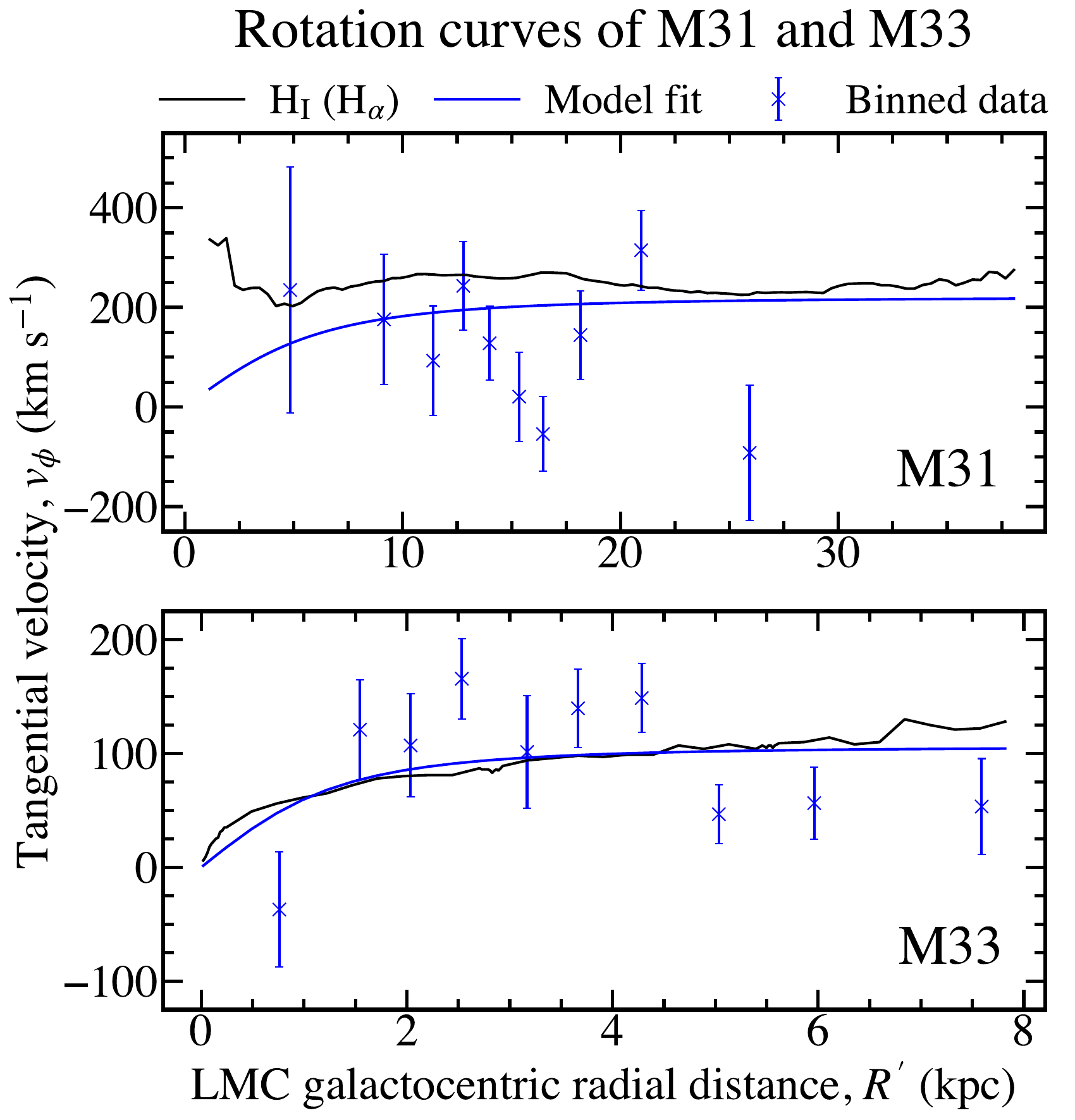}
    \caption{Rotation curves for M31 (upper) and M33 (lower), comparing results from surveys of the cold gas in the galaxies (black lines) to the rotation curve model fit to the data (blue line) and radially binned median values assuming the fit bulk motion, inclination and orientation, with uncertainties determined by bootstrapping (blue error bars). The H{\textsc i} rotation curve for M31 is taken from \cite{chemin09} and the H$_\alpha$ curve for M33 is from \cite{2015kam}. In both cases the shape parameters of the rotation curve model were fixed during the modelling.}
    \label{fig:M31_M33_rot_curve}
\end{figure}

The best-fit model rotation curves are shown in Fig.~\ref{fig:M31_M33_rot_curve}, along with tangential velocities estimated within radial bins. Each point is the median velocity measured by fixing the position, systemic motion, disc inclination, and major axis position angle at the values listed in Table~\ref{table:3d_models}, with uncertainties estimated via bootstrap resampling. Accurate measurements remain challenging at each radius because proper motion uncertainties are large for such distant stars, so the inferred rotation velocities are highly scattered. Of greater interest is the consistency of the model velocity with the known rotation curves of M31 and M33 for the H{\textsc i} and $\rm H\alpha$ gas \citep{chemin09,2015kam}. Differences may result from our assumption of a flat outer rotation curve, which does not necessarily correspond to the true shape of rising or irregular gas rotation curves. Regions where the model lags the gaseous rotation curves may also hint at asymmetric drift slowing down the stellar populations. The stellar disc rotation of M31 and M33 was already detected and modelled using \gaia DR2 by \citet{vdm19}, adopting a framework similar to that used here. Our \gaia DR4 results confirm these earlier detections, while providing more precise constraints on the rotation amplitudes and enabling a more detailed characterisation of the stellar rotation curves. Further improvements are expected with the longer astrometric baseline of \gaia DR5.

\begin{figure*}
    \centering
    \includegraphics[width=0.48\textwidth]{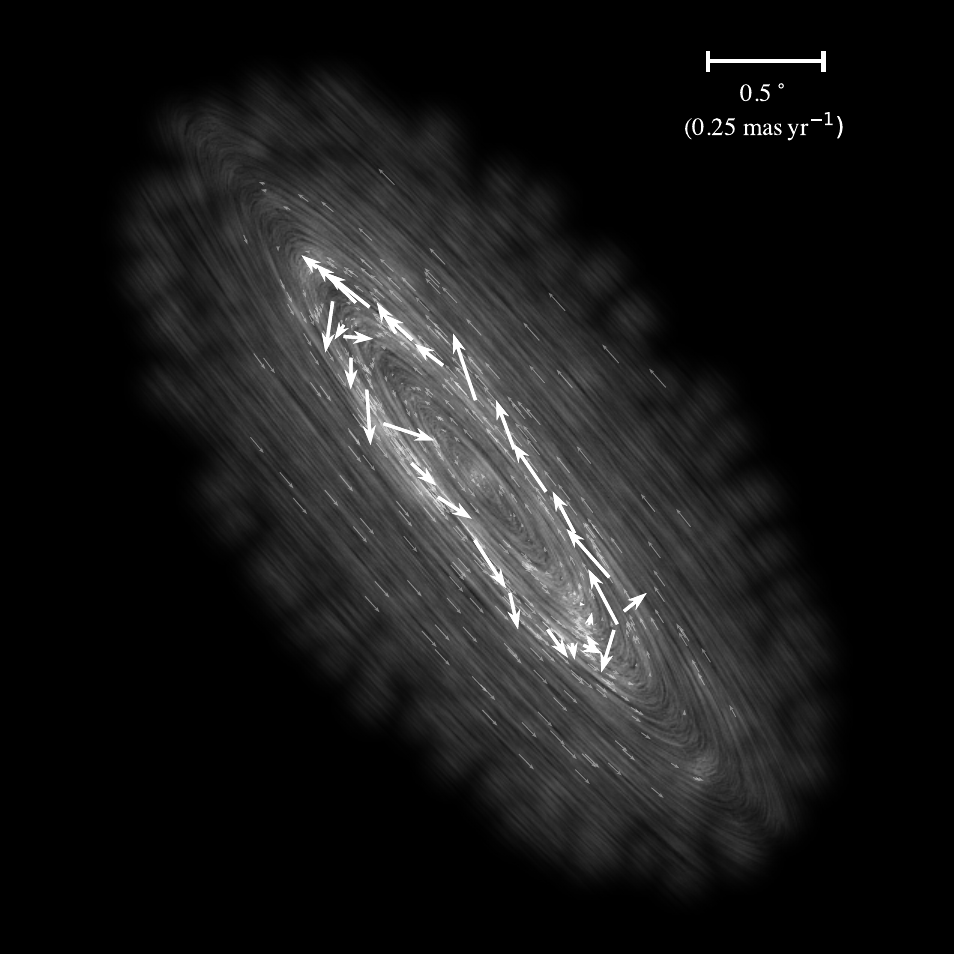}
    \hspace{0.5cm}
    \includegraphics[width=0.48\textwidth]{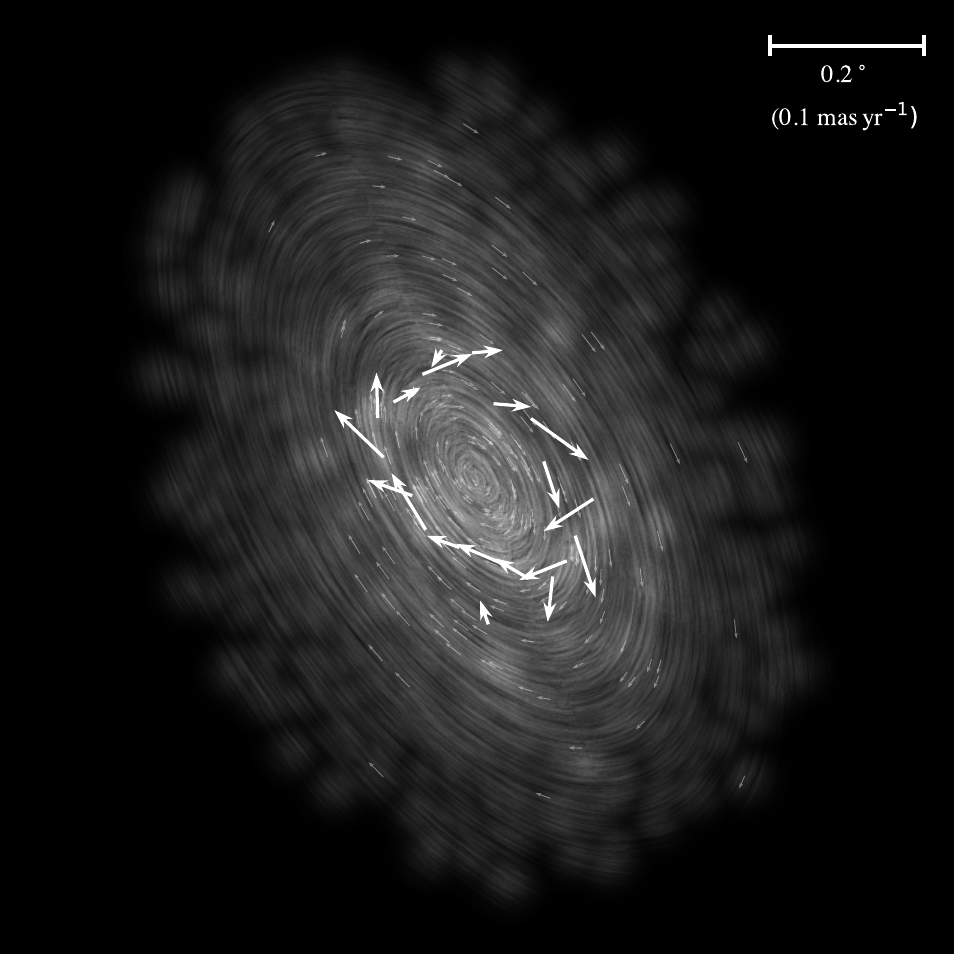}
    \caption{Line-integral convolution representations of the proper motion field of M31 (left) and M33 (right). The line-integral convolution and the small, faint arrows represent the proper motions corresponding to the model with parameters given in Table~\ref{table:3d_models}. The large solid arrows show median measured proper motions of stars in azimuthal bins, defined by azimuth in the modelled, inclined, discs. They are placed at the median radius in each bin. The physical scale, and proper motion scale for the arrows, are as indicated by the respective scale-bars. }
    \label{fig:M31_M33_lic}
\end{figure*}

Following the approach of Fig.~8 of \citet{luri20}, Fig.~\ref{fig:M31_M33_lic} presents the proper motion fields of M31 (left) and M33 (right) using line-integral convolution \citep{cabral_leedom93}. The orientation of the streaks traces the direction of the proper motion vector field, and their brightness reflects the local density. The underlying ordered rotation of both M31 and M33 is clearly revealed in the line-integral convolution maps, whereas the observed data (large solid arrows) exhibit a more irregular pattern.

\subsection{Analysis of the SMC} \label{subsec:SMC}

The SMC does not admit a flat rotating-disc model, so we examine the residual proper motion field after subtracting the bulk motion of the galaxy, including the perspective contraction caused by the SMC's line-of-sight recession velocity.

We adopt a distance of $D_{\text{SMC}} = 62.8$ kpc \citep{cionivdm00} and a line-of-sight recession velocity of $145.6$ \kms \citep{2006AJ....131.2514H}. We take the on-sky centre to be $(\alpha_{0},\delta_{0}) = (12.75^\circ,-73.12^\circ)$ from \citet{gonidakis09}.

\begin{figure*}
    \centering
    \includegraphics[width=0.9\textwidth]{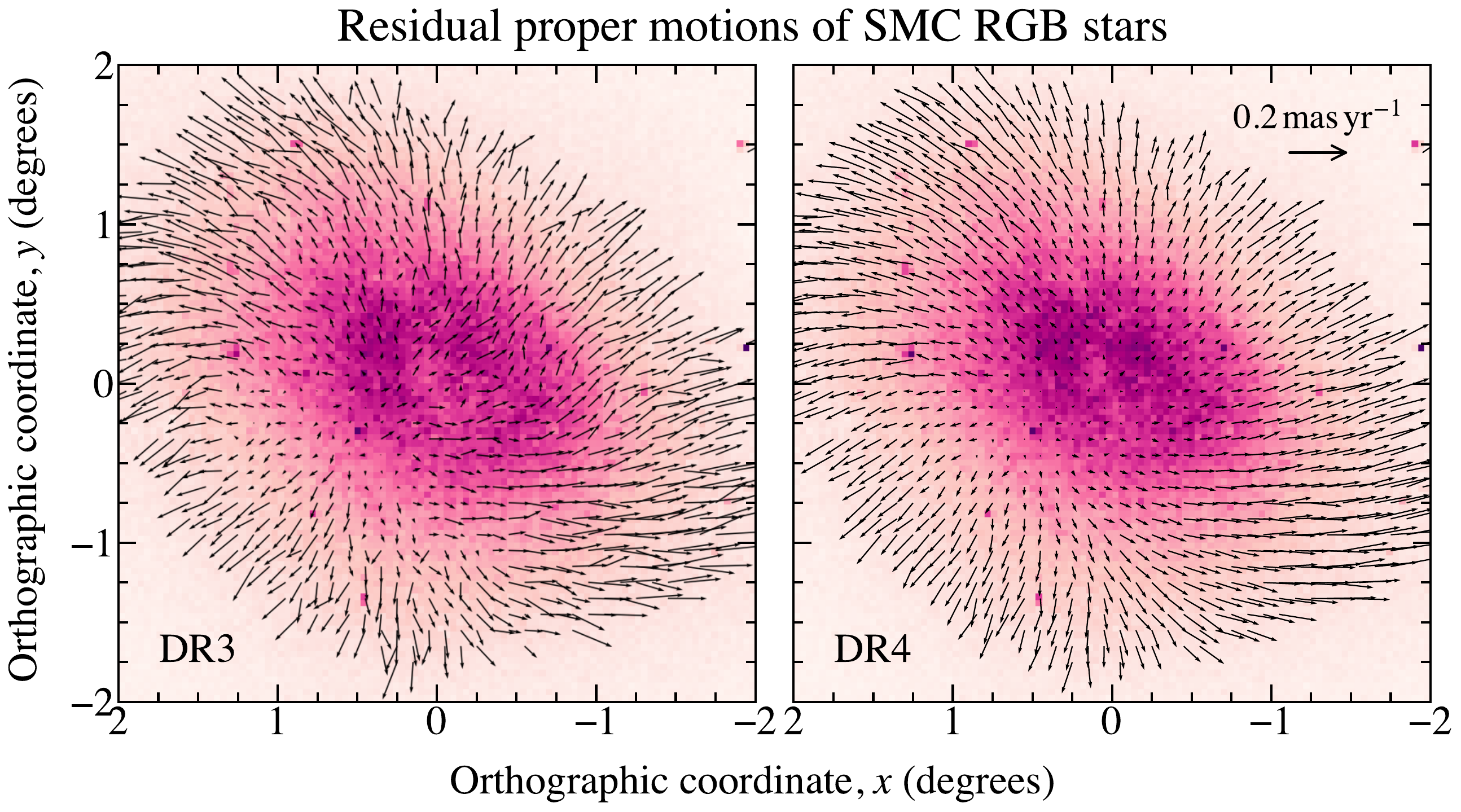}
    \caption{Proper motions of RGB stars within the SMC, after correction for bulk motion and perspective contraction in \gaia DR3 (left) and DR4 (right). The background colour indicates the density of these stars on the sky, and the arrows show the median proper motion for any $0.1^\circ\times0.1^\circ$ bin that contains more than 300 stars. }
    \label{fig:SMCarrows}
\end{figure*}

Figure~\ref{fig:SMCarrows} shows the residual proper motions of red giant branch (RGB) stars in the SMC after subtraction of the bulk proper motion for \gaia DR3 (left) and DR4 (right). We select red giants to reduce contamination from young stars, which are distributed irregularly with substantial substructure \citep[e.g.][]{Zivick21}. The selection follows the colour cuts given by \cite{luri20} for the red clump and red giant stars, illustrated in Fig.~\ref{fig:SMCCMD}. We adopt the median proper motion of the RGB subset as the bulk proper motion, $(\mu_{\alpha*,0},\mu_{\delta,0}) = (0.663, -1.243)$ \masyrnospace; this differs slightly from the full-sample median in Table~\ref{table:summary_astrom} ($0.700, -1.234$ \masyrnospace) because the RGB selection excludes young, kinematically hot populations. The comparison with DR3 provides a clear illustration of the improved proper motion precision in \gaia DR4.

The dominant feature of the proper motion field is a coherent expansion away from the centre of the SMC, consistent with the radial expansion previously detected using HST proper motions by \citet{zivick18} and subsequently refined with \gaia DR2 by \citet{Zivick21}. Several mechanisms may contribute to this expansion. The dominant feature of the proper motion field is a coherent expansion away from the centre of the SMC, with several origins. \citet{staveley-smith97} found that the kinetic energy in the H\textsc{i} shells represents a substantial fraction of the SMC's gravitational binding energy, implying susceptibility to continued disruption, particularly during subsequent close passages with the LMC. \citet{hatzidimitriou05} concluded that most of the H\textsc{i} shells were produced during a single episode of enhanced star formation.  Together, these results suggest that the present-day expansion arises from the combined effects of stellar feedback associated with that event and tidal interactions with the LMC, consistent with the scenario proposed by \citet{Vijayasree2026}.

The \gaia DR4 proper motions reveal this expansion with unprecedented detail and precision. The motion is predominantly radial, with an amplitude that increases at approximately $50$~\micasyr\ per degree, corresponding to about $14$~\kmskpcnospace\ (at the SMC distance). The proper motion field also exhibits a possible signature of rotation; distinguishing between genuine rotation, non-radial tidal stripping, and more complex substructured kinematics is beyond the scope of this work.

\section{Crowded field regions}
\label{sec:cf}

The \gaia catalogue covers most of the sky at high completeness. In extremely crowded stellar fields, however, the nominal source-processing chain reaches its limits. \gaianospace's astrometric crowding limit is approximately $1.05 \times 10^6$ objects deg$^{-2}$, or roughly one source per 12 square arcseconds \citep{gaiadr2mission}. At higher densities, blended stellar images overwhelm the standard onboard windowing strategy, producing substantial incompleteness and visible gaps in the catalogue.

\gaia overcomes these limitations with a special observing mode that acquires full 2D images with the Sky Mapper instrument. \gaia collected Service Interface Function (SIF) images for selected crowded fields and processed them with a dedicated data-reduction pipeline. This pipeline disentangles heavily blended stellar images and recovers sources in regions where crowding prevents reliable measurements from the standard observations \citep[see also][]{gaiadr2mission}.

\gaia DR4 includes sources extracted from these SIF observations \citep{DR4-DPACP-204}. The pipeline supplements the nominal catalogue with newly detected sources and derives their astrometric and photometric properties directly from the 2D detector images. Focused Product Releases (FPRs) between DR3 and DR4 first demonstrated these capabilities by adding approximately half a million sources in the central regions of the globular cluster $\omega$ Centauri \citep{gaia-fpr-cf}. The pipeline therefore extends \gaia DR4's reach into nine crowded field regions. In \gaia DR4, data products from these nine fields are released: $\omega$ Centauri (NGC 5139), Baade's Window, the LMC, the SMC, Sagittarius I, 47 Tuc (NGC 104), M22 (NGC 6656), NGC 4372, and M4 (NGC 6121).

This section focuses on the crowded field data for the LMC, with particular emphasis on the bar region, where source crowding is most severe. We present the LMC results as a representative example; the SMC shows similar performance and completeness.

\begin{figure*}
    \centering
    \includegraphics[width=\textwidth, trim={1cm 0.5cm 1cm 0.5cm},clip]{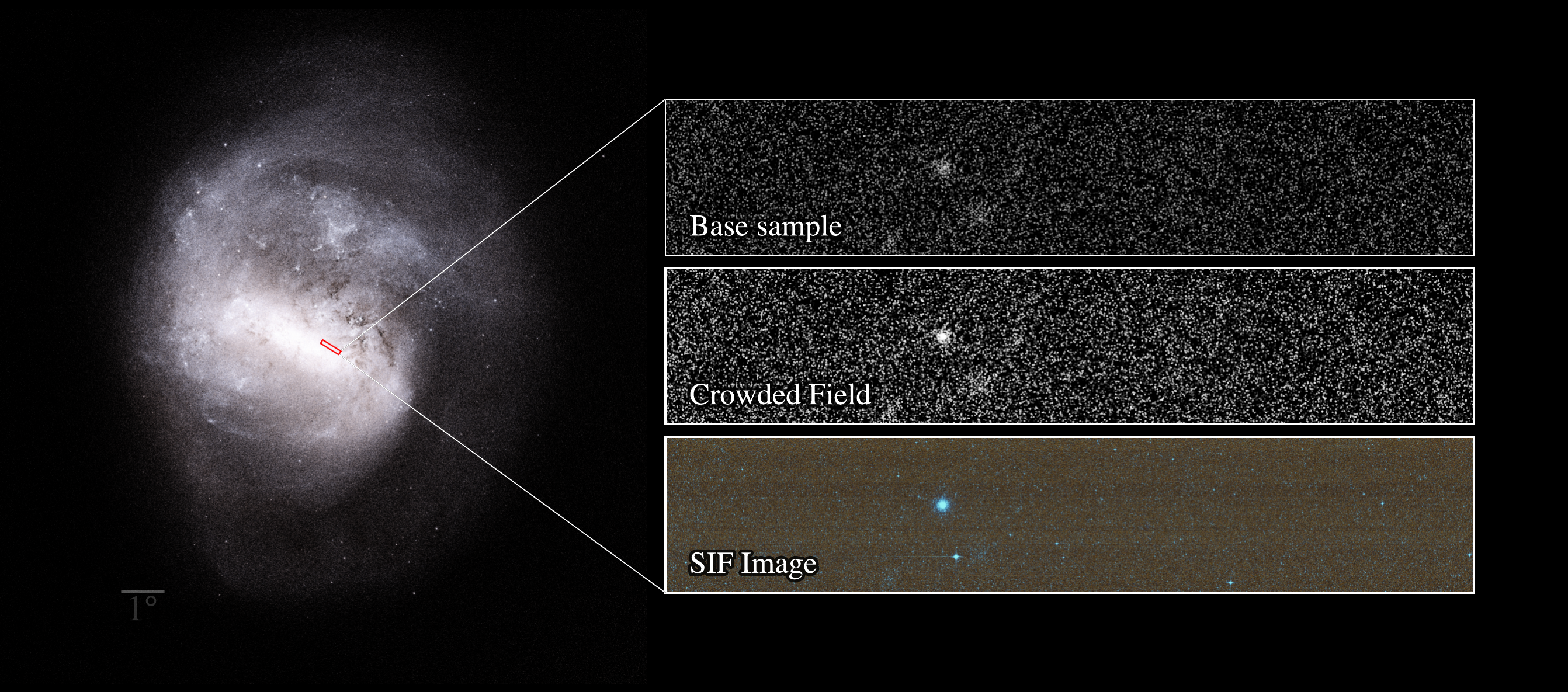}
    \caption{Left: Representation of the LMC derived from astrometric and photometric measurements in the \gaia DR4. This is not a direct photograph; instead, it was constructed by mapping the total radiation detected by \gaia in each pixel and combining it with flux measurements obtained through the spacecraft's three photometric bands, $(G, G_{\mathrm{BP}}, G_{\mathrm{RP}})$, to produce RGB (red, green, and blue) colour information. The image was generated using the LMC base sample (see Sect.~\ref{subsec:spatial_sel}), including MW contaminants. The red rectangle marks the region covered by one of the \gaia SIF images in the LMC bar ($\sim1.4 \times 0.2$\,deg). Right panels (top to bottom): Comparison of the stellar content in the highlighted region as represented by: 1) the LMC base sample; 2) the base sample augmented with sources from the \texttt{gaiadr4.crowded\_field\_source} table; and 3) the corresponding SIF image from the \texttt{gaiadr4.crowded\_field\_image} table (\texttt{image\_id=1795009345098070427}). In the first two panels, sources are weighted by their $G$-band flux, while in the SIF image brighter blue colours correspond to higher flux levels.}
    \label{fig:cf_image}
\end{figure*}

Figure~\ref{fig:cf_image} reconstructs the LMC from DR4 astrometric and photometric measurements and compares source recovery in a highly crowded region of the LMC bar. The left panel is not a direct image. Instead, a reconstruction maps the total radiation detected by \gaia in each pixel and combines it with flux measurements from the three photometric bands $(G, G_{\mathrm{BP}}, G_{\mathrm{RP}})$ to produce RGB colour information. The image uses the LMC base sample (see Sect.~\ref{subsec:spatial_sel}), which includes MW contaminants. The red rectangle marks the region covered by one of the SIF observations.

The right panels compare the crowded field processing in this region. The top panel shows sources from the LMC base sample (from the \texttt{gaiadr4.gaia\_source} table); the middle panel adds sources from the \texttt{gaiadr4.crowded\_field\_source} table. This adds 50\,103 sources to the 40\,175 found by standard processing, demonstrating the incompleteness of the nominal catalogue in this region and the effectiveness of the SIF-based processing. The bottom panel shows the corresponding SIF image from the \texttt{gaiadr4.crowded\_field\_image} table (\texttt{image\_id=1795009345098070427}), where brighter blue colours indicate higher flux levels.

\begin{figure}
\centering
\includegraphics[width=0.95\columnwidth]{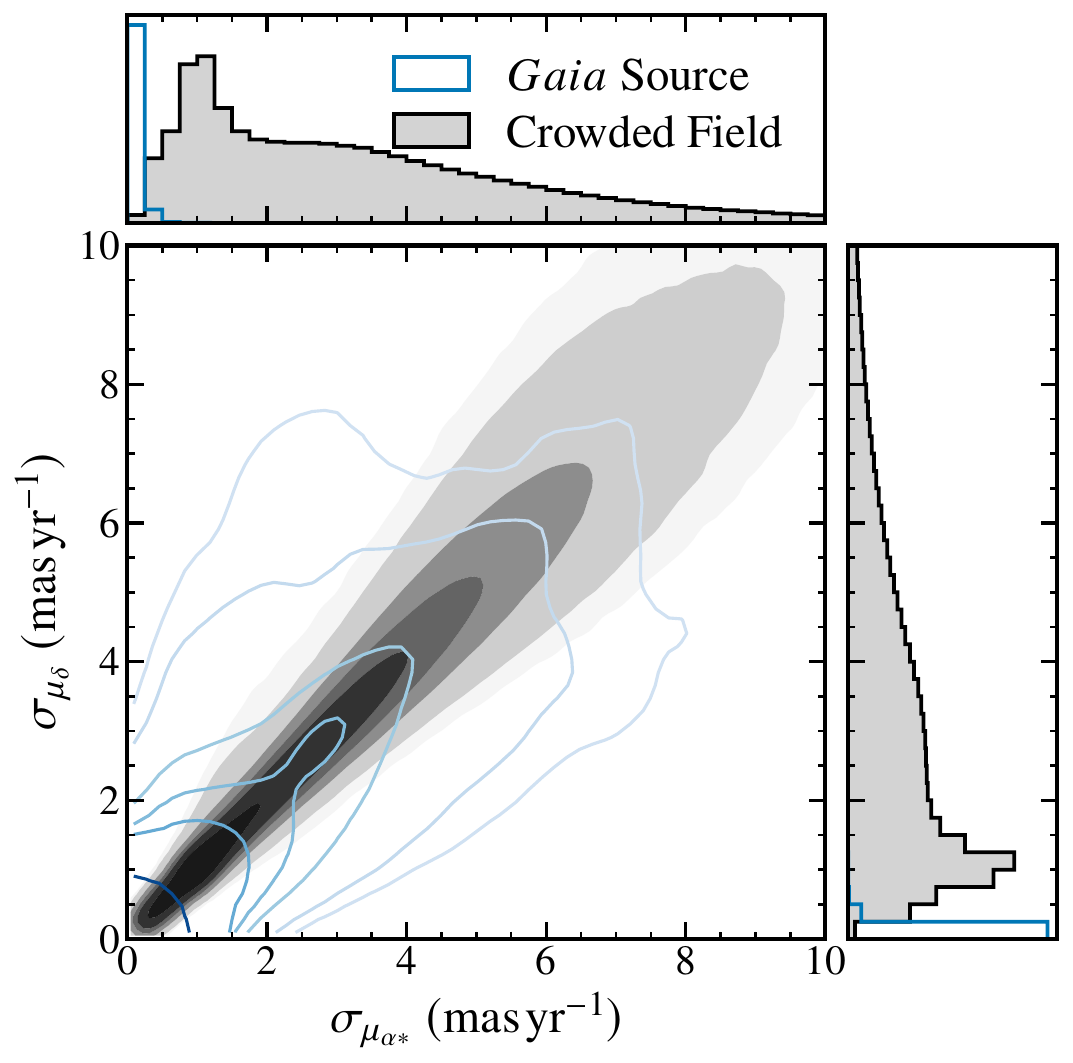}

\caption{Proper motion uncertainty distribution for stars in the LMC footprint, comparing the \texttt{gaiadr4.crowded\_field\_source} table (grey contours) with the LMC base sample in \gaia DR4 (blue contours). The normalised distributions of the proper motion uncertainties in right ascension $\sigma_{\mu_{\alpha*}}$ and declination $\sigma_{\mu_{\delta}}$ are shown in the top and right panels, respectively. No MW contamination removal was performed.}
\label{fig:cf_errors}
\end{figure}

Because SIF images use full 2D readout rather than the dedicated small windows allocated to individual sources in nominal operations, their astrometric precision follows a different trade space. Figure~\ref{fig:cf_errors} compares the distribution of proper motion uncertainties for sources within the LMC footprint. The crowded field sample (\texttt{gaiadr4.crowded\_field\_source} table, grey contours) exhibits systematically larger proper motion uncertainties and a broader uncertainty distribution than the LMC base sample (\texttt{gaiadr4.gaia\_source} table, blue contours).

\section{Limitations and lessons learned}
\label{sec:limitations}

This section summarises the limitations identified and the lessons learned during the preparation of this PVP. Section~\ref{subsec:stellar_param} covers stellar parameters and abundances, whereas Sect.~\ref{subsec:CMD_limitations} examines the selection of stellar populations using the colour–magnitude diagram (CMD).

\subsection{Stellar parameters and abundances}
\label{subsec:stellar_param}

\subsubsection{Stellar parameters from XP spectra}

Many member stars of the LMC, SMC, M31, and M33 are bright enough for regular GSP-Phot stellar parameters \citep{2023A&A...674A..27A}, but \gaia DR4 GSP-Phot produces unreliable results because it converges to foreground MW dwarf solutions for most of these stars, assigning distance estimates too low for their extragalactic nature. We therefore reprocessed all member stars with GSP-Phot using dedicated distance priors centred on 49.6~kpc for the LMC \citep{pietrzynski19}, 62.8~kpc for the SMC \citep{cionivdm00}, 785~kpc for M31 \citep{2005MNRAS.356..979M} and 840~kpc for M33 \citep{2015kam}. No apparent magnitude limit was imposed for this reprocessing. These results are stored in separate tables: \texttt{gaiadr4.lmc\_smc\_members} and \texttt{gaiadr4.m31\_m33\_members}; the standard GSP-Phot outputs remain in \texttt{gaiadr4.ap\_xp}.

\subsubsection{Chemical abundances from XP spectra}

Given the successful metallicity \citep[e.g.][]{2023ApJS..267....8A} and [$\alpha$/Fe] \citep[e.g.][]{2024ApJS..272....2L} estimates from XP spectra in \gaia DR3, we attempt a similar approach on the new XP spectra for LMC and SMC members. \xgboost regression models \citep{chen_guestrin16} are trained on literature values from \textit{APOGEE}~DR17 \citep{2022ApJS..259...35A}, which contains many distant red giant stars including a subset from the LMC itself. The training sample is restricted to temperatures below 5400~K and surface gravities below 4.1, i.e.\ only red-giant stars are considered. Separate \xgboost models are trained for [M/H], [$\alpha$/Fe], [Mg/Fe] and [Ca/Fe].

The resulting abundance estimates are too noisy for meaningful constraints. For each abundance, several \xgboost models are trained with randomly shuffled training-sample order, producing an ensemble of predictions. Individual predictions yield plausible abundance values, but the ensemble average is essentially constant across the LMC with no detectable variation. Re-fitting the XP spectra with alternative regularization and truncation methods from Andrae et al. (in prep.) does not improve the results. The combination of \gaia DR4 XP spectra and \xgboost regression is therefore too noisy to reveal the weak abundance signals in LMC member stars, which are comparatively faint by \gaia standards. These conclusions are specific to the faint LMC members studied here and do not necessarily extend to brighter MW stars. Alternative methods beyond \xgboost may succeed for LMC or SMC members.

\subsubsection{Atmospheric parameters from \textit{GSP-Spec} spectra}

Thousands of GSP-Spec spectra are available for LMC and SMC star candidates, but their signal-to-noise ratios and the precision of the derived stellar parameters span a wide range. In the LMC, the observed sample reaches both the brightest blue-loop (BL) stars and the full asymptotic giant branch (AGB). The BL population shows higher S/N ratios (mean S/N $\sim$18), while AGB stars are observed at lower S/N, with a mean value of $\sim$7. Consequently, GSP-Spec stellar parameters typically carry larger uncertainties and more quality flags than those obtained for the bulk of MW stars.

The GSP-Spec metallicities and $\alpha$-abundances have been calibrated using a literature reference sample \citep{DR4-palicio}. To validate this calibration at the low S/N regime, we performed a cross-match with \textit{APOGEE}~DR17 of the LMC clean sample. There are more than $\sim$35,000 stars in common, although around $\sim$3\,000 have line-of-sight velocities in the range of 180 to 350 km s$^{-1}$, consistent with being associated with the LMC. The comparison of the LMC sample reveals a significant offset with respect to the calibrated GSP-Spec metallicities (with a median offset of $\sim$0.15 dex and median absolute deviation of 0.26 dex for the General Sample). Uncalibrated metallicities agree better, with a median offset of -0.02 dex, for all the populations, and a larger median absolute deviation of 0.3 dex. In particular, the agreement is better for BL stars (median offset of 0.0 dex) than for AGB stars ($\sim$-0.3 dex), but the scatter remains substantial in both cases, exceeding 0.4 dex. There is an excellent agreement between APOGEE and GSP-Spec if the stars with line-of-sight velocities consistent with being MW stars are selected (median bias of 0.02 dex, with a median absolute deviation of 0.1 dex).

Therefore,  the calibration of GSP-Spec metallicities is optimised for high S/N MW stars, and there is a non-negligible offset and, most importantly, a significant dispersion in the metallicity values with respect to the literature. Based on this analysis, we refrain from using the GSP-Spec metallicities from the present analysis of the LMC and SMC stellar populations. GSP-Spec nevertheless represents an unprecedentedly large spectroscopic sample for both galaxies, providing reliable effective temperatures and surface gravities for thousands of sources, with almost one thousand belonging to the Medium and High Quality Samples \citep{DR4-palicio}. The comparison above indicates that a dedicated calibration tailored to these stellar populations is required before reliable metallicities and $\alpha$ abundances can be derived for scientific analysis. This calibration is beyond the scope of this work.

\subsection{Stellar populations in the CMD}
\label{subsec:CMD_limitations}

\begin{figure*}
    \centering
    \includegraphics[width=0.9\textwidth]{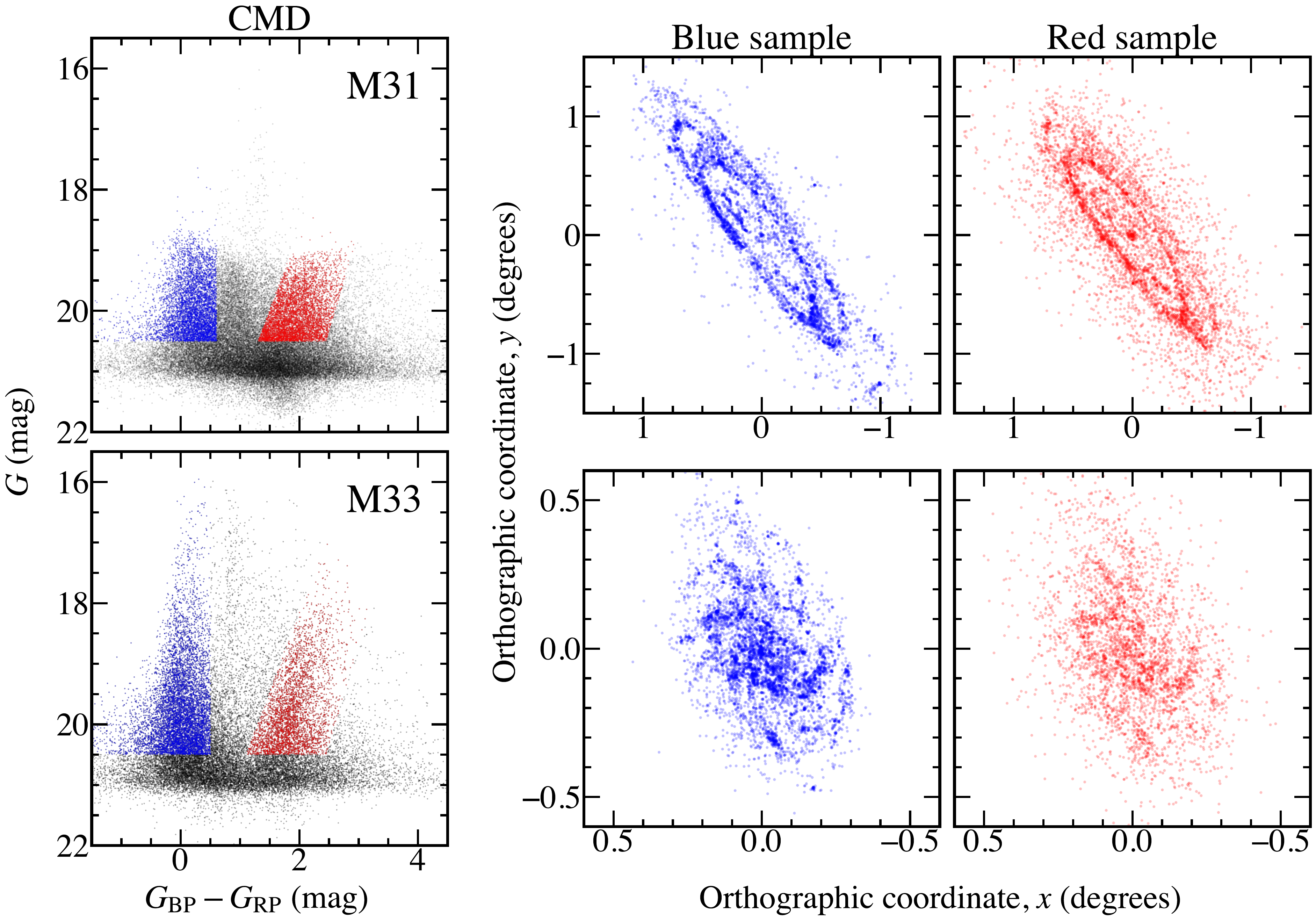}
    \caption{Comparison of the morphological structure of M31 and M33 using different CMD selections. The top row shows M31, while the bottom row shows M33. The left panels display the CMDs, with the full stellar sample shown in grey and the stars enclosed within the red and blue selection polygons (as defined in Sect.~\ref{subsec:CMD_limitations}) highlighted in red and blue, respectively. The central and right panels present the spatial distributions of the blue and red stellar samples, respectively. The sky distributions are shown in an orthographic Cartesian coordinate system $(x, y)$ centred on M31 and M33, adopting central coordinates of $(\alpha_0,\delta_0) = (10.68^\circ, 41.27^\circ)$ for M31 and $(23.46^\circ, 30.66^\circ)$ for M33.}
    \label{fig:m3x_cmd}
\end{figure*}

\citet{luri20} showed that \gaia (E)DR3 can resolve multiple stellar populations in the CMD of the LMC and SMC (see their Sect.~2.3). Figure~\ref{fig:m3x_cmd} shows that \gaia DR4 photometry resolves two distinct stellar populations in the CMDs of the more distant M31 and M33. Blue and red stars are selected for each galaxy with the following polygons in the $G_{\text{BP}}-G_{\text{RP}}$ versus $G$ CMD:
\begin{description}
    \item[M31 Blue:] [-1,20.5], [0.6,20.5], [0.6,16], [-1,16]
    \item[\hspace{0.67cm} Red:] [1.3,20.5], [2.25,18], [2.9,19],  [2.45,20.5]
    \item[M33 Blue:] [-1,20.5],[0.5,20.5],[0.5,16],[-1,16]
    \item[\hspace{0.68cm} Red]: [1.1,20.5],[2.05,18],[2.9,19],[2.45,20.5],
\end{description}
The left panels of Fig.~\ref{fig:m3x_cmd} display these CMD selections. The central and right panels show the on-sky distributions of the two selected populations for M31 and M33, respectively.

For both galaxies, the blue and red stellar populations share similar overall morphologies but differ in key details. In M31, the disc is more extended in the blue population, while the red population more clearly delineates the central bulge. This trend from young to old populations agrees with the recent HST mapping of M31 by \citet{2025ApJ...979...35C}. In M33, a multi-armed spiral structure is present in both, yet much clearer in the blue sample. Blue stars outline spiral arms more effectively and highlight multiple clumpy overdensities likely related to star-forming regions. Red stars of M33 show a weaker multi-armed pattern and no $m=2$ spiral signal, unlike WISE images \citep{2019ApJS..245...25J} or HST CMD selections \citep{2023ApJ...957....3S}. This difference arises because \gaia optical photometry is more affected by extinction than the near-infrared bands of HST or WISE, and because \gaia reaches a shallower photometric depth. Overall, the images in Fig.~\ref{fig:m3x_cmd} show a marked improvement over similar images produced with \gaia DR2 \citep{vdm19}, with current data revealing more detailed structure such as M31's bulge.

\section{Legacy datasets and tables associated with the PVP}
\label{sec:legacy}

The \gaia archive provides the samples used in this work \citep{DR4-DPACP-297}. The table \texttt{gaiadr4.lmc\_smc\_members} gives LMC and SMC membership results, including membership probabilities, astrometry derived from each host galaxy's geometry, namely in-plane coordinates and velocities, and astrophysical parameters from dedicated GSP-Phot processing. The table \texttt{gaiadr4.m31\_m33\_members} gives membership results, astrometry, and astrophysical parameters from dedicated GSP-Phot processing for M31 and M33. Neither table duplicates data already available in standard archive tables, such as the astrometric and photometric columns in \texttt{gaiadr4.gaia\_source} and the standard GSP-Phot outputs in \texttt{gaiadr4.ap\_xp}.

\section{Conclusions}
\label{sec:conclusions}

This work uses \gaia DR4 observations of resolved stellar populations in the LMC, SMC, M31, and M33 to evaluate survey performance across distances of $\sim50$--$800$ kpc. The completeness and precision of the new release enable substantial improvements over \gaia DR3. This work examines only a fraction of the dataset's scientific potential for studies of the Magellanic Clouds and the Andromeda system. The main findings are:

\begin{itemize}
    \item We obtained clean \gaia DR4 samples for the LMC, SMC, M31, and M33 after removing the MW foreground contamination. The resulting membership classifications are included in the \gaia archive (see Sect.~\ref{sec:legacy}), allowing users to directly select likely members of each galaxy. These samples improve upon the \gaia DR3 data in completeness and data quality, as shown in Figs.~\ref{fig:XMC_observables} and \ref{fig:M3X_observables}.
    \item The improved astrometry (Fig.~\ref{fig:pm_comparison}) effectively suppresses the characteristic parallax zero-point sawtooth induced by the mission scanning law, which was previously clearly visible in the LMC and SMC (Fig.~\ref{fig:XMC_observables}) and which affected their observable space as well as the LMC in-plane maps (Figs.~\ref{fig:XMC_inplane} and~\ref{fig:dispersion_comparison}). The combination of improved astrometry and the increased number of stars with line-of-sight velocity measurements enables new velocity profiles with tighter constraints on the kinematic parameters (Fig.~\ref{fig:vel_curves_comparison}).
    \item  Our investigation of the LMC rotation model as a function of galactocentric radius (Fig.~\ref{fig:model_vs_r}) identified signatures that are consistent with a warped disc: the inclination varies from $i\sim15^\circ$ at $R'\sim1$ kpc to $\sim33^\circ$ in the outer regions, while $\Omega$ increases from $\sim300^\circ$ to $\sim320^\circ$ across the bar. We also derived a refined kinematic centre at $(\alpha_0,\delta_0)=(80.98^{+0.33}_ {-0.07}\,^\circ,-69.30^{+0.04}_ {-0.14}\,^\circ)$.
    \item The proper motions of stars in M31 and M33 are close to the sensitivity limit of the \gaia mission, with large measurement uncertainties and intrinsic scatter preventing the construction of resolved stellar velocity maps such as those produced for the LMC. However, the proper-motion systematics are substantially improved in \gaia DR4 compared to DR3: the amplitude of the spatial variations in the proper motion zero points, as traced by quasars across the M31 field (Fig.~\ref{fig:zero_point_M31}), is reduced by a factor of $\sim3$.
    \item We constructed a rotation model that yields systemic motions of $(\mu_{\alpha*,0},\mu_{\delta,0})=(19^{+2}_{-7},{}^{+1}_{-2},-68^{+2}_{-17},{}^{+5}_{-4})$~\micasyr for M31 and $(67^{+4}_{-4},{}^{+1}_{-0},9^{+3}_{-6},{}^{+1}_{-1})$~\micasyr for M33 (Table~\ref{table:3d_models}), where the first and second uncertainties are statistical and systematic, respectively. These measurements provide additional constraints for M31-MW orbital modelling. The listed systematic uncertainties do not include a possible dependence on sample selection (i.e., blue vs. red stars), which remains to be studied in subsequent studies. Our initial exploration suggests that this may introduce additional uncertainties.
    \item Despite these limitations, \gaia DR4 reveals detectable disc rotation in both M31 and M33. The rotation models yield the rotation curves of both galaxies (Fig.~\ref{fig:M31_M33_rot_curve}) and their projected rotation fields (Fig.~\ref{fig:M31_M33_lic}), demonstrating the potential of \gaia proper motions to constrain the internal kinematics of galaxies beyond the MW and the Clouds.
    \item For the SMC, the proper motion field shows an expansion away from its centre (Fig.~\ref{fig:SMCarrows}). This expansion is approximately radial, with a magnitude that increases at roughly $50$~\micasyr\ per degree, corresponding to about $14$~\kmskpcnospace\ at the SMC distance.
    \item The SIF observations contribute sources to \gaia DR4 (Fig.~\ref{fig:cf_image}). The astrometric precision from these images cannot be directly compared with \gaianospace's nominal observing mode (Fig.~\ref{fig:cf_errors}), yet the data improve completeness in crowded field regions.
    \item Stellar parameters derived from \gaia DR4 XP spectra are provided, and archival tables also contain astrophysical parameters from dedicated GSP-Phot processing; however, the combination of XP spectra and \xgboost regression yield chemical abundance estimates that are too noisy to reliably recover the weak abundance signatures in LMC and SMC stars. GSP-Spec metallicities are not included in the present analysis, since a dedicated calibration tailored to these systems is required to obtain reliable stellar parameters, particularly metallicities and $\alpha$ abundances, for scientific use.
    \item We used M31 and M33 photometry to study morphology as a function of colour. In both galaxies, blue and red stellar populations exhibit broadly similar but clearly distinct morphologies (Fig.~\ref{fig:m3x_cmd}). Their inferred kinematic parameters also depend on colour selection (Sect.~\ref{subsec:M3X_inplane}), particularly for M31, highlighting the sensitivity of global kinematic measurements to the adopted stellar population and motivating our use of the full sample as the fiducial tracer. This represents an improvement over previous \gaia data releases, although it does not reach the photometric depth of dedicated surveys.
\end{itemize}

We cover only a fraction of the \gaia DR4 release's potential for Local Group science. A systematic exploitation of the dataset, including chemodynamical modelling and joint analysis for ongoing and future surveys, is planned in follow-up works.

\begin{acknowledgements}
    Assigning authorship for this present work is challenging, given the years of contributions from many individuals and groups with varying levels of ongoing involvement. Rather than discussing the complexities of authorship attribution, we alphabetically list each core author's contributions below to provide explicit descriptions of their roles in this work.

    R.~Andrae contributed to writing the project proposal, led the nominal and dedicated GSP-Phot processing, investigated chemical abundance estimates from XP spectra, and compiled and prepared the data for inclusion in the \gaia archive.
    L.~Chemin contributed to the analysis and validation of the kinematics of the LMC, M31, and M33, and the comparisons with \gaia DR3.
    M.~Fouesneau led the proposal for the release paper, contributed to the analysis sections of M31 and M33, determined the astrometric zeropoints, contributed to the interpretation of the results, and contributed to the manuscript.
    D.~Hatzidimitriou contributed to the discussions and the results related to the Clouds, and the SMC in particular.
    Ó.~Jiménez-Arranz led and coordinated the collaborative effort, performed analyses of the LMC and SMC clean samples, contributed to the \gaia DR3 and DR4 comparison and crowded field analyses, led the writing of the manuscript, and homogenised all figures.
    G.~Kordopatis was an active member in the discussions regarding the various results of the paper during the overall duration of the project and helped with the validation of the parameters.
    A.~J.~Korn was involved in the analysis and assessment of the GSP-Phot results for LMC and SMC stellar compositions and served as project outreach coordinator.
    A.~Lobel studied selected kinematic LMC samples for astrophysical parameters (including [M/H]) and velocity maps from different modules GSP-Phot and GSP-Spec.
    X.~Luri contributed to the discussion of the classifiers used for the clean samples.
    P.~J.~McMillan did the modelling and analysis to determine the structural and kinematic properties of the galaxies, created the associated figures, and contributed to their discussion.
    C.~Navarrete investigated the atmospheric parameters of LMC and SMC stars derived from the GSP-Spec module, explored possible correlations between [M/H] and stellar populations and their kinematics, assessed biases relative to literature values, and evaluated the limitations of the derived parameters.
    M.~Romero-G\'omez explored the GSP-Phot astrophysical parameters, in particular, the absorptions, and contributed to the discussions and the results.
    M.~Schölch provided the UMAP and neural network classification of the M31/M33 samples and contributed to the crowded field uncertainties analysis.
    M.~Semczuk analysed the stellar populations in the CMD of M31 and M33.

    All authors provided feedback to the paper and checked the results.

    We thank the anonymous referee for their constructive comments and suggestions, which helped us improve the quality and clarity of the manuscript.
    We are grateful to F. Figueras for her careful review of the manuscript and valuable comments, which improved the readability of the paper and helped strengthen our analysis.
    We would like to thank M. Bellazzini and P. Montegriffo for the fruitful discussions on the spectral features of stellar populations and possible use of synthetic photometry.

    This work presents results from the European Space Agency (ESA) space mission {\it Gaia}. {\it Gaia} data are being processed by the {\it Gaia} Data Processing and Analysis Consortium (DPAC). Funding for the DPAC is provided by national institutions, in particular the institutions participating in the {\it Gaia} Multilateral Agreement (MLA). The {\it Gaia} mission website is \url{https://www.cosmos.esa.int/gaia}. The {\it Gaia} archive website is \url{https://archives.esac.esa.int/gaia}. The detailed list of acknowledgements for the {\it Gaia} mission and data processing can be found in \citet{DR4-DPACP-297} and at \url{https://gea.esac.esa.int/archive/documentation/GDR4/Miscellaneous/sec_acknowl}. Instructions for how to acknowledge the use of {\it Gaia} data are given at \url{https://www.cosmos.esa.int/web/gaia-users/credits}.

    This research made use of the NASA/IPAC Extragalactic Database, which is funded by the National Aeronautics and Space Administration and operated by the California Institute of Technology.

    This research has used NASA's Astrophysics Data System, the VizieR catalogue access tool (CDS, Strasbourg, France).

    Part of the \gaia data processing is supported by the French space agency (CNES), in particular the GSP-Phot and GSP-Spec processing used in this work.

    OJA acknowledges funding from ``Swedish National Space Agency 2023-00154 David Hobbs The GaiaNIR Mission'' and ``Swedish National Space Agency 2023-00137 David Hobbs The Extended Gaia Mission.''

    MF and RA acknowledge the support from the DLR (German space agency) via grants 50QG0602, 50QG1001, 50QG1403, and 50QG2102.

    LC acknowledges the financial support from the French Agence Nationale de la Recherche ANR.

    MS acknowledges funding by the European Union under the Horizon Europe Marie Skłodowska-Curie Actions Doctoral Network grant agreement no. 101072454 @HorizonEU research and innovation programme.

    AJL acknowledges in part funding by the Belgian Federal Science Policy Office - Policy for Science Program Contract No. P4S/251/Gaia-BRASS.

    MRG and XL acknowledge that this work was (partially) supported by the Spanish MICIN/AEI/10.13039/501100011033 and by "ERDF A way of making Europe" by the European Union through grants PID2021-122842OB-C21 and PID2024-157964OB-C21, the Institute of Cosmos Sciences University of Barcelona (ICCUB, Unidad de Excelencia María de Maeztu) through grant CEX2024-001451-M and the project 2021-SGR-00679 GRC de l’Agència de Gestió d’Ajuts Universitaris i de Recerca (Generalitat de Catalunya).

    \\
    \textit{Software:}
    This publication made extensive use of the online authoring Overleaf platform (\url{https://www.overleaf.com/}).
    The data processing and analysis made use of
    \textsc{cmasher} \citep{cmasher},
    \textsc{ipython} \citep{ipython},
    \textsc{jupyter} \citep{jupyter},
    \textsc{matplotlib} \citep{matplotlib},
    \textsc{numpy} \citep{numpy},
    \textsc{pandas} \citep{pandas...paper, pandas...software},
    \textsc{scikit-learn} \citep{sklearn},
    \textsc{topcat} \citep{Taylor2005}, and
    \textsc{xgboost} \citep{chen_guestrin16}
\end{acknowledgements}

\bibliography{references}

\begin{appendix}
\label{sec:appendix}

\section{\gaia archive queries}
\label{app:queries}

The LMC base sample selection can be reproduced using the following ADQL query\footnote{The asterisk (*) retrieves all columns from the table. For improved memory usage and computational efficiency, replace it with a list of only the columns of interest.} in the \gaia archive\footnote{\url{https://gea.esac.esa.int/archive/}}:

\begin{verbatim}
SELECT * FROM gaiadr4.gaia_source AS g
WHERE DISTANCE(g.ra, g.dec, 81.28, -69.78) <= 15
AND g.parallax IS NOT NULL
AND g.phot_g_mean_mag IS NOT NULL
AND g.phot_bp_mean_mag IS NOT NULL
AND g.phot_rp_mean_mag IS NOT NULL
AND g.phot_g_mean_mag < 20.5
\end{verbatim}

For the SMC:

\begin{verbatim}
SELECT * FROM gaiadr4.gaia_source AS g
WHERE DISTANCE(g.ra, g.dec, 12.75, -73.12) <= 10
AND g.parallax IS NOT NULL
AND g.phot_g_mean_mag IS NOT NULL
AND g.phot_bp_mean_mag IS NOT NULL
AND g.phot_rp_mean_mag IS NOT NULL
AND g.phot_g_mean_mag < 20.5
\end{verbatim}

For M31\footnote{\label{fn:m31m33}Beyond the spatial cut described above, an additional elliptical selection is applied to both M31 and M33 (see Sect.~\ref{subsubsec:M3X_classif}). The adopted axis ratios and position angles are $q = 1/2$ and $53^\circ$ for M31, and $q = 0.5/0.7$ and $65^\circ$ for M33. The resulting base samples comprise 114~657 sources in M31 and 32~595 sources in M33.}:

\begin{verbatim}
SELECT * FROM gaiadr4.gaia_source AS g
WHERE DISTANCE(g.ra, g.dec, 10.68, 41.27) <= 2.5
AND g.parallax IS NOT NULL
AND g.phot_g_mean_mag IS NOT NULL
AND g.phot_bp_mean_mag IS NOT NULL
AND g.phot_rp_mean_mag IS NOT NULL
\end{verbatim}

For M33\textsuperscript{\footref{fn:m31m33}}:

\begin{verbatim}
SELECT * FROM gaiadr4.gaia_source AS g
WHERE DISTANCE(g.ra, g.dec, 23.46, 30.66) <= 1.5
AND g.parallax IS NOT NULL
AND g.phot_g_mean_mag IS NOT NULL
AND g.phot_bp_mean_mag IS NOT NULL
AND g.phot_rp_mean_mag IS NOT NULL
\end{verbatim}

We also provide example queries for the legacy datasets and tables associated with the PVP (see Sect.~\ref{sec:legacy}). The LMC and SMC member catalogue can be accessed with

\begin{verbatim}
SELECT * FROM gaiadr4.lmc_smc_members
\end{verbatim}

while the corresponding M31 and M33 member catalogue can be queried with

\begin{verbatim}
SELECT * FROM gaiadr4.m31_m33_members
\end{verbatim}

\section{Details of the LMC/SMC and M31/M33 neural network classifiers}
\label{app:classif_val}

\begin{figure}
    \centering
    \includegraphics[width=\columnwidth]{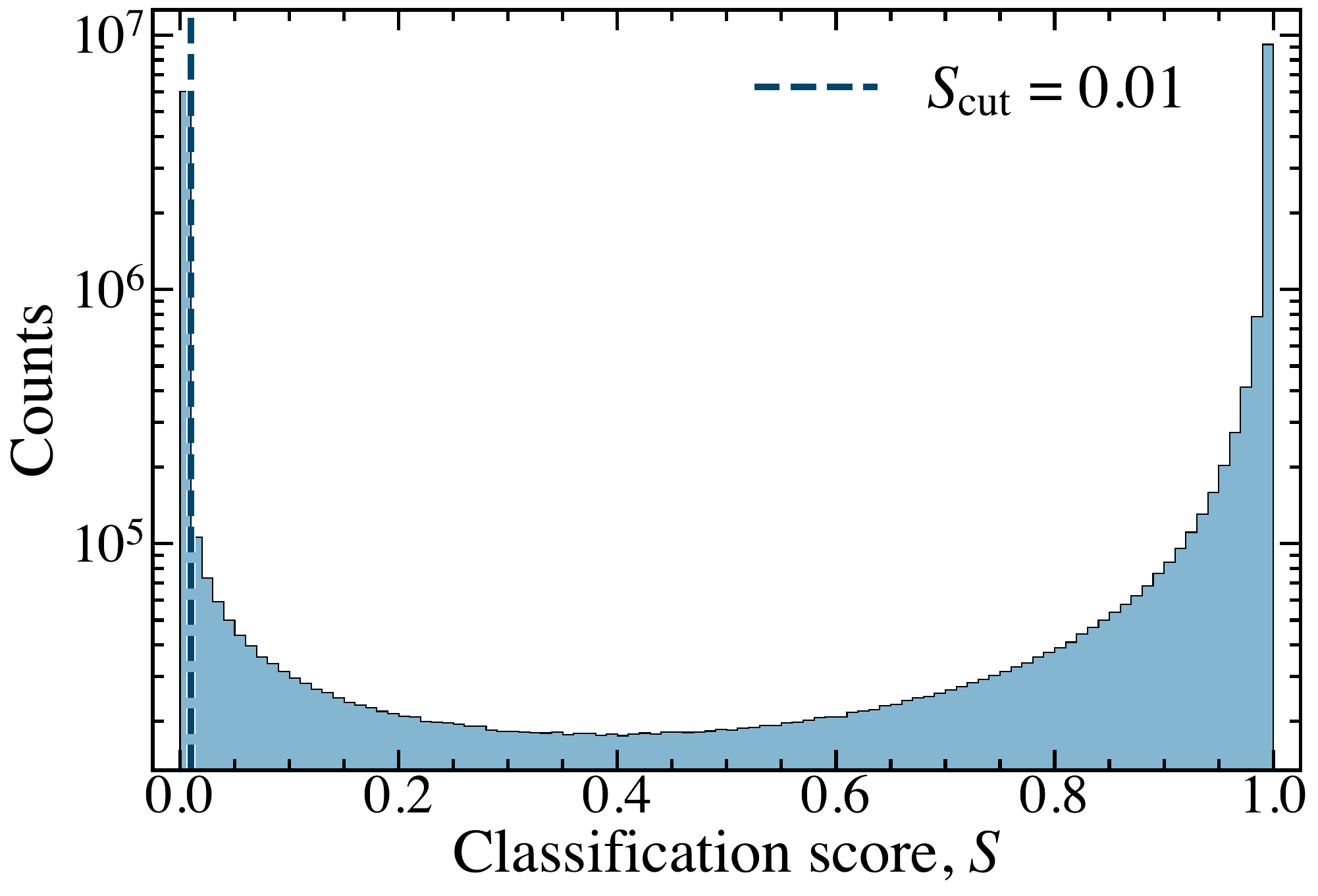}
    \caption{Distribution of the classification score $S$ for the LMC base sample obtained from the neural network model (see Sect.~\ref{subsec:classifier}). Values of $S$ close to 1 (0) correspond to a high probability of being an LMC (MW) star. The adopted threshold in this work, $S_{\text{cut}} = 0.01$, is indicated by a dark blue vertical line.}
    \label{fig:score_dist}
\end{figure}

Figure \ref{fig:score_dist} shows the bimodal distribution of classifier $S$ scores for the LMC, illustrating the adopted threshold $S_{\mathrm{cut}}=0.01$ that defines the clean sample in Sect.~\ref{subsec:classifier}.

\begin{figure*}
    \centering
    \includegraphics[width=\columnwidth]{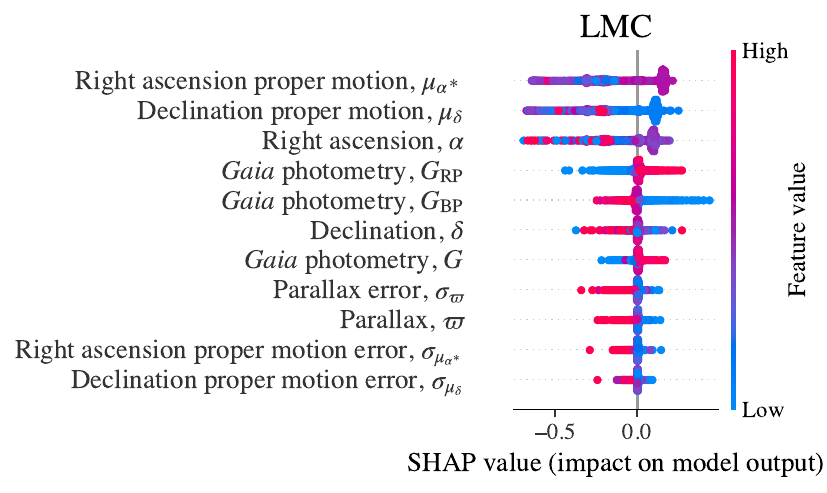}
    \includegraphics[width=\columnwidth]{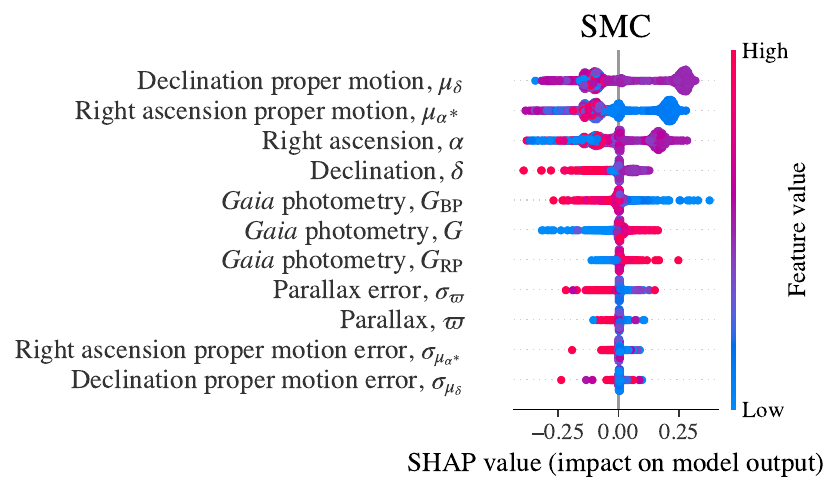}
    \includegraphics[width=\columnwidth]{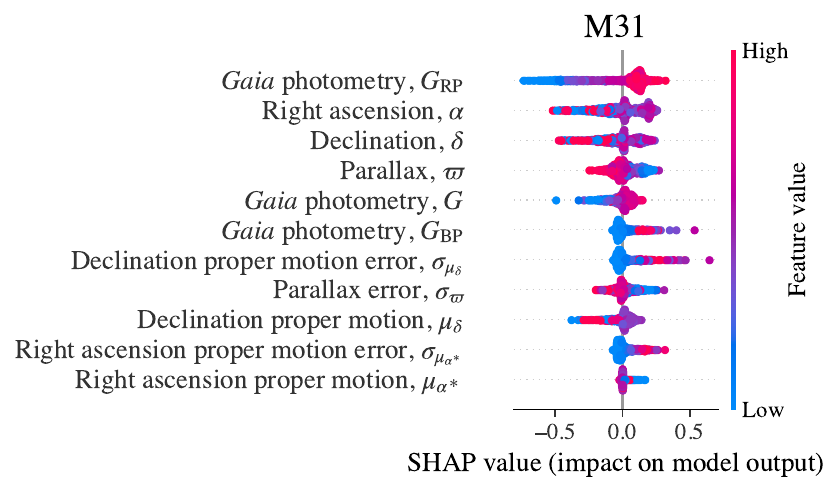}
    \includegraphics[width=\columnwidth]{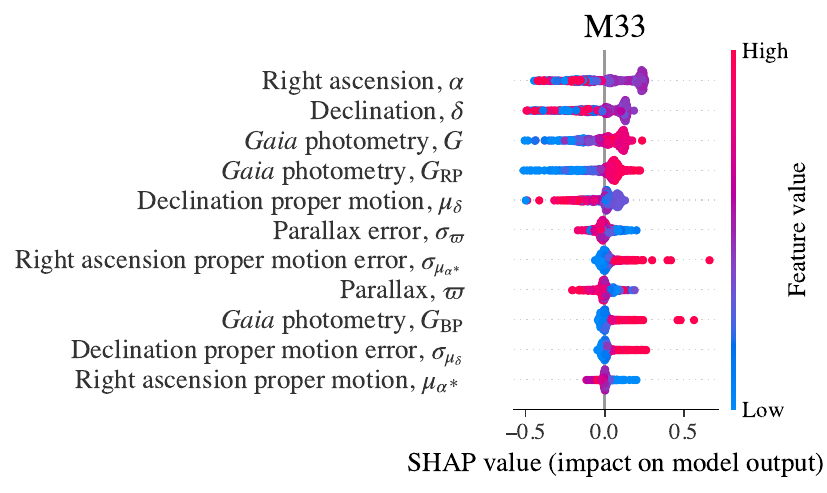}
    \caption{SHAP summary plot showing the impact of \gaia DR4 astrometric and photometric features on the neural network classifiers' output (see Sect.~\ref{subsec:classifier}; SHAP: \citep{2017arXiv170507874L}). Top panels: LMC and SMC. Bottom panels: M31 and M33. Each dot represents an individual star from a random selection of 10~000 stars from the test sample, which includes LMC+SMC, M31+M33. and MW stars. Dot colour indicates the feature value (red for high, blue for low), while the position along the $x$-axis shows the SHAP value, that is, the feature's contribution to the classification decision. Features are ordered from top to bottom by their overall importance, with those higher on the list having greater influence on the model's output.}
    \label{fig:shap}
\end{figure*}

Figure \ref{fig:shap} summarises the feature importance for all four classifiers, confirming that proper motions dominate the LMC and SMC decisions while $G_{\mathrm{RP}}$ and sky position dominate for M31 and M33, respectively, as discussed in Sect.~\ref{subsec:classifier}.

\begin{figure}
\centering
\includegraphics[width=0.95\columnwidth]{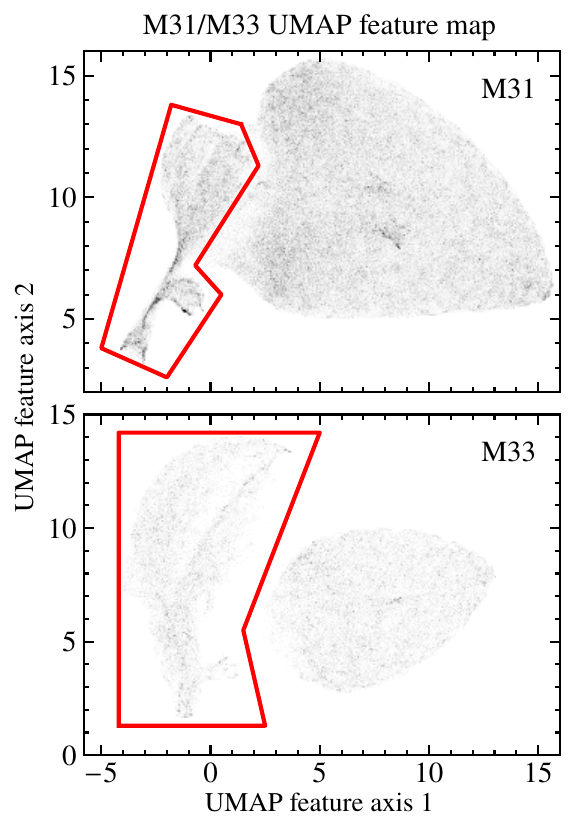}
\caption{UMAP 2D feature maps for M31 (top panel) and M33 (bottom panel). The density distributions of the M31/M33 base samples are binned in grey, and the red polygons highlight the regions selected as the UMAP-based training samples.}
\label{fig:umap}
\end{figure}

Figure \ref{fig:umap} shows the UMAP embeddings used to define the M31 and M33 training samples, where the red polygons delineate the regions adopted for supervised classifier training in Sect.~\ref{subsubsec:M3X_classif}.

\begin{figure}
    \centering
    \includegraphics[width=\columnwidth]{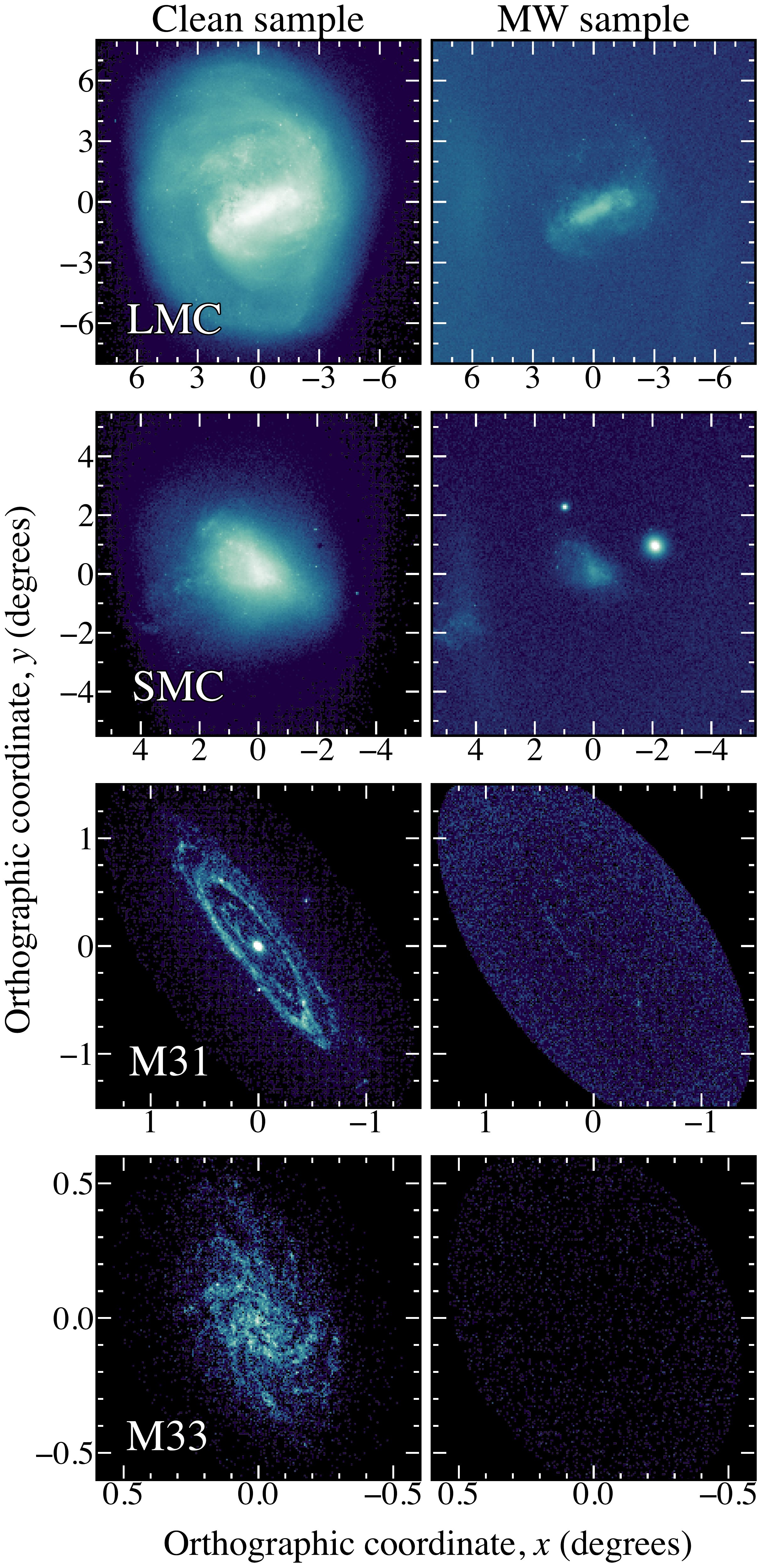}
    \caption{Sky density distribution in orthographic coordinates of both the clean samples ($S>S_{\text{cut}}=0.01$, left panels) and MW ($S\leq S_{\text{cut}}=0.01$, right panels) sample obtained from the different Local Group galaxies. From top to bottom: LMC, SMC, M31, and M33. Each row colour bar is normalised over a different range to enhance visibility. All panels are shown in an orthographic Cartesian coordinate system $(x, y)$ centred on the LMC, SMC, M31, and M33, whose adopted central coordinates are $(\alpha_0,\delta_0) = (81.28^\circ, -69.78^\circ)$, $(12.75^\circ, -73.12^\circ)$, $(10.68^\circ, 41.27^\circ)$, and $(23.46^\circ, 30.66^\circ)$, respectively.}
    \label{fig:class_MW}
\end{figure}

Figure \ref{fig:class_MW} compares the sky density distributions of clean and MW-contaminant samples in orthographic projection, confirming that most Galactic stars are removed while crowded field regions show the expected source-confusion overdensities discussed in Sect.~\ref{subsec:validation}.

\begin{figure}
    \centering
    \includegraphics[width=\columnwidth]{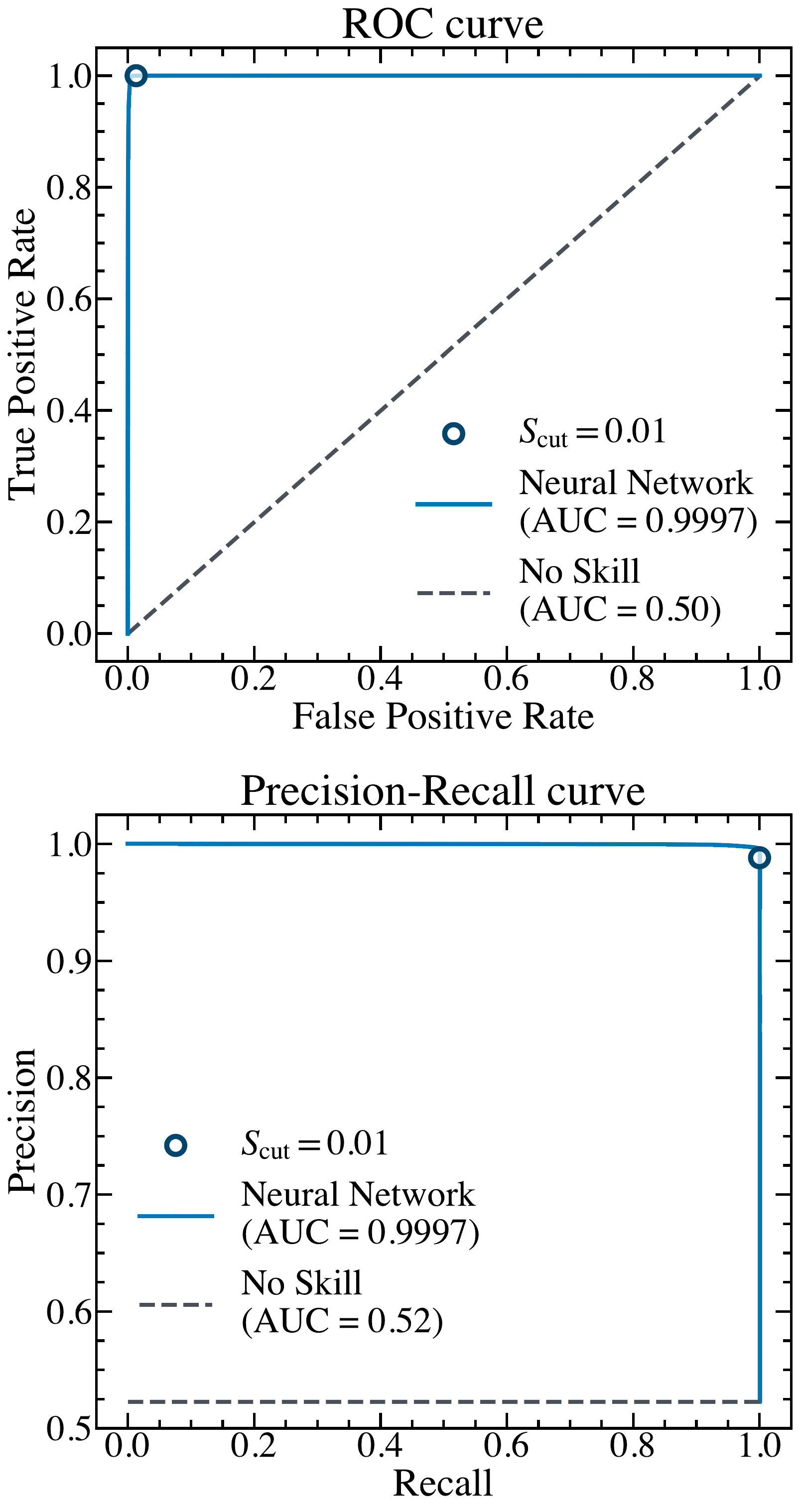}
    \caption{Evaluation metrics for the LMC neural network classifier performance (see Sect.~\ref{subsec:classifier}). Top: ROC curve. Bottom: Precision-recall curve. In both cases, we compare our model (solid blue curve) with a classifier that has no class separation capacity (dashed grey curve). The score threshold adopted in this work, $S_\text{cut}=0.01$, is marked with a dark blue dot.}
    \label{fig:roc}
\end{figure}

Figure \ref{fig:roc} presents the ROC and precision-recall curves for the LMC classifier, yielding AUC $=0.9997$ for both metrics and demonstrating excellent separation between LMC and MW stars in the simulated test sample.

\begin{figure}
    \centering
    \includegraphics[width=0.5\textwidth]{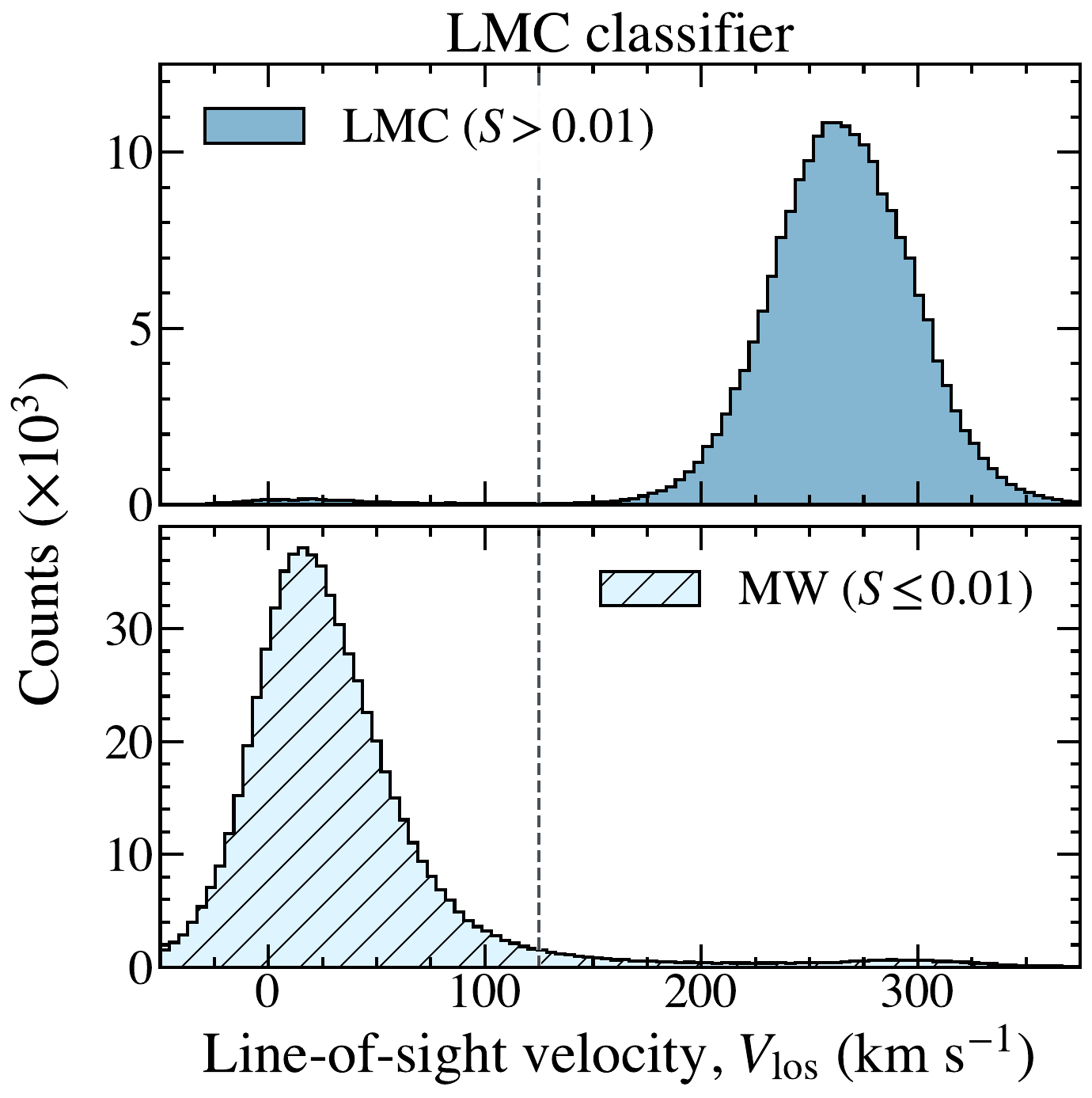}\\[0.5cm]
    \includegraphics[width=0.5\textwidth]{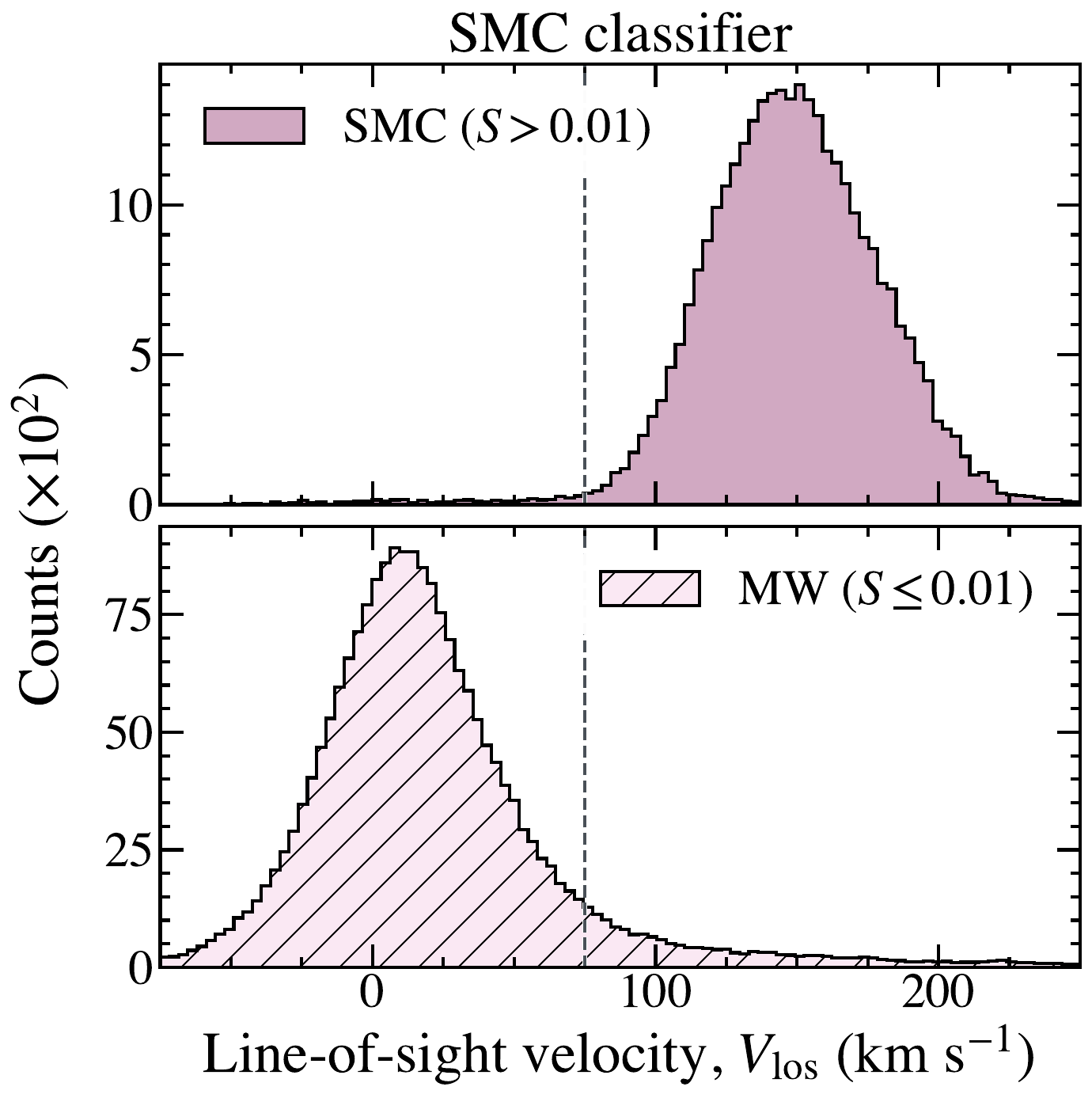}
    \caption{Line-of-sight velocity distributions for stars classified as LMC (first panel), SMC (third panel), and MW (second and fourth panels, corresponding to the LMC and SMC classifiers, respectively). We estimate the MW contamination to be approximately $2\%$ for the LMC (SMC) clean sample, adopting a simple threshold to separate MW stars at $V_{\mathrm{los}} < 125~(75)$ \kmsnospace, indicated by the vertical dashed line.}
    \label{fig:vlos_XMC}
\end{figure}

Figure \ref{fig:vlos_XMC} shows the line-of-sight velocity distributions of the LMC+SMC clean and MW samples, providing an independent contamination estimate of approximately $2\%$ for both galaxies, as discussed in Sect.~\ref{subsubsec:XMC_validation}.

\begin{figure}
    \centering
    \includegraphics[width=0.5\textwidth]{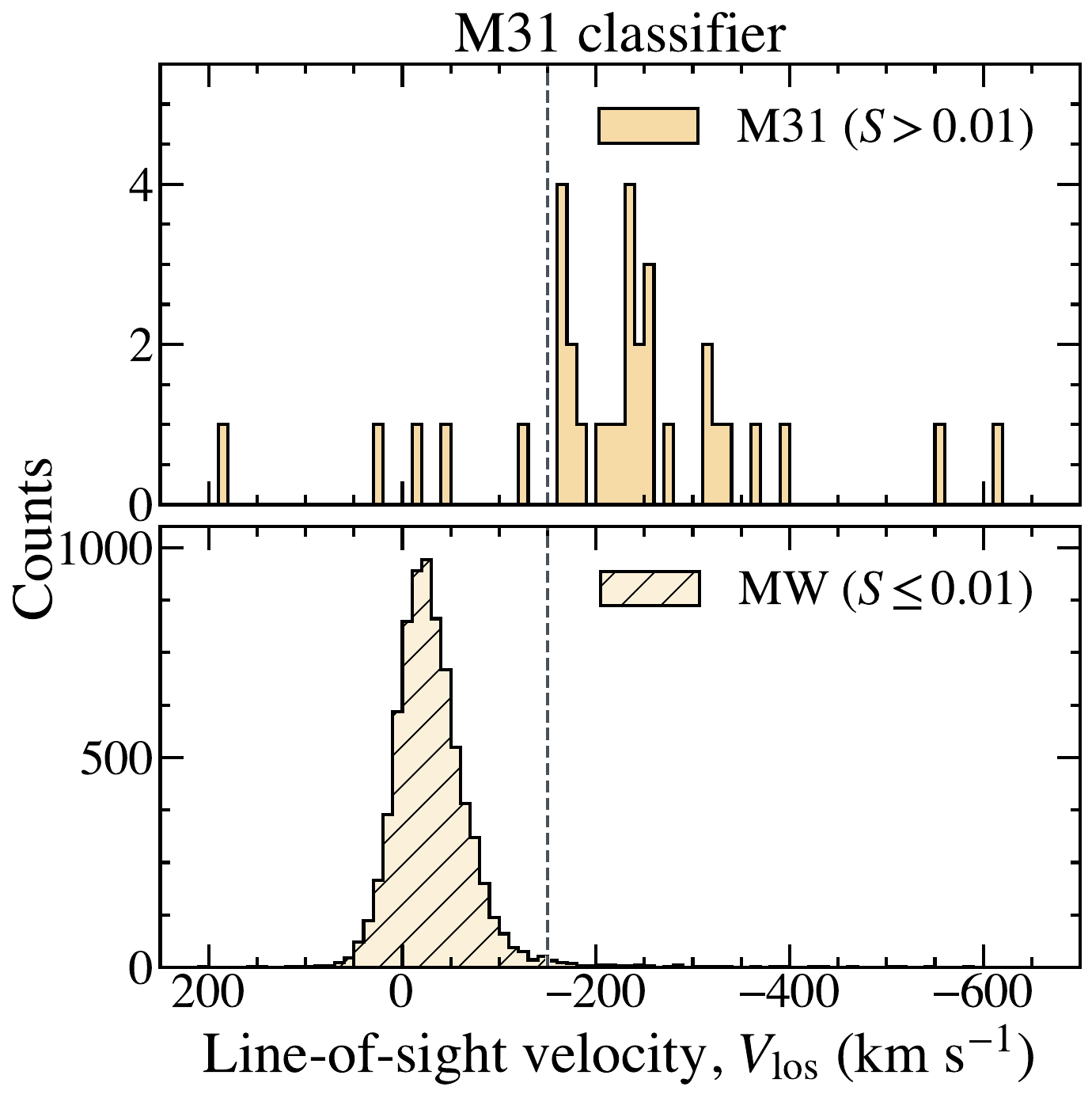}\\[0.5cm]
    \includegraphics[width=0.5\textwidth]{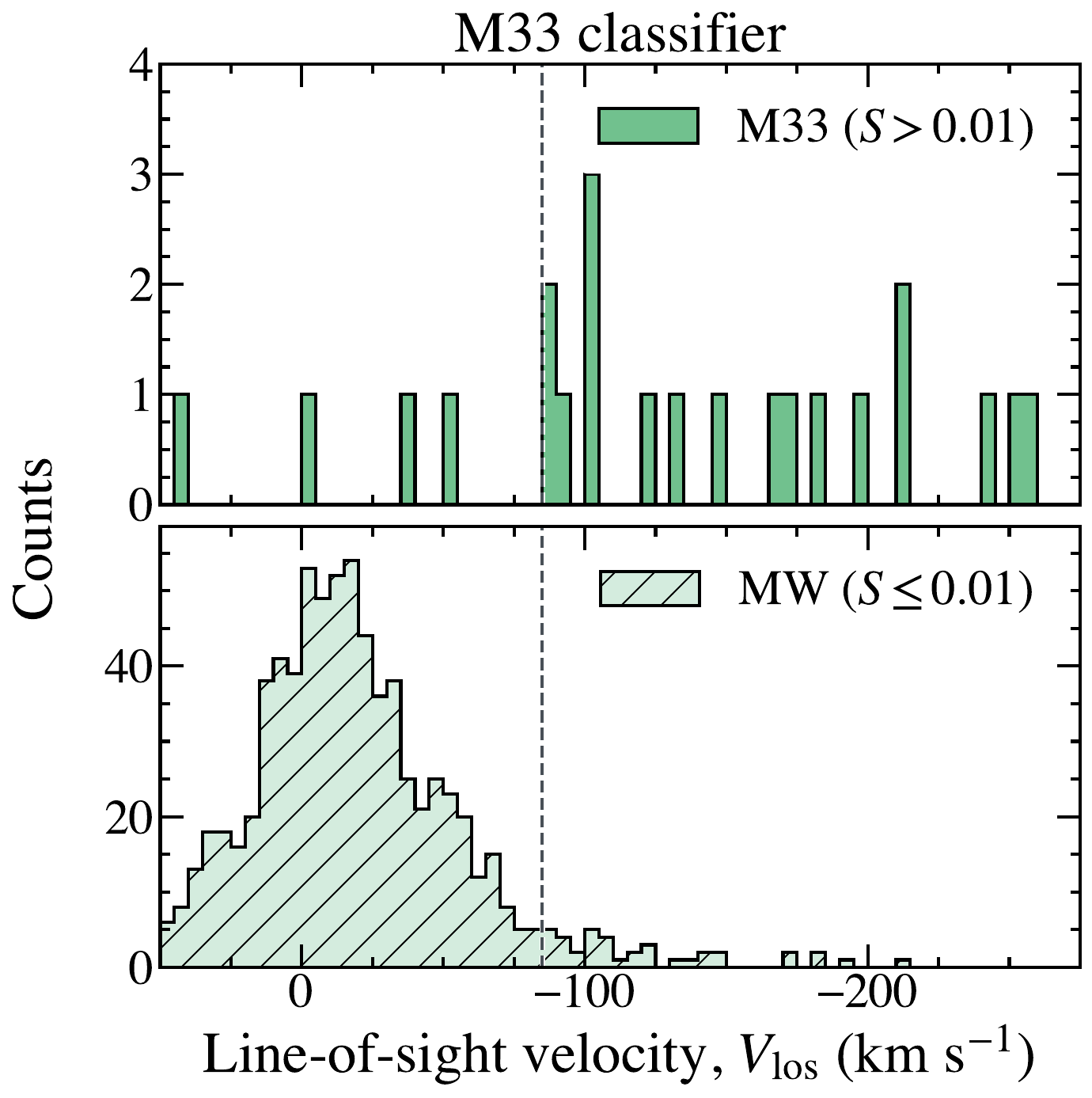}
    \caption{Same as Fig.~\ref{fig:vlos_XMC}, but for the M31 (top panels) and M33 (bottom panels) classifiers. We estimate the MW contamination for the M31 (M33) clean sample, adopting a simple threshold to separate MW stars at $V_{\mathrm{los}} > -150~(-85)$ \kmsnospace, indicated by the vertical dashed line.}
    \label{fig:vlos_M3X}
\end{figure}

Figure \ref{fig:vlos_M3X} shows the line-of-sight velocity distributions of the M31/M33 clean and MW samples, yielding contamination estimates of approximately $15\%$ and $18\%$ for M31 and M33, respectively, as discussed in Sect.~\ref{subsubsec:M3X_validation}.

\begin{figure}
    \centering
    \includegraphics[width=0.5\textwidth]{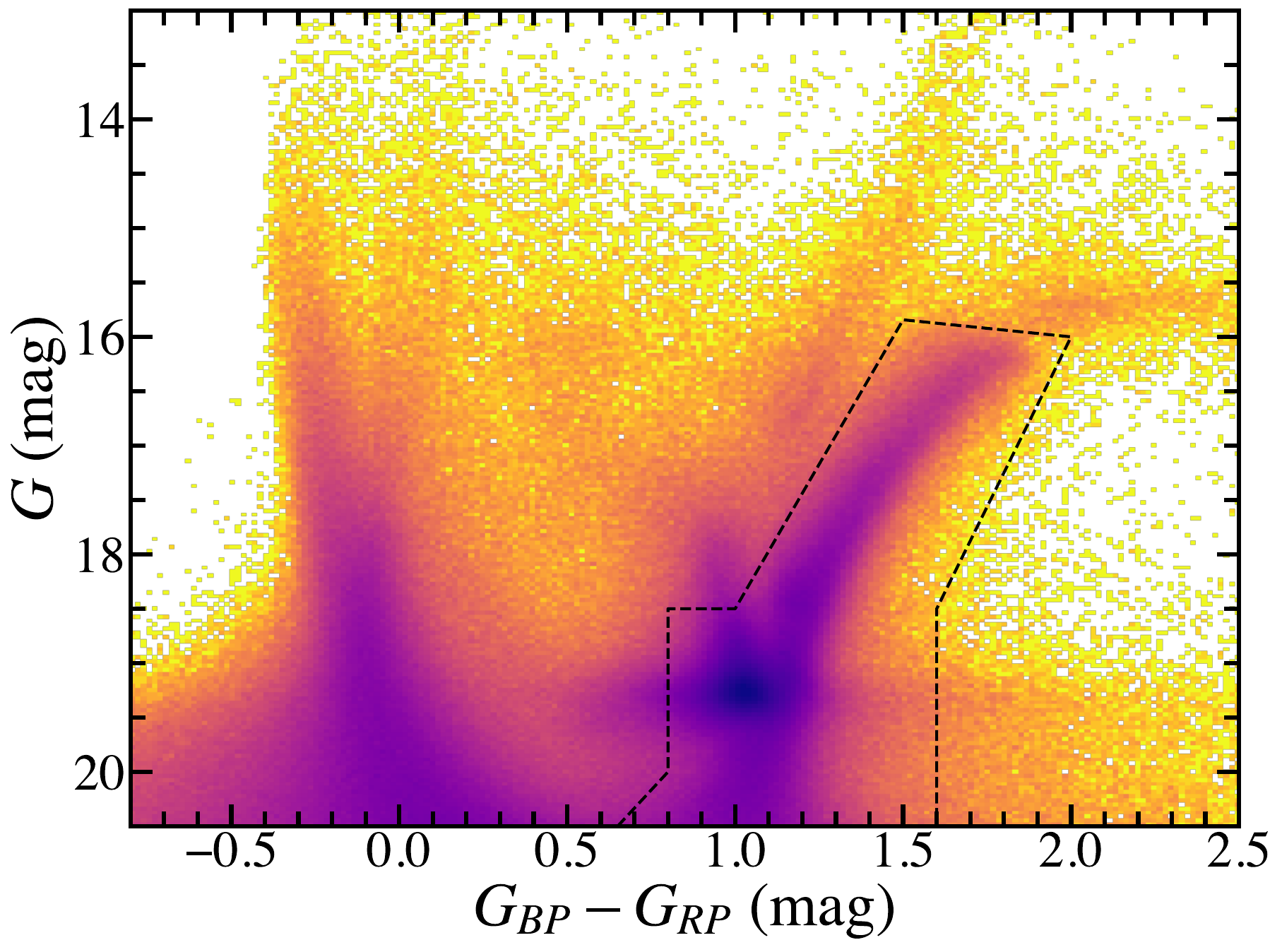}
    \caption{CMD of the SMC. The dashed black box indicates the RGB region selected for the investigation in Sect.~\ref{subsec:SMC}.}
    \label{fig:SMCCMD}
\end{figure}

Figure \ref{fig:SMCCMD} shows the SMC CMD with the RGB selection box used to isolate RGB stars for the bulk-motion analysis in Sect.~\ref{subsec:SMC}.

\section{Coordinate transformations}
\label{app:coord_tranf}

\subsection{Orthographic projection}
\label{subapp:orth}

The orthographic projections used to fit models of the LMC, M31, and M33 follow the approaches of \citet{helmi18} and \citet{luri20}, extended here to determine model line-of-sight velocities. We summarise the key results and equations below; detailed derivations appear in those papers.

We define the orthographic projection coordinates $(x, y)$ of a source with celestial coordinates $(\alpha, \delta)$ onto a tangent plane centred at $(\alpha_0, \delta_0)$ as
\begin{equation}
\begin{aligned}
x &= \cos\delta \, \sin(\alpha - \alpha_0) \\
y &= \sin\delta \cos\delta_0 - \cos\delta \sin\delta_0 \cos(\alpha - \alpha_0)
\end{aligned}
\end{equation}
where $\alpha_0$ and $\delta_0$ are the centres of the galaxy considered (see Sect.~\ref{sec:data}).

The corresponding proper motions $\boldsymbol{\mu}_{xy} = (\mu_x, \mu_y)$ and their uncertainty covariance matrix $\mathbf{C}_{\mu_{xy}}$ follow from $\boldsymbol{\mu}_{\alpha * \delta} = (\mu_{\alpha *}, \mu_\delta)$ and $\mathbf{C}_{\mu_{\alpha * \delta}}$ via the conversions
\begin{equation}
\begin{aligned}
\boldsymbol{\mu}_{xy} &= \mathbf{M}^T \boldsymbol{\mu}_{\alpha * \delta} \\
\mathbf{C}_{\mu_{xy}} &= \mathbf{M} \, \mathbf{C}_{\mu_{\alpha * \delta}} \, \mathbf{M}^T
\end{aligned}
\end{equation}

where
\begin{equation}
\mathbf{M} =
\begin{bmatrix}
\cos(\alpha - \alpha_0) & -\sin\delta \sin(\alpha - \alpha_0) \\
\sin\delta_0 \sin(\alpha - \alpha_0) & \cos\delta \cos\delta_0 + \sin\delta \sin\delta_0 \cos(\alpha - \alpha_0)
\end{bmatrix}.
\end{equation}

We note that at $(\alpha_0, \delta_0)$, we have $\mu_x = \mu_{\alpha *}$, $\mu_y = \mu_\delta$.

To determine the expected proper motions and line-of-sight velocities for a model disc, we introduce Cartesian coordinates in the disc plane. We define the unit vectors
\begin{equation} \label{eq:unit_vectors_l_m}
    \begin{aligned}
    \vec{l} &= (l_x,l_y,l_z) = (\sin\Omega,\cos\Omega,0) \\
     \vec{m} &= (m_x, m_y, m_z) = (-\cos i\cos\Omega, \cos i\sin\Omega, \sin i)
    \end{aligned}
\end{equation}
and auxiliary parameters
$a = \tan i \cos\Omega$, $b = -\tan i\sin\Omega$, and $\zeta = (1-x^2+y^2)^{1/2}$
to simplify the expressions for the Cartesian coordinates, $\xi$ and $\eta$, via

\begin{equation}\label{eq:xi_eta}
	\begin{aligned}
		\xi &= \frac{l_xx+l_yy}{\zeta+ax+by},\\
		\eta &= \frac{(m_x-am_z)x+(m_y-bm_z)y}{\zeta+ax+by},
	\end{aligned}
\end{equation}

with $\xi$ in the $\vec{l}$ direction and $\eta$ in the $\vec{m}$ direction. Treating the velocity field of a disc point as the sum of its bulk motion and internal motions expressed through the $\dot\xi$ and $\dot\eta$ components, projection onto the line-of-sight unit vector $(x,y,\zeta)$ gives the line-of-sight velocity,
\begin{equation}
    \begin{aligned}
        V_{\text{los}}/D_0 = &\;x\,\mu_{x,0} + y\,\mu_{y,0} + \zeta\,\mu_{z,0}\\
        & \;+ (xl_x + yl_y)\,\dot\xi + (xm_x+ym_y+\zeta m_z)\,\dot\eta,
    \end{aligned}
\end{equation}
with $D_0$ the distance to the disc centre at $(\alpha_0, \delta_0)$. The left side of the equation would usually be in units of \kmsnospace kpc$^{-1}$, while the right side would be in \masyrnospace. Conversion between the two is a simple matter of multiplying the term in \masyr by a factor of approximately 4.74.

\subsection{In-plane coordinates}
\label{subapp:in_plane}

This appendix describes the transformation of heliocentric equatorial coordinates $(\alpha,\delta,D,\mu_{\alpha*},\mu_{\delta},V_{\mathrm{los}})$ into the internal coordinate system $(x',y',z',v_{x'},v_{y'},v_{z'})$ of any disc galaxy. Throughout this work, the disc orientation is specified by the position angle $\Omega$ of the major axis, measured anti-clockwise from the north through the east; the rotation angle entering the coordinate transformation is $\theta = \Omega - 90^\circ$. The formalism follows \citet{vdmcioni01} and \citet{vdm02}, as adopted by \citet{jimenez-arranz23a} for the LMC.

\subsubsection{Positions}

Any spatial position is specified by its equatorial coordinates $(\alpha, \delta)$ and distance, $D$, relative to a reference point, $O$, with coordinates $(\alpha_0,\delta_0,D_0)$. We adopt the galaxy centre as the origin.

We define the auxiliary angular coordinates $(\phi, \rho)$, which are constructed on the celestial sphere  \citep[see Fig.~11 of][]{jimenez-arranz23a} as follows:
\begin{itemize}
\item $\rho$ denotes the angular separation between the point $(\alpha, \delta)$ and the reference position $(\alpha_0, \delta_0)$.
\item $\phi$ is the position angle of $(\alpha,\delta)$ with respect to $(\alpha_0, \delta_0)$. More precisely, $\phi$ is defined as the angle at $(\alpha_0, \delta_0)$ between the great-circle direction connecting $(\alpha_0, \delta_0)$ to $(\alpha, \delta)$ and the local line of constant declination at $\delta_0$. By convention, $\phi$ is measured counter-clockwise starting from the direction of decreasing right ascension at a constant $\delta_0$.
\end{itemize}

For a given choice of origin $O$, the transformation between $(\alpha,\delta)$ and $(\rho,\phi)$ is given by:
\begin{equation}
\begin{split}
\rho = & \arccos \left[ \cos \delta \cos \delta_0 \cos(\alpha-\alpha_0) + \sin \delta \sin \delta_0  \right], \\
\phi = & \arctan \left[ \frac{\sin \delta \cos \delta_0 - \cos \delta \sin \delta_0 \cos (\alpha-\alpha_0)}{-\cos \delta \sin(\alpha - \alpha_0)} \right].
\end{split}
\end{equation}

These expressions follow directly from the spherical cosine and sine rules, together with the standard spherical trigonometric relations, 
\begin{equation}\label{eq:rhophi_alphadelta}
\begin{split}
\cos \rho & = \cos \delta \cos \delta_0 \cos (\alpha- \alpha_0) + \sin \delta \sin \delta_0, \\
\sin \rho \cos \phi & = -\cos \delta \sin (\alpha-\alpha_0), \\
\sin \rho \sin \phi & = \sin \delta \cos \delta_0 - \cos \delta \sin \delta_0 \cos (\alpha - \alpha_0).
\end{split}
\end{equation}

We then introduce a Cartesian coordinate system $(x,y,z)$ centred on $O$, where the $x$-axis is anti-parallel to increasing right ascension, the $y$-axis is aligned with increasing declination, and the $z$-axis points toward the observer. This construction is equivalent to an orthographic projection of the celestial sphere onto a tangent plane, which differs from the orthographic plane defined in Sect.~\ref{subapp:orth} by a minus sign in $x$. The corresponding coordinates are
\begin{equation}\label{eq:xyz}
\begin{split}
x & = D \sin \rho \cos \phi, \\
y & = D \sin \rho \sin \phi, \\
z & = D_0 - D \cos \rho.
\end{split}
\end{equation}

A second Cartesian system $(x',y',z')$ is defined by rotating $(x,y,z)$ counter-clockwise about the $z$-axis by an angle $\theta$, followed by a clockwise rotation about the resulting $x'$-axis by an inclination angle $i$. In this configuration, the $(x',y')$ plane represents the plane of the galactic disc, with $i=0^\circ$ corresponding to a face-on orientation. The angle $\theta$ defines the position angle of the line of nodes, i.e., the intersection between the $(x',y')$ plane and the sky plane, measured counter-clockwise from the $x$-axis\footnote{Different works adopt different conventions for the position angle of the line of nodes, typically differing by offsets of $\pm 90^\circ$ or $\pm 180^\circ$. In this work, we use the notation $\Omega$, following other \gaianospace-related studies \citep[e.g.][]{helmi18,luri20,jimenez-arranz23a,jimenez-arranz25a}. This definition is consistent with that introduced by \citet{helmi18,luri20}, but differs by 180$^\circ$ from the angle $\Theta$ defined in \citet{vdmcioni01} and used in other works. In our notation, the rotation angle entering the coordinate transformation is given by $\theta = \Omega - 90^\circ$.}. The transformation between both coordinate systems is:
\begin{equation}\label{eq:xyz_xyzprima}
\begin{pmatrix}
x' \\
y' \\
z'
\end{pmatrix} =
\begin{pmatrix}
\cos \theta & \sin \theta & 0 \\
-\sin \theta \cos i & \cos \theta \cos i & -\sin i \\
-\sin \theta \sin i & \cos \theta \sin i & \cos i
\end{pmatrix}
\begin{pmatrix}
x \\
y \\
z
\end{pmatrix}
.\end{equation}

Of particular interest is the distance $D$ of points lying in the disc plane $(x',y')$, defined by $z'=0$, which yields
\begin{equation}\label{eq:dist}
D = D_{z'=0} \equiv \frac{D_0 \cos i}{\cos i \cos \rho - \sin i \sin \rho \sin (\phi-\theta)}
.\end{equation}

\subsubsection{Velocities}
\label{subsubapp:in_plane_vel}

At position $(D,\rho,\phi)$, the velocity vector can be decomposed into three mutually orthogonal components, expressed as
\begin{equation}
v_1 \equiv \frac{dD}{dt}, \hspace{1cm} v_2 \equiv D \frac{d \rho}{dt}, \hspace{1cm} v_3 \equiv D \sin \rho \frac{d \phi}{dt}
.\end{equation}

The component $v_1$ corresponds to the line-of-sight velocity, while $v_2$ and $v_3$ lie in the plane of the sky. Taking the time derivative of Eq.~(\ref{eq:xyz}) yields
\begin{equation}\label{eq:vxvyvz_v1v2v3}
\begin{pmatrix}
v_x \\
v_y \\
v_z
\end{pmatrix} =
\begin{pmatrix}
\sin \rho \cos \phi & \cos \rho \cos \phi & -\sin \phi \\
\sin \rho \sin \phi & \cos \rho \sin \phi & \cos \phi \\
-\cos \rho & \sin \rho & 0
\end{pmatrix}
\begin{pmatrix}
v_1 \\
v_2 \\
v_3
\end{pmatrix}
,\end{equation}

where $(v_x,v_y,v_z)$ is the 3D velocity in the $(x,y,z)$ system.

To describe the internal kinematics, we introduce a second Cartesian system $(x',y',z')$ with its $(x',y')$-plane aligned with the galactic disc. Differentiating Eq.~(\ref{eq:xyz_xyzprima}) and combining with Eq.~(\ref{eq:vxvyvz_v1v2v3}) gives the transformation from $(v_x,v_y,v_z)$ to $(v_x',v_y',v_z')$:
\begin{equation}
\begin{split}
\begin{pmatrix}
v_x' \\
v_y' \\
v_z'
\end{pmatrix} = &
\begin{pmatrix}
\cos \theta & \sin \theta & 0  \\
-\sin \theta \cos i & \cos \theta \cos i & -\sin i \\
-\sin \theta \sin i & \cos \theta \sin i & \cos i
\end{pmatrix}
\times \\
& \times
\begin{pmatrix}
\sin \rho \cos \phi & \cos \rho \cos \phi & -\sin \phi \\
\sin \rho \sin \phi & \cos \rho \sin \phi & \cos \phi \\
-\cos \rho & \sin \rho & 0
\end{pmatrix}
\begin{pmatrix}
v_1 \\
v_2 \\
v_3
\end{pmatrix}
\end{split}
\label{eq:vlos}
.\end{equation}

As noted above, $v_1$ is the line-of-sight velocity. We now relate the transverse components $v_2$ and $v_3$ to the proper motions $\mu_{\alpha*}$ and $\mu_\delta$ via
\begin{equation}
\mu_{\alpha*} \equiv \cos \delta \frac{d \alpha}{d t} \hspace{0.1cm} , \hspace{0.6cm}  \mu_\delta \equiv \frac{d \delta}{d t}
.\end{equation}

Differentiating Eq.~(\ref{eq:rhophi_alphadelta}) and solving for $d\rho/dt$ and $d\phi/dt$ in terms of $d\alpha/dt$ and $d\delta/dt$ gives
\begin{equation}
\begin{pmatrix}
v_2 \\
v_3
\end{pmatrix} =
D
\begin{pmatrix}
\sin \Gamma & \cos \Gamma \\
\cos \Gamma & - \sin \Gamma
\end{pmatrix}
\begin{pmatrix}
\mu_{\alpha*} \\
\mu_\delta
\end{pmatrix}
,\end{equation}

where the angle $\Gamma$ specifies the rotation of the $(v_2,v_3)$ frame on the sky. It is given by
\begin{equation}
\begin{split}
\cos \Gamma & = [\sin \delta \cos \delta_0 \cos (\alpha -\alpha_0) - \cos \delta \sin \delta_0] / \sin \rho, \\
\sin \Gamma & = [\cos \delta_0 \sin (\alpha -\alpha_0)] / \sin \rho.
\end{split}
\end{equation}

\subsubsection{Correcting from the systemic motion}

For a general planar system, the velocity of any tracer decomposes into three contributions: the systemic motion, the precession and nutation of the disc plane, and the internal motion of the tracer. This gives
\begin{equation}
\begin{pmatrix}
v_1 \\
v_2 \\
v_3
\end{pmatrix} =
\begin{pmatrix}
v_1 \\
v_2 \\
v_3
\end{pmatrix}_{\mathrm{sys}} +
\begin{pmatrix}
v_1 \\
v_2 \\
v_3
\end{pmatrix}_{\mathrm{pn}} +
\begin{pmatrix}
v_1 \\
v_2 \\
v_3
\end{pmatrix}_{\mathrm{int}}
.\end{equation}

If precession and nutation are neglected, the internal velocity field follows by subtracting the systemic contribution:
\begin{equation}\label{eq:v123_int}
\begin{pmatrix}
v_1 \\
v_2 \\
v_3
\end{pmatrix}_{\mathrm{int}} =
\begin{pmatrix}
v_1 \\
v_2 \\
v_3
\end{pmatrix} -
\begin{pmatrix}
v_1 \\
v_2 \\
v_3
\end{pmatrix}_{\mathrm{sys}}
,\end{equation}

The first term is computed as described in Sect.~\ref{subsubapp:in_plane_vel}. The systemic component follows from the inverse of Eq.~(\ref{eq:vxvyvz_v1v2v3}):
\begin{equation}
\begin{split}
\begin{pmatrix}
v_1 \\
v_2 \\
v_3
\end{pmatrix}_{\mathrm{sys}} = &
\begin{pmatrix}
\sin \rho \cos \phi & \sin \rho \sin \phi & -\cos \rho \\
\cos \rho \cos \phi & \cos \rho \sin \phi & \sin \rho \\
-\sin \phi & \cos \phi & 0
\end{pmatrix}
\begin{pmatrix}
v_x \\
v_y \\
v_z
\end{pmatrix}_{\mathrm{sys}} = \\
= & D_0 \begin{pmatrix}
\sin \rho \cos \phi & \sin \rho \sin \phi & -\cos \rho \\
\cos \rho \cos \phi & \cos \rho \sin \phi & \sin \rho \\
-\sin \phi & \cos \phi & 0
\end{pmatrix}
\begin{pmatrix}
\mu_{x,0} \\
\mu_{y,0} \\
\mu_{z,0}
\end{pmatrix}
\end{split}
,\end{equation}

Here, $\mu_{x,0}$ and $\mu_{y,0}$ are the central proper motion components along the $x$ and $y$ directions. Because $\mu_{z,0} = v_{z,0}/D_0$, the systemic line-of-sight velocity is expressed in angular units, scaled to match the proper motion units by dividing by $D_0$\footnote{This conversion introduces the standard factor of approximately 4.74 when transforming proper motions in \masyr at a distance in kpc into transverse velocities in \kmsnospace.}.

\subsubsection{Estimating the observational line-of-sight velocity}
\label{subsubapp:no_vlos}

When no line-of-sight velocity measurement is available, the internal component $v_{1,\mathrm{int}}$ can be estimated by differentiating the distance expression via
\begin{equation}\label{eq:v1_int}
\begin{split}
v_{1,\mathrm{int}} \equiv & \frac{dD}{dt} = \frac{d}{dt} \left[ \frac{D_0 \cos i}{\cos i \cos \rho - \sin i \sin \rho \sin (\phi-\theta)} \right] \\
= & \frac{v_{2,\mathrm{int}} [\cos i \sin \rho + \sin i \cos \rho \sin (\phi - \theta)] + v_{3,\mathrm{int}} \sin i \cos (\phi - \theta)}{\cos i \cos \rho - \sin i \sin \rho \sin (\phi - \theta)}.
\end{split}
\end{equation}

The components $v_{2,\mathrm{int}}$ and $v_{3,\mathrm{int}}$ follow from the procedure in Sect.~\ref{subsubapp:in_plane_vel}, since both depend only on the observed proper motions and do not require line-of-sight velocity information.

\section{Comparison of the LMC rotation model with the data}
\label{app:comparison-model-data}

\begin{figure}
    \centering
    \includegraphics[width=\columnwidth]{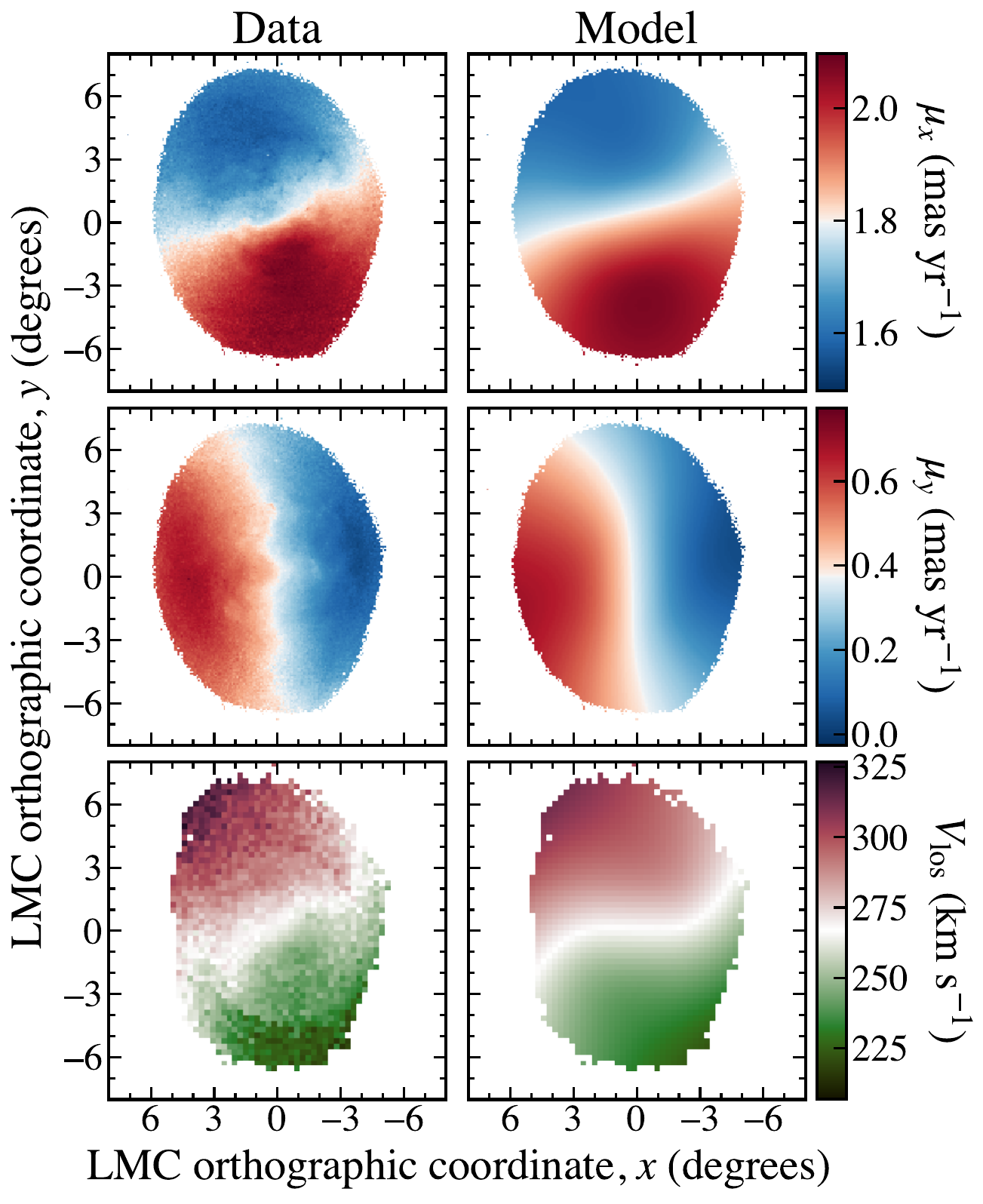}
    \caption{Comparison between the \gaia DR4 data (left column) and the LMC rotation model (right column, see Sect.~\ref{subsec:LMC_inplane}). From top to bottom: proper motions in the $x$ and $y$ directions ($\mu_x, \mu_y$), and line-of-sight velocity $V_{\mathrm{los}}$. The quantities are displayed in the same format as in Fig.~\ref{fig:XMC_observables}.}
    \label{fig:model_vs_data_comp}
\end{figure}

Fig.~\ref{fig:model_vs_data_comp} shows the comparison between the \gaia DR4 data (left column) and the LMC rotation model (right column, see Sect.~\ref{subsec:LMC_inplane}).

\section{Proper motion zero-point systematics on M33}
\label{app:zero-point}

\begin{figure*}
    \centering
    \includegraphics[width=0.9\textwidth]{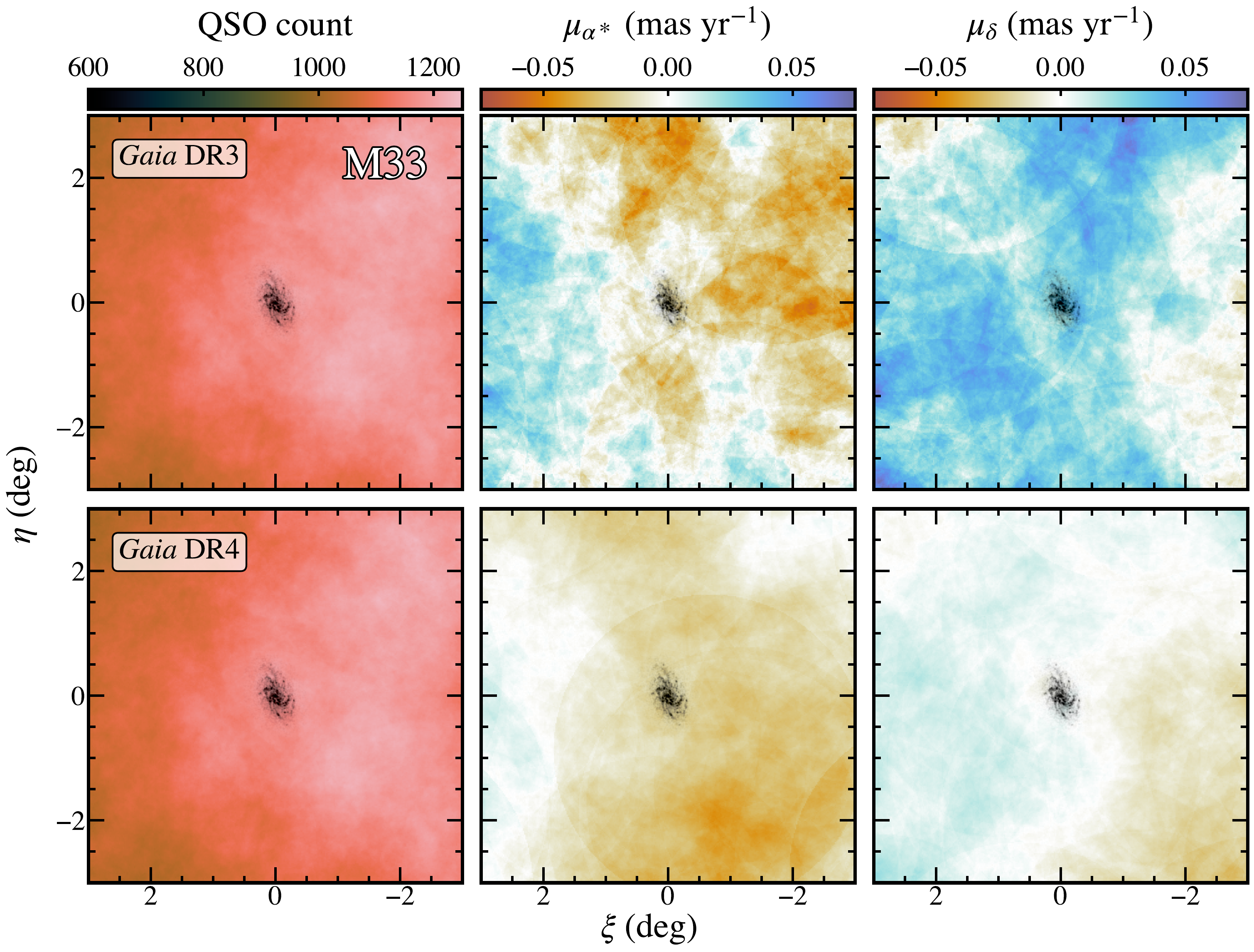}
    \caption{Same as Fig.~\ref{fig:zero_point_M31}, but for M33.}
    \label{fig:zero_point_M33}
\end{figure*}

Figure~\ref{fig:zero_point_M33} shows the comparison of the proper motion zero-point offsets across the field of view of M33 between \gaia DR3 and DR4.

\section{The LMC transverse velocity field from an RV-selected sample}

For the LMC rotation analysis, we selected $\sim$$23\,000$ stars with accurate radial velocity (RV) measurements. Our criteria were as follows:  

\begin{enumerate}
\item We adopted reliable median RV values (DR4 {\tt rv\_median\_robust}), which exclude transit outliers identified in the RV time series. Only stars with at least six transits contributing to the median were retained \citep{Lobel2026}.
\item The sample was restricted to stars with RVS magnitudes ($G_{\mathrm{RVS}}$) brighter than $13.8\,\mathrm{mag}$ to ensure accurate median RV measurements.
\item To mitigate known template-mismatch issues that affect faint M-type stars, we required effective temperatures of the RV template $T_{\mathrm{eff}} > 3500\,\mathrm{K}$.
\item To exclude foreground contamination, stars with reliable median RV values in the range $180$--$350\,\mathrm{km\,s^{-1}}$ were selected.
\end{enumerate}

\begin{figure}
    \centering
    \includegraphics[width=0.85\columnwidth]{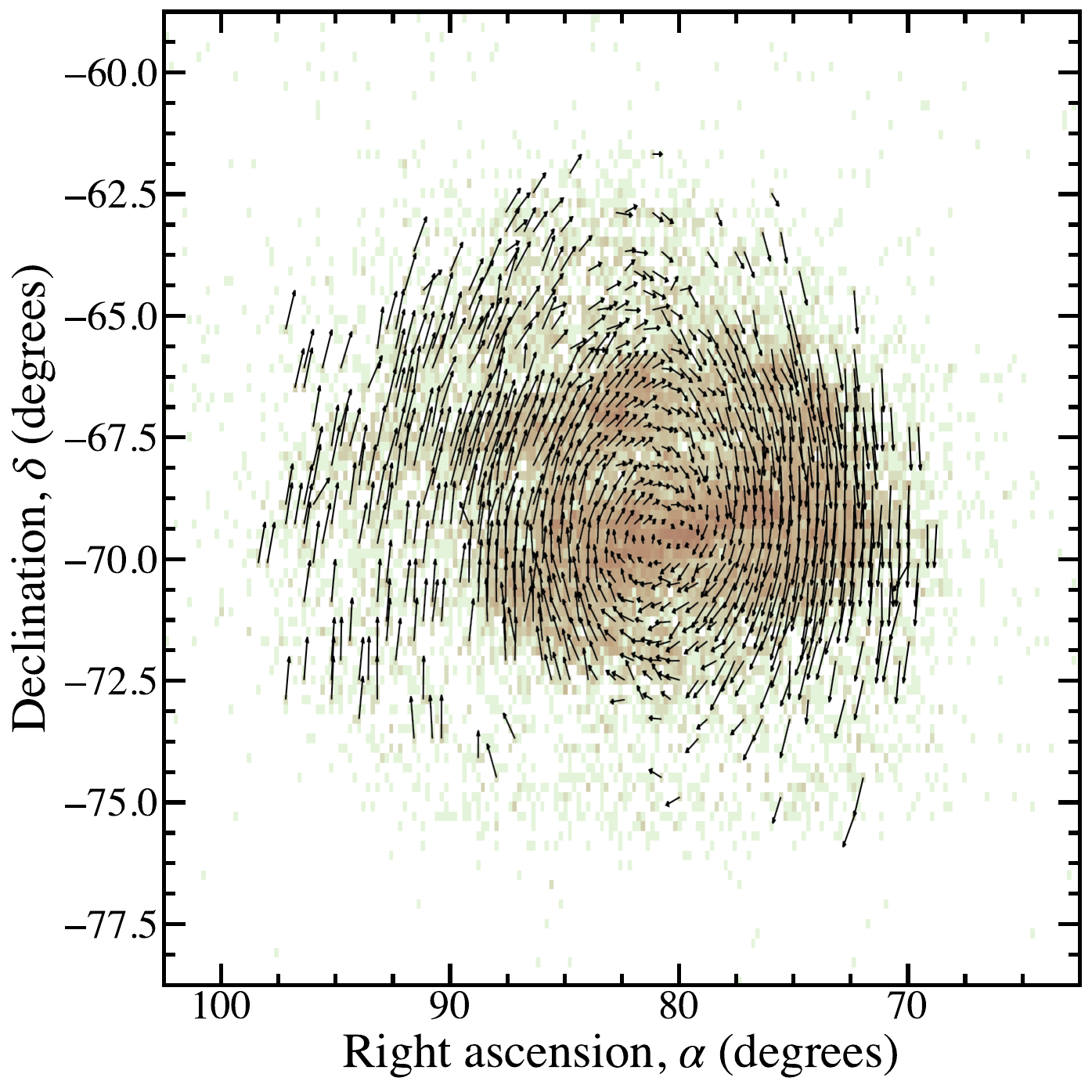}
    \caption{Density map of the reduced, RV-selected LMC sample, comprising $\sim$$ 23\,000$ stars with accurate RV measurements, binned into $0.2\,\mathrm{deg}^2$ spatial bins. The colour scale represents the stellar number density. Overplotted black vectors show the mean transverse velocity field, computed in bins containing at least two stars. The vector field is used to illustrate the LMC rotation pattern; the rotation centre inferred from the minimum relative space velocity is at $(\alpha,\delta)\simeq(80.8^\circ,-69.4^\circ)$, using the systemic proper motions listed in Table~\ref{table:3d_models}.}
    \label{fig:lmc_dens_vel_sample}
\end{figure}

This selection provides a smaller but cleaner sample than the clean LMC sample used for Fig.~\ref{fig:XMC_inplane} and defined in Table~\ref{table:summary_astrom}. The latter contains $209\,766$ sources with measured $V_{\mathrm{los}}$; because RV measurements are available only for a bright subset of the full sample. For Fig.~\ref{fig:lmc_dens_vel_sample}, however, our aim is to visualise the LMC clockwise rotation pattern as cleanly as possible. We therefore used the more restrictive RV-based selection described above, which reduces the clean sample by roughly a factor of ten, but provides a more reliable transverse-velocity vector map.

The resulting sample is used to construct the mean proper motion vector field shown in Fig.~\ref{fig:lmc_dens_vel_sample}. The RV selection is therefore used as a quality filter for the transverse velocities.

Figure~\ref{fig:lmc_dens_vel_sample} shows a density map of this LMC sample binned into $0.2\,\mathrm{deg}^2$. The map provides good contrast in the central LMC bar, the Tarantula Nebula region northeast of the bar, and dense stellar regions near the clusters NGC~2002 and NGC~2011 toward the north.

For the computation of space velocities, we adopted a uniform distance of $49.8\,\mathrm{kpc}$ for all sample stars. Velocities were computed in the LMC rest frame, showing a peak in the distribution around $\sim 70$--$90\,\mathrm{km\,s^{-1}}$, with a number of stars exceeding $300\,\mathrm{km\,s^{-1}}$, which we adopted as an upper limit to remove possible outliers.

For consistency with the analysis of the larger clean LMC sample presented in the main text, the transformation to the LMC rest frame adopts the systemic centre-of-mass proper motions $(\mu_{\alpha*,0}, \mu_{\delta,0}) = (1.843, 0.347)\,\mathrm{mas\,yr^{-1}}$ listed in Table~\ref{table:3d_models}, together with the mean systemic line-of-sight velocity $+262.2\,\mathrm{km\,s^{-1}}$ from \citet{vdm02}. These adopted values are used to construct the transverse-velocity vector field shown in Fig.~\ref{fig:lmc_dens_vel_sample}.

For comparison, we also constructed vector maps using the literature systemic proper motions $(\mu_{\alpha*}, \mu_{\delta}) = (1.91, 0.23)\,\mathrm{mas\,yr^{-1}}$ from \citet{2013ApJ...764..161K}. These maps are not shown, but they yield a rotation centre shifted by approximately $2^\circ$ in right ascension relative to the centre obtained with the systemic proper motions adopted here. This illustrates the sensitivity of the inferred minimum-velocity centre to the adopted systemic transverse motion.

The transverse velocity vector field is overplotted in Fig.~\ref{fig:lmc_dens_vel_sample}. The LMC rotation is shown in bins containing at least two stars per $0.2\,\mathrm{deg}^2$ in right ascension and declination. Velocity vectors were globally scaled for clarity, and every second vector was omitted in both directions to reduce visual clutter near the rotation centre. Denser vector maps were also constructed, but the arrows overlap too strongly and the resulting figures are visually unclear; we therefore adopted the sparser presentation shown here.

For the reduced RV-selected sample, we estimated the rotation centre empirically from the location of the minimum relative space velocity, rather than by fitting the rotation model used in Sect.~\ref{subsec:LMC_inplane}. Using the systemic proper motions $(\mu_{\alpha*,0}, \mu_{\delta,0}) = (1.843, 0.347)\,\mathrm{mas\,yr^{-1}}$ from Table~\ref{table:3d_models}, this gives $(\alpha,\delta) \simeq (80.8^\circ,-69.4^\circ)$, close to the model-fit centre listed in the same table.

When instead using the literature systemic proper motions of $(\mu_{\alpha*}, \mu_{\delta}) = (1.91, 0.23)\,\mathrm{mas\,yr^{-1}}$, the minimum-velocity centre is shifted to $(\alpha,\delta) \simeq (78.8^\circ,-69.5^\circ)$. This $\sim$$2^\circ$ offset in right ascension reflects the near-degeneracy between the adopted systemic transverse motion and the inferred location of the rotation centre. The centre obtained with these former systemic proper motions is consistent with the stellar dynamical centre of $(78.76^\circ\pm0.52^\circ,\,-69.19^\circ\pm0.25^\circ)$ derived by \citet{vandermarel&kallivayalil2014} from a fit to the LMC proper motion field, and with the H{\textsc i} dynamical centre at $(78.77^\circ\pm0.54^\circ,\,-69.01^\circ\pm0.19^\circ)$ by \citet{kim98}.

The largest relative space velocities are found east of the Tarantula region, reaching up to $\sim 240\,\mathrm{km\,s^{-1}}$ in our sample. Cross-sections of $\sim$$8\,000$ stars selected over regions aligned parallel and perpendicular to the bar reveal significantly different mean relative space-velocity distributions as a function of distance from the centre. These differences reflect the internal stellar density structure of the LMC projected on the sky.

\end{appendix}
\end{document}